\documentclass[a4paper,UKenglish,cleveref,autoref,numberwithinsect]{lipics-v2021}

\hideLIPIcs  %
\nolinenumbers
\usepackage{mathpartir}
\usepackage{tikz-cd}
\newcommand{\transportcolsep}{2em}
\newcommand{\transportrowsep}{1.8em}
\tikzcdset{transport/.style={column sep=\transportcolsep, row sep=\transportrowsep}}
\usepackage{booktabs}
\usepackage{xspace}

\newcommand{\HIDE}[1]{}

\theoremstyle{definition}
\newtheorem{hypothesis}{Hypothesis} %

\newtheorem{question}[theorem]{Question}
\makeatletter
\@for\thm@env:={theorem,lemma,corollary,proposition,exercise,definition,conjecture,%
  observation,example,note,remark,claim,question}\do{%
  \@ifundefined{c@\thm@env}{}{%
    \expandafter\edef\csname theH\thm@env\endcsname{\noexpand\thesection.\noexpand\arabic{theorem}}}}
\makeatother
\crefname{hypothesis}{Hyp.}{Hyps.}
\Crefname{hypothesis}{Hypothesis}{Hypotheses}
\crefname{question}{Question}{Questions}
\Crefname{question}{Question}{Questions}
\crefformat{section}{\S#2#1#3}
\crefformat{subsection}{\S#2#1#3}
\Crefformat{section}{\S#2#1#3}
\Crefformat{subsection}{\S#2#1#3}
\theoremstyle{plain}

\crefname{keylemma}{Lemma}{Lemmas}
\Crefname{keylemma}{Lemma}{Lemmas}

\usepackage{thm-restate} %

\def\rocqcommit{preprint-v1}
\def\rocqgithub{https://github.com/thiagofelicissimo/eta-exp/blob/\rocqcommit/rocq/theories/}
\makeatletter
\newcommand{\rocqentry}[5]{\@namedef{rocq@url@#1}{\rocqgithub #4\#L#5}}
\newcommand{\rocqfileentry}[3]{\@namedef{rocq@url@#1}{\rocqgithub #3}}
\@namedef{rocq@url@HISTORY.md}{https://github.com/thiagofelicissimo/eta-exp/blob/\rocqcommit/HISTORY.md}
\newcommand{\rocq@one}[1]{%
  \@ifundefined{rocq@url@#1}%
    {\PackageWarning{rocq}{No Rocq declaration #1}\texttt{??}}%
    {\href{\@nameuse{rocq@url@#1}}{\texttt{\detokenize{#1}}}}}
\newcommand{\rocq}[1]{%
  {\footnotesize\upshape\color{rocqcolor}[\let\rocq@sep\@empty
  \@for\rocq@n:=#1\do{\rocq@sep\def\rocq@sep{, }\expandafter\rocq@one\expandafter{\rocq@n}}]}}
\makeatother
\colorlet{rocqcolor}{black!70}
\rocqentry{A_weak_subst}{DTT.Lift}{Make.A_weak_subst}{Lift.v}{40}
\rocqentry{A_weak_ty}{DTT.Lift}{Make.A_weak_ty}{Lift.v}{37}
\rocqentry{CombineNotations}{DTT.autosubst.unscoped}{CombineNotations}{autosubst/unscoped.v}{106}
\rocqentry{ConvCtx}{DTT.Typing}{Make.ConvCtx}{Typing.v}{372}
\rocqentry{ConvSubst}{DTT.Typing}{Make.ConvSubst}{Typing.v}{362}
\rocqentry{ConvSubst_morphism}{DTT.BasicMetaTheory}{Make.ConvSubst_morphism}{BasicMetaTheory.v}{508}
\rocqentry{ConvSubst_weak}{DTT.BasicMetaTheory}{Make.ConvSubst_weak}{BasicMetaTheory.v}{546}
\rocqentry{Core}{DTT.autosubst.Ast}{Make.Core}{autosubst/Ast.v}{7}
\rocqentry{DTTNat}{DTT.Instances}{DTTNat}{Instances.v}{47}
\rocqentry{DTTNatNoUnit}{DTT.Instances}{DTTNatNoUnit}{Instances.v}{50}
\rocqentry{DTTTypeInType}{DTT.Instances}{DTTTypeInType}{Instances.v}{53}
\rocqentry{Extra}{DTT.autosubst.Ast}{Make.Extra}{autosubst/Ast.v}{1192}
\rocqentry{Injectivity}{DTT.Injectivity}{Make.Injectivity}{Injectivity.v}{54}
\rocqentry{K}{DTT.Completeness}{Make.K}{Completeness.v}{17}
\rocqentry{Levels}{DTT.Levels}{Levels}{Levels.v}{13}
\rocqentry{Lift}{DTT.Lift}{Make.Lift}{Lift.v}{25}
\rocqentry{Lift_beta}{DTT.Lift}{Make.Lift_beta}{Lift.v}{76}
\rocqentry{Lift_eta}{DTT.Lift}{Make.Lift_eta}{Lift.v}{89}
\rocqentry{Lift_lmax}{DTT.Lift}{Make.Lift_lmax}{Lift.v}{63}
\rocqentry{NatAssumptions}{DTT.Instances}{NatAssumptions}{Instances.v}{75}
\rocqentry{NatLevels}{DTT.Instances}{NatLevels}{Instances.v}{15}
\rocqentry{NatLift}{DTT.Instances}{NatLift}{Instances.v}{64}
\rocqentry{NatNoUnitAssumptions}{DTT.Instances}{NatNoUnitAssumptions}{Instances.v}{99}
\rocqentry{PSubst}{DTT.ParallelEta}{Make.PSubst}{ParallelEta.v}{25}
\rocqentry{PSubst_conv}{DTT.ParallelEta}{Make.PSubst_conv}{ParallelEta.v}{103}
\rocqentry{PSubst_id}{DTT.ParallelEta}{Make.PSubst_id}{ParallelEta.v}{205}
\rocqentry{PSubst_id_conv}{DTT.ParallelEta}{Make.PSubst_id_conv}{ParallelEta.v}{181}
\rocqentry{PSubst_morphism}{DTT.ParallelEta}{Make.PSubst_morphism}{ParallelEta.v}{33}
\rocqentry{PSubst_one}{DTT.ParallelEta}{Make.PSubst_one}{ParallelEta.v}{212}
\rocqentry{PSubst_two}{DTT.ParallelEta}{Make.PSubst_two}{ParallelEta.v}{221}
\rocqentry{PSubst_typing}{DTT.ParallelEta}{Make.PSubst_typing}{ParallelEta.v}{110}
\rocqentry{PSubst_up}{DTT.ParallelEta}{Make.PSubst_up}{ParallelEta.v}{89}
\rocqentry{PSubst_up_nat}{DTT.ParallelEta}{Make.PSubst_up_nat}{ParallelEta.v}{130}
\rocqentry{PSubst_weak}{DTT.ParallelEta}{Make.PSubst_weak}{ParallelEta.v}{73}
\rocqentry{Ren1}{DTT.autosubst.unscoped}{Ren1}{autosubst/unscoped.v}{41}
\rocqentry{Ren2}{DTT.autosubst.unscoped}{Ren2}{autosubst/unscoped.v}{44}
\rocqentry{Ren3}{DTT.autosubst.unscoped}{Ren3}{autosubst/unscoped.v}{47}
\rocqentry{Ren4}{DTT.autosubst.unscoped}{Ren4}{autosubst/unscoped.v}{50}
\rocqentry{Ren5}{DTT.autosubst.unscoped}{Ren5}{autosubst/unscoped.v}{53}
\rocqentry{RenNotations}{DTT.autosubst.unscoped}{RenNotations}{autosubst/unscoped.v}{56}
\rocqentry{RenSimplification}{DTT.autosubst.RAsimpl}{RenSimplification}{autosubst/RAsimpl.v}{242}
\rocqentry{Ren_term}{DTT.autosubst.Ast}{Make.Core.Ren_term}{autosubst/Ast.v}{1083}
\rocqentry{Subst1}{DTT.autosubst.unscoped}{Subst1}{autosubst/unscoped.v}{74}
\rocqentry{Subst2}{DTT.autosubst.unscoped}{Subst2}{autosubst/unscoped.v}{77}
\rocqentry{Subst3}{DTT.autosubst.unscoped}{Subst3}{autosubst/unscoped.v}{80}
\rocqentry{Subst4}{DTT.autosubst.unscoped}{Subst4}{autosubst/unscoped.v}{83}
\rocqentry{Subst5}{DTT.autosubst.unscoped}{Subst5}{autosubst/unscoped.v}{86}
\rocqentry{SubstNotations}{DTT.autosubst.unscoped}{SubstNotations}{autosubst/unscoped.v}{89}
\rocqentry{SubstSimplification}{DTT.autosubst.Ast_rasimpl}{Make.SubstSimplification}{autosubst/Ast_rasimpl.v}{486}
\rocqentry{Subst_term}{DTT.autosubst.Ast}{Make.Core.Subst_term}{autosubst/Ast.v}{1079}
\rocqentry{TermSimplification}{DTT.autosubst.Ast_rasimpl}{Make.TermSimplification}{autosubst/Ast_rasimpl.v}{460}
\rocqentry{TypeInType}{DTT.Instances}{TypeInType}{Instances.v}{25}
\rocqentry{TypeInTypeAssumptions}{DTT.Instances}{TypeInTypeAssumptions}{Instances.v}{90}
\rocqentry{TypeInTypeExample}{DTT.Instances}{TypeInTypeExample}{Instances.v}{57}
\rocqentry{UnitTypes}{DTT.UnitTypes}{UnitTypes}{UnitTypes.v}{11}
\rocqentry{Unit_ty}{DTT.Lift}{Make.Unit_ty}{Lift.v}{34}
\rocqentry{UnitsOff}{DTT.Instances}{UnitsOff}{Instances.v}{40}
\rocqentry{UnitsOn}{DTT.Instances}{UnitsOn}{Instances.v}{36}
\rocqentry{UnscopedNotations}{DTT.autosubst.unscoped}{UnscopedNotations}{autosubst/unscoped.v}{169}
\rocqentry{Up_term}{DTT.autosubst.Ast}{Make.Core.Up_term}{autosubst/Ast.v}{1076}
\rocqentry{Up_term_term}{DTT.autosubst.Ast}{Make.Core.Up_term_term}{autosubst/Ast.v}{1081}
\rocqentry{Var}{DTT.autosubst.unscoped}{Var}{autosubst/unscoped.v}{97}
\rocqentry{VarInstance_term}{DTT.autosubst.Ast}{Make.Core.VarInstance_term}{autosubst/Ast.v}{1086}
\rocqentry{WellRen}{DTT.Typing}{Make.WellRen}{Typing.v}{342}
\rocqentry{WellRen_S}{DTT.BasicMetaTheory}{Make.WellRen_S}{BasicMetaTheory.v}{95}
\rocqentry{WellRen_id}{DTT.BasicMetaTheory}{Make.WellRen_id}{BasicMetaTheory.v}{84}
\rocqentry{WellRen_up}{DTT.BasicMetaTheory}{Make.WellRen_up}{BasicMetaTheory.v}{58}
\rocqentry{WellRen_weak}{DTT.BasicMetaTheory}{Make.WellRen_weak}{BasicMetaTheory.v}{45}
\rocqentry{WellSubst}{DTT.Typing}{Make.WellSubst}{Typing.v}{353}
\rocqentry{WellSubst_conv}{DTT.BasicMetaTheory}{Make.WellSubst_conv}{BasicMetaTheory.v}{426}
\rocqentry{WellSubst_morphism}{DTT.BasicMetaTheory}{Make.WellSubst_morphism}{BasicMetaTheory.v}{269}
\rocqentry{WellSubst_up}{DTT.BasicMetaTheory}{Make.WellSubst_up}{BasicMetaTheory.v}{321}
\rocqentry{WellSubst_up_nat}{DTT.BasicMetaTheory}{Make.WellSubst_up_nat}{BasicMetaTheory.v}{618}
\rocqentry{WellSubst_weak}{DTT.BasicMetaTheory}{Make.WellSubst_weak}{BasicMetaTheory.v}{305}
\rocqentry{algo}{DTT.Algorithm}{Make.algo}{Algorithm.v}{42}
\rocqentry{algo_complete}{DTT.Completeness}{Make.algo_complete}{Completeness.v}{838}
\rocqentry{algo_complete_ne}{DTT.Completeness}{Make.algo_complete_ne}{Completeness.v}{774}
\rocqentry{algo_det}{DTT.Completeness}{Make.algo_det}{Completeness.v}{554}
\rocqentry{algo_ne_retype}{DTT.Completeness}{Make.algo_ne_retype}{Completeness.v}{747}
\rocqentry{algo_sound}{DTT.Completeness}{Make.algo_sound}{Completeness.v}{527}
\rocqentry{algo_sound_gen}{DTT.Completeness}{Make.algo_sound_gen}{Completeness.v}{273}
\rocqentry{algo_total}{DTT.Completeness}{Make.algo_total}{Completeness.v}{969}
\rocqentry{algo_whn}{DTT.TermFirst}{Make.algo_whn}{TermFirst.v}{711}
\rocqentry{ap}{DTT.autosubst.unscoped}{ap}{autosubst/unscoped.v}{13}
\rocqentry{apc}{DTT.autosubst.unscoped}{apc}{autosubst/unscoped.v}{16}
\rocqentry{app_etas_w}{DTT.KeyLemma}{Make.app_etas_w}{KeyLemma.v}{321}
\rocqentry{app_lam_inv}{DTT.Injectivity}{Make.app_lam_inv}{Injectivity.v}{179}
\rocqentry{apply_ren}{DTT.autosubst.RAsimpl}{apply_ren}{autosubst/RAsimpl.v}{46}
\rocqentry{apply_ren_sound}{DTT.autosubst.RAsimpl}{apply_ren_sound}{autosubst/RAsimpl.v}{107}
\rocqentry{apply_subst}{DTT.autosubst.Ast_rasimpl}{Make.apply_subst}{autosubst/Ast_rasimpl.v}{127}
\rocqentry{apply_subst_sound}{DTT.autosubst.Ast_rasimpl}{Make.apply_subst_sound}{autosubst/Ast_rasimpl.v}{226}
\rocqentry{autosubst_simpl_ConvSubst}{DTT.BasicMetaTheory}{Make.autosubst_simpl_ConvSubst}{BasicMetaTheory.v}{520}
\rocqentry{autosubst_simpl_PSubst}{DTT.ParallelEta}{Make.autosubst_simpl_PSubst}{ParallelEta.v}{47}
\rocqentry{autosubst_simpl_WellSubst}{DTT.BasicMetaTheory}{Make.autosubst_simpl_WellSubst}{BasicMetaTheory.v}{281}
\rocqentry{autosubst_simpl_term_ren}{DTT.autosubst.Ast_rasimpl}{Make.autosubst_simpl_term_ren}{autosubst/Ast_rasimpl.v}{508}
\rocqentry{autosubst_simpl_term_subst}{DTT.autosubst.Ast_rasimpl}{Make.autosubst_simpl_term_subst}{autosubst/Ast_rasimpl.v}{517}
\rocqentry{canonical}{DTT.Injectivity}{Make.canonical}{Injectivity.v}{23}
\rocqentry{canonical_conv}{DTT.Injectivity}{Make.canonical_conv}{Injectivity.v}{41}
\rocqentry{canonical_conv_sym}{DTT.HeadComparison}{Make.canonical_conv_sym}{HeadComparison.v}{211}
\rocqentry{canonical_conv_trans}{DTT.HeadComparison}{Make.canonical_conv_trans}{HeadComparison.v}{220}
\rocqentry{canonical_shape}{DTT.ParallelEta}{Make.canonical_shape}{ParallelEta.v}{560}
\rocqentry{canonical_whnf}{DTT.Completeness}{Make.canonical_whnf}{Completeness.v}{103}
\rocqentry{compRenRen_term}{DTT.autosubst.Ast}{Make.Core.compRenRen_term}{autosubst/Ast.v}{495}
\rocqentry{compRenSubst_term}{DTT.autosubst.Ast}{Make.Core.compRenSubst_term}{autosubst/Ast.v}{584}
\rocqentry{compSubstRen_term}{DTT.autosubst.Ast}{Make.Core.compSubstRen_term}{autosubst/Ast.v}{686}
\rocqentry{compSubstSubst_term}{DTT.autosubst.Ast}{Make.Core.compSubstSubst_term}{autosubst/Ast.v}{791}
\rocqentry{compl_nf}{DTT.Completeness}{Make.compl_nf}{Completeness.v}{768}
\rocqentry{congr_Nat}{DTT.autosubst.Ast}{Make.Core.congr_Nat}{autosubst/Ast.v}{154}
\rocqentry{congr_Pi}{DTT.autosubst.Ast}{Make.Core.congr_Pi}{autosubst/Ast.v}{31}
\rocqentry{congr_Sigma}{DTT.autosubst.Ast}{Make.Core.congr_Sigma}{autosubst/Ast.v}{79}
\rocqentry{congr_Sort}{DTT.autosubst.Ast}{Make.Core.congr_Sort}{autosubst/Ast.v}{26}
\rocqentry{congr_Unit}{DTT.autosubst.Ast}{Make.Core.congr_Unit}{autosubst/Ast.v}{144}
\rocqentry{congr_app}{DTT.autosubst.Ast}{Make.Core.congr_app}{autosubst/Ast.v}{59}
\rocqentry{congr_lam}{DTT.autosubst.Ast}{Make.Core.congr_lam}{autosubst/Ast.v}{43}
\rocqentry{congr_pair}{DTT.autosubst.Ast}{Make.Core.congr_pair}{autosubst/Ast.v}{92}
\rocqentry{congr_pi1}{DTT.autosubst.Ast}{Make.Core.congr_pi1}{autosubst/Ast.v}{112}
\rocqentry{congr_pi2}{DTT.autosubst.Ast}{Make.Core.congr_pi2}{autosubst/Ast.v}{128}
\rocqentry{congr_rec}{DTT.autosubst.Ast}{Make.Core.congr_rec}{autosubst/Ast.v}{169}
\rocqentry{congr_star}{DTT.autosubst.Ast}{Make.Core.congr_star}{autosubst/Ast.v}{149}
\rocqentry{congr_succ}{DTT.autosubst.Ast}{Make.Core.congr_succ}{autosubst/Ast.v}{164}
\rocqentry{congr_zero}{DTT.autosubst.Ast}{Make.Core.congr_zero}{autosubst/Ast.v}{159}
\rocqentry{conv_annot_trans}{DTT.KeyLemma}{Make.conv_annot_trans}{KeyLemma.v}{294}
\rocqentry{conv_conv_ext}{DTT.BasicMetaTheory}{Make.conv_conv_ext}{BasicMetaTheory.v}{1200}
\rocqentry{conv_convr}{DTT.BetaEta}{Make.conv_convr}{BetaEta.v}{423}
\rocqentry{conv_convr_gen}{DTT.BetaEta}{Make.conv_convr_gen}{BetaEta.v}{363}
\rocqentry{conv_in_ctx_conv}{DTT.BasicMetaTheory}{Make.conv_in_ctx_conv}{BasicMetaTheory.v}{949}
\rocqentry{conv_in_ctx_ty}{DTT.BasicMetaTheory}{Make.conv_in_ctx_ty}{BasicMetaTheory.v}{940}
\rocqentry{conv_pi'}{DTT.BasicMetaTheory}{Make.conv_pi'}{BasicMetaTheory.v}{1210}
\rocqentry{conv_psucc}{DTT.BasicMetaTheory}{Make.conv_psucc}{BasicMetaTheory.v}{1157}
\rocqentry{conv_ren}{DTT.BasicMetaTheory}{Make.conv_ren}{BasicMetaTheory.v}{257}
\rocqentry{conv_scons_alt}{DTT.BasicMetaTheory}{Make.conv_scons_alt}{BasicMetaTheory.v}{534}
\rocqentry{conv_sigma'}{DTT.BasicMetaTheory}{Make.conv_sigma'}{BasicMetaTheory.v}{1218}
\rocqentry{conv_sort_refl_subst1}{DTT.BasicMetaTheory}{Make.conv_sort_refl_subst1}{BasicMetaTheory.v}{1148}
\rocqentry{conv_subst1}{DTT.BasicMetaTheory}{Make.conv_subst1}{BasicMetaTheory.v}{1128}
\rocqentry{conv_substs}{DTT.BasicMetaTheory}{Make.conv_substs}{BasicMetaTheory.v}{650}
\rocqentry{conv_substs_up}{DTT.BasicMetaTheory}{Make.conv_substs_up}{BasicMetaTheory.v}{562}
\rocqentry{conv_substs_up_nat}{DTT.BasicMetaTheory}{Make.conv_substs_up_nat}{BasicMetaTheory.v}{627}
\rocqentry{conv_tm_subst1}{DTT.BasicMetaTheory}{Make.conv_tm_subst1}{BasicMetaTheory.v}{1138}
\rocqentry{conv_unique}{DTT.Erasure}{Make.conv_unique}{Erasure.v}{84}
\rocqentry{conv_weak}{DTT.BasicMetaTheory}{Make.conv_weak}{BasicMetaTheory.v}{1239}
\rocqentry{conv_zero_subst}{DTT.HeadComparison}{Make.conv_zero_subst}{HeadComparison.v}{118}
\rocqentry{ctx}{DTT.Typing}{Make.ctx}{Typing.v}{34}
\rocqentry{ctx_conv_cons}{DTT.BasicMetaTheory}{Make.ctx_conv_cons}{BasicMetaTheory.v}{1168}
\rocqentry{ctx_conv_ext}{DTT.BasicMetaTheory}{Make.ctx_conv_ext}{BasicMetaTheory.v}{1177}
\rocqentry{ctx_conv_rec}{DTT.BasicMetaTheory}{Make.ctx_conv_rec}{BasicMetaTheory.v}{1185}
\rocqentry{ctx_conv_refl}{DTT.BasicMetaTheory}{Make.ctx_conv_refl}{BasicMetaTheory.v}{498}
\rocqentry{ctx_conv_sym}{DTT.BasicMetaTheory}{Make.ctx_conv_sym}{BasicMetaTheory.v}{922}
\rocqentry{decide_conversion}{DTT.Completeness}{Make.decide_conversion}{Completeness.v}{987}
\rocqentry{ebody}{DTT.Completeness}{Make.ebody}{Completeness.v}{214}
\rocqentry{ebody_conv}{DTT.Completeness}{Make.ebody_conv}{Completeness.v}{217}
\rocqentry{ebody_conv_annot}{DTT.TypeFirst}{Make.ebody_conv_annot}{TypeFirst.v}{288}
\rocqentry{ebody_conv_lam}{DTT.Completeness}{Make.ebody_conv_lam}{Completeness.v}{689}
\rocqentry{ebody_lam}{DTT.Completeness}{Make.ebody_lam}{Completeness.v}{677}
\rocqentry{ebody_typing}{DTT.Completeness}{Make.ebody_typing}{Completeness.v}{241}
\rocqentry{ebody_whnf_lam}{DTT.TypeFirst}{Make.ebody_whnf_lam}{TypeFirst.v}{149}
\rocqentry{erase}{DTT.Erasure}{Make.erase}{Erasure.v}{42}
\rocqentry{erase_ne}{DTT.Erasure}{Make.erase_ne}{Erasure.v}{254}
\rocqentry{erase_nf}{DTT.Erasure}{Make.erase_nf}{Erasure.v}{245}
\rocqentry{erase_nf_ne}{DTT.Erasure}{Make.erase_nf_ne}{Erasure.v}{93}
\rocqentry{erase_whne}{DTT.Erasure}{Make.erase_whne}{Erasure.v}{63}
\rocqentry{erasure_conv}{DTT.Completeness}{Make.erasure_conv}{Completeness.v}{955}
\rocqentry{eta_exp}{DTT.NegativeTypes}{Make.eta_exp}{NegativeTypes.v}{20}
\rocqentry{eta_exp_ren}{DTT.Reduction}{Make.eta_exp_ren}{Reduction.v}{279}
\rocqentry{eta_exp_subst}{DTT.NegativeTypes}{Make.eta_exp_subst}{NegativeTypes.v}{62}
\rocqentry{eta_pi_ext}{DTT.TypeFirst}{Make.eta_pi_ext}{TypeFirst.v}{182}
\rocqentry{eta_sigma_ext}{DTT.TypeFirst}{Make.eta_sigma_ext}{TypeFirst.v}{199}
\rocqentry{eta_typing}{DTT.NegativeTypes}{Make.eta_typing}{NegativeTypes.v}{28}
\rocqentry{eta_unit_ext}{DTT.TypeFirst}{Make.eta_unit_ext}{TypeFirst.v}{218}
\rocqentry{etas}{DTT.NegativeTypes}{Make.etas}{NegativeTypes.v}{73}
\rocqentry{etas_cons_intro}{DTT.ParallelEta}{Make.etas_cons_intro}{ParallelEta.v}{574}
\rocqentry{eterm}{DTT.Erasure}{Make.eterm}{Erasure.v}{25}
\rocqentry{eval_ren}{DTT.autosubst.RAsimpl}{eval_ren}{autosubst/RAsimpl.v}{75}
\rocqentry{eval_ren_comp_c}{DTT.autosubst.RAsimpl}{eval_ren_comp_c}{autosubst/RAsimpl.v}{65}
\rocqentry{eval_ren_comp_view}{DTT.autosubst.RAsimpl}{eval_ren_comp_view}{autosubst/RAsimpl.v}{57}
\rocqentry{eval_ren_sound}{DTT.autosubst.RAsimpl}{eval_ren_sound}{autosubst/RAsimpl.v}{141}
\rocqentry{eval_subst}{DTT.autosubst.Ast_rasimpl}{Make.eval_subst}{autosubst/Ast_rasimpl.v}{140}
\rocqentry{eval_subst_comp_c}{DTT.autosubst.Ast_rasimpl}{Make.eval_subst_comp_c}{autosubst/Ast_rasimpl.v}{59}
\rocqentry{eval_subst_comp_view}{DTT.autosubst.Ast_rasimpl}{Make.eval_subst_comp_view}{autosubst/Ast_rasimpl.v}{48}
\rocqentry{eval_subst_compr_c}{DTT.autosubst.Ast_rasimpl}{Make.eval_subst_compr_c}{autosubst/Ast_rasimpl.v}{81}
\rocqentry{eval_subst_compr_view}{DTT.autosubst.Ast_rasimpl}{Make.eval_subst_compr_view}{autosubst/Ast_rasimpl.v}{72}
\rocqentry{eval_subst_rcomp_c}{DTT.autosubst.Ast_rasimpl}{Make.eval_subst_rcomp_c}{autosubst/Ast_rasimpl.v}{102}
\rocqentry{eval_subst_rcomp_view}{DTT.autosubst.Ast_rasimpl}{Make.eval_subst_rcomp_view}{autosubst/Ast_rasimpl.v}{92}
\rocqentry{eval_subst_sound}{DTT.autosubst.Ast_rasimpl}{Make.eval_subst_sound}{autosubst/Ast_rasimpl.v}{264}
\rocqentry{extRen_term}{DTT.autosubst.Ast}{Make.Core.extRen_term}{autosubst/Ast.v}{345}
\rocqentry{ext_term}{DTT.autosubst.Ast}{Make.Core.ext_term}{autosubst/Ast.v}{421}
\rocqentry{force}{DTT.TermFirst}{Make.force}{TermFirst.v}{155}
\rocqentry{force_det}{DTT.TermFirst}{Make.force_det}{TermFirst.v}{176}
\rocqentry{force_pi2_var}{DTT.TermFirst}{Make.force_pi2_var}{TermFirst.v}{234}
\rocqentry{force_ren}{DTT.TermFirst}{Make.force_ren}{TermFirst.v}{221}
\rocqentry{funcomp}{DTT.autosubst.core}{funcomp}{autosubst/core.v}{3}
\rocqentry{funcomp_assoc}{DTT.autosubst.core}{funcomp_assoc}{autosubst/core.v}{6}
\rocqentry{funcomp_morphism}{DTT.autosubst.core}{funcomp_morphism}{autosubst/core.v}{140}
\rocqentry{funcomp_morphism2}{DTT.autosubst.core}{funcomp_morphism2}{autosubst/core.v}{149}
\rocqentry{head_cmp}{DTT.HeadComparison}{Make.head_cmp}{HeadComparison.v}{69}
\rocqentry{head_cmp_canonical_conv}{DTT.HeadComparison}{Make.head_cmp_canonical_conv}{HeadComparison.v}{105}
\rocqentry{head_cmp_per}{DTT.HeadComparison}{Make.head_cmp_per}{HeadComparison.v}{262}
\rocqentry{head_cmp_refl}{DTT.HeadComparison}{Make.head_cmp_refl}{HeadComparison.v}{323}
\rocqentry{head_cmp_whne}{DTT.HeadComparison}{Make.head_cmp_whne}{HeadComparison.v}{232}
\rocqentry{head_cmp_whne_cmp}{DTT.HeadComparison}{Make.head_cmp_whne_cmp}{HeadComparison.v}{242}
\rocqentry{head_cmp_whnf}{DTT.HeadComparison}{Make.head_cmp_whnf}{HeadComparison.v}{251}
\rocqentry{id}{DTT.autosubst.unscoped}{id}{autosubst/unscoped.v}{25}
\rocqentry{idSubst_term}{DTT.autosubst.Ast}{Make.Core.idSubst_term}{autosubst/Ast.v}{281}
\rocqentry{idsRen}{DTT.autosubst.unscoped}{idsRen}{autosubst/unscoped.v}{100}
\rocqentry{instId'_term}{DTT.autosubst.Ast}{Make.Core.instId'_term}{autosubst/Ast.v}{1030}
\rocqentry{instId'_term_pointwise}{DTT.autosubst.Ast}{Make.Core.instId'_term_pointwise}{autosubst/Ast.v}{1035}
\rocqentry{interface}{DTT.autosubst.Ast}{Make.interface}{autosubst/Ast.v}{1202}
\rocqentry{is_intro}{DTT.ParallelEta}{Make.is_intro}{ParallelEta.v}{528}
\rocqentry{is_intro_eta}{DTT.ParallelEta}{Make.is_intro_eta}{ParallelEta.v}{534}
\rocqentry{is_neg_canonical}{DTT.Injectivity}{Make.is_neg_canonical}{Injectivity.v}{33}
\rocqentry{is_neg_canonical_subst}{DTT.NegativeTypes}{Make.is_neg_canonical_subst}{NegativeTypes.v}{48}
\rocqentry{key_lemma}{DTT.Completeness}{Make.key_lemma}{Completeness.v}{32}
\rocqentry{known_head_whnf}{DTT.KeyLemma}{Make.known_head_whnf}{KeyLemma.v}{960}
\rocqentry{lam_body}{DTT.TypeFirst}{Make.lam_body}{TypeFirst.v}{492}
\rocqentry{lam_body_conv}{DTT.TypeFirst}{Make.lam_body_conv}{TypeFirst.v}{500}
\rocqentry{lam_no_red_w}{DTT.KeyLemma}{Make.lam_no_red_w}{KeyLemma.v}{53}
\rocqentry{lam_pi_inv}{DTT.Injectivity}{Make.lam_pi_inv}{Injectivity.v}{106}
\rocqentry{lam_type}{DTT.TypeFirst}{Make.lam_type}{TypeFirst.v}{236}
\rocqentry{lctx}{DTT.TermFirst}{Make.lctx}{TermFirst.v}{206}
\rocqentry{lctx_of}{DTT.TermFirst}{Make.lctx_of}{TermFirst.v}{425}
\rocqentry{lforce}{DTT.TermFirst}{Make.lforce}{TermFirst.v}{417}
\rocqentry{lforce_of}{DTT.TermFirst}{Make.lforce_of}{TermFirst.v}{431}
\rocqentry{lforce_var_complete}{DTT.TermFirst}{Make.lforce_var_complete}{TermFirst.v}{448}
\rocqentry{lforce_var_sound}{DTT.TermFirst}{Make.lforce_var_sound}{TermFirst.v}{436}
\rocqentry{lift}{DTT.Lift}{Make.lift}{Lift.v}{26}
\rocqentry{list_comp}{DTT.autosubst.core}{list_comp}{autosubst/core.v}{39}
\rocqentry{list_ext}{DTT.autosubst.core}{list_ext}{autosubst/core.v}{26}
\rocqentry{list_id}{DTT.autosubst.core}{list_id}{autosubst/core.v}{32}
\rocqentry{lle}{DTT.Lift}{Make.lle}{Lift.v}{21}
\rocqentry{long_unique}{DTT.Completeness}{Make.long_unique}{Completeness.v}{941}
\rocqentry{lower}{DTT.Lift}{Make.lower}{Lift.v}{27}
\rocqentry{lren}{DTT.TermFirst}{Make.lren}{TermFirst.v}{196}
\rocqentry{ltype}{DTT.TermFirst}{Make.ltype}{TermFirst.v}{148}
\rocqentry{lvar}{DTT.TermFirst}{Make.lvar}{TermFirst.v}{209}
\rocqentry{meta_conv}{DTT.BasicMetaTheory}{Make.meta_conv}{BasicMetaTheory.v}{103}
\rocqentry{meta_conv_conv}{DTT.BasicMetaTheory}{Make.meta_conv_conv}{BasicMetaTheory.v}{111}
\rocqentry{meta_conv_peta}{DTT.Reduction}{Make.meta_conv_peta}{Reduction.v}{239}
\rocqentry{meta_lvl}{DTT.BasicMetaTheory}{Make.meta_lvl}{BasicMetaTheory.v}{127}
\rocqentry{meta_rhs_conv}{DTT.BasicMetaTheory}{Make.meta_rhs_conv}{BasicMetaTheory.v}{119}
\rocqentry{nat_refl}{DTT.KeyLemma}{Make.nat_refl}{KeyLemma.v}{387}
\rocqentry{ne_inv}{DTT.LongNormalForms}{Make.ne_inv}{LongNormalForms.v}{337}
\rocqentry{ne_inv_data}{DTT.LongNormalForms}{Make.ne_inv_data}{LongNormalForms.v}{300}
\rocqentry{ne_typing}{DTT.LongNormalForms}{Make.ne_typing}{LongNormalForms.v}{152}
\rocqentry{ne_whne}{DTT.LongNormalForms}{Make.ne_whne}{LongNormalForms.v}{209}
\rocqentry{neg}{DTT.Injectivity}{Make.neg}{Injectivity.v}{232}
\rocqentry{neg_conv}{DTT.Injectivity}{Make.neg_conv}{Injectivity.v}{235}
\rocqentry{neg_forms}{DTT.NegativeTypes}{Make.neg_forms}{NegativeTypes.v}{79}
\rocqentry{neg_forms_conv}{DTT.NegativeTypes}{Make.neg_forms_conv}{NegativeTypes.v}{95}
\rocqentry{neg_inv}{DTT.Injectivity}{Make.neg_inv}{Injectivity.v}{248}
\rocqentry{neg_lvl}{DTT.Injectivity}{Make.neg_lvl}{Injectivity.v}{262}
\rocqentry{neg_nat}{DTT.Injectivity}{Make.neg_nat}{Injectivity.v}{279}
\rocqentry{neg_ren}{DTT.Reduction}{Make.neg_ren}{Reduction.v}{267}
\rocqentry{neg_sort}{DTT.Injectivity}{Make.neg_sort}{Injectivity.v}{293}
\rocqentry{neg_subst}{DTT.NegativeTypes}{Make.neg_subst}{NegativeTypes.v}{82}
\rocqentry{neutral_type_whnf}{DTT.Completeness}{Make.neutral_type_whnf}{Completeness.v}{157}
\rocqentry{nf}{DTT.LongNormalForms}{Make.nf}{LongNormalForms.v}{23}
\rocqentry{nf_conv_ctx}{DTT.LongNormalForms}{Make.nf_conv_ctx}{LongNormalForms.v}{201}
\rocqentry{nf_inv}{DTT.LongNormalForms}{Make.nf_inv}{LongNormalForms.v}{286}
\rocqentry{nf_inv_data}{DTT.LongNormalForms}{Make.nf_inv_data}{LongNormalForms.v}{222}
\rocqentry{nf_inv_whne}{DTT.LongNormalForms}{Make.nf_inv_whne}{LongNormalForms.v}{352}
\rocqentry{nf_ne_conv_ctx}{DTT.LongNormalForms}{Make.nf_ne_conv_ctx}{LongNormalForms.v}{175}
\rocqentry{nf_ne_typing}{DTT.LongNormalForms}{Make.nf_ne_typing}{LongNormalForms.v}{137}
\rocqentry{nf_typing}{DTT.LongNormalForms}{Make.nf_typing}{LongNormalForms.v}{145}
\rocqentry{nlvl}{DTT.Injectivity}{Make.nlvl}{Injectivity.v}{224}
\rocqentry{nlvl_subst}{DTT.NegativeTypes}{Make.nlvl_subst}{NegativeTypes.v}{55}
\rocqentry{nonneg_nat}{DTT.Completeness}{Make.nonneg_nat}{Completeness.v}{114}
\rocqentry{nonneg_sort}{DTT.Injectivity}{Make.nonneg_sort}{Injectivity.v}{307}
\rocqentry{occ}{DTT.WeakHeadFactorisation}{Make.occ}{WeakHeadFactorisation.v}{32}
\rocqentry{occ0}{DTT.WeakHeadFactorisation}{Make.occ0}{WeakHeadFactorisation.v}{46}
\rocqentry{occ0_ren_up}{DTT.WeakHeadFactorisation}{Make.occ0_ren_up}{WeakHeadFactorisation.v}{206}
\rocqentry{occ0_subst_up}{DTT.WeakHeadFactorisation}{Make.occ0_subst_up}{WeakHeadFactorisation.v}{197}
\rocqentry{occ2}{DTT.WeakHeadFactorisation}{Make.occ2}{WeakHeadFactorisation.v}{51}
\rocqentry{occ2_add}{DTT.WeakHeadFactorisation}{Make.occ2_add}{WeakHeadFactorisation.v}{190}
\rocqentry{occ2_mono}{DTT.WeakHeadFactorisation}{Make.occ2_mono}{WeakHeadFactorisation.v}{182}
\rocqentry{occ2_ren_up}{DTT.WeakHeadFactorisation}{Make.occ2_ren_up}{WeakHeadFactorisation.v}{223}
\rocqentry{occ2_subst_up}{DTT.WeakHeadFactorisation}{Make.occ2_subst_up}{WeakHeadFactorisation.v}{213}
\rocqentry{occ_add}{DTT.WeakHeadFactorisation}{Make.occ_add}{WeakHeadFactorisation.v}{95}
\rocqentry{occ_ext}{DTT.WeakHeadFactorisation}{Make.occ_ext}{WeakHeadFactorisation.v}{54}
\rocqentry{occ_mono}{DTT.WeakHeadFactorisation}{Make.occ_mono}{WeakHeadFactorisation.v}{145}
\rocqentry{occ_mul}{DTT.WeakHeadFactorisation}{Make.occ_mul}{WeakHeadFactorisation.v}{117}
\rocqentry{occ_ren}{DTT.WeakHeadFactorisation}{Make.occ_ren}{WeakHeadFactorisation.v}{67}
\rocqentry{occ_scons}{DTT.WeakHeadFactorisation}{Make.occ_scons}{WeakHeadFactorisation.v}{168}
\rocqentry{occ_scons2}{DTT.WeakHeadFactorisation}{Make.occ_scons2}{WeakHeadFactorisation.v}{175}
\rocqentry{occ_subst}{DTT.WeakHeadFactorisation}{Make.occ_subst}{WeakHeadFactorisation.v}{80}
\rocqentry{occ_zero}{DTT.WeakHeadFactorisation}{Make.occ_zero}{WeakHeadFactorisation.v}{139}
\rocqentry{option_comp}{DTT.autosubst.core}{option_comp}{autosubst/core.v}{98}
\rocqentry{option_ext}{DTT.autosubst.core}{option_ext}{autosubst/core.v}{90}
\rocqentry{option_id}{DTT.autosubst.core}{option_id}{autosubst/core.v}{82}
\rocqentry{option_map}{DTT.autosubst.core}{option_map}{autosubst/core.v}{75}
\rocqentry{pair_body}{DTT.TypeFirst}{Make.pair_body}{TypeFirst.v}{496}
\rocqentry{pair_body_conv}{DTT.TypeFirst}{Make.pair_body_conv}{TypeFirst.v}{516}
\rocqentry{pair_conv_annot}{DTT.Injectivity}{Make.pair_conv_annot}{Injectivity.v}{144}
\rocqentry{pair_no_red_w}{DTT.KeyLemma}{Make.pair_no_red_w}{KeyLemma.v}{59}
\rocqentry{pair_sigma_inv}{DTT.Injectivity}{Make.pair_sigma_inv}{Injectivity.v}{123}
\rocqentry{pair_type}{DTT.TypeFirst}{Make.pair_type}{TypeFirst.v}{244}
\rocqentry{pb_beta_app'}{DTT.Reduction}{Make.pb_beta_app'}{Reduction.v}{71}
\rocqentry{pb_beta_rec_succ'}{DTT.Reduction}{Make.pb_beta_rec_succ'}{Reduction.v}{78}
\rocqentry{pbeta_head_cmp}{DTT.KeyLemma}{Make.pbeta_head_cmp}{KeyLemma.v}{205}
\rocqentry{pbeta_star_head_cmp}{DTT.KeyLemma}{Make.pbeta_star_head_cmp}{KeyLemma.v}{220}
\rocqentry{pbeta_whne_cmp}{DTT.KeyLemma}{Make.pbeta_whne_cmp}{KeyLemma.v}{182}
\rocqentry{pbs}{DTT.WeakHeadFactorisation}{Make.pbs}{WeakHeadFactorisation.v}{238}
\rocqentry{pbs_beta_app'}{DTT.WeakHeadFactorisation}{Make.pbs_beta_app'}{WeakHeadFactorisation.v}{286}
\rocqentry{pbs_beta_rec_succ'}{DTT.WeakHeadFactorisation}{Make.pbs_beta_rec_succ'}{WeakHeadFactorisation.v}{295}
\rocqentry{pbs_pred_beta}{DTT.WeakHeadFactorisation}{Make.pbs_pred_beta}{WeakHeadFactorisation.v}{304}
\rocqentry{pbs_ren}{DTT.WeakHeadFactorisation}{Make.pbs_ren}{WeakHeadFactorisation.v}{320}
\rocqentry{pbs_subst}{DTT.WeakHeadFactorisation}{Make.pbs_subst}{WeakHeadFactorisation.v}{371}
\rocqentry{pbs_subst_one}{DTT.WeakHeadFactorisation}{Make.pbs_subst_one}{WeakHeadFactorisation.v}{417}
\rocqentry{pbs_subst_up}{DTT.WeakHeadFactorisation}{Make.pbs_subst_up}{WeakHeadFactorisation.v}{336}
\rocqentry{pbs_subst_up2}{DTT.WeakHeadFactorisation}{Make.pbs_subst_up2}{WeakHeadFactorisation.v}{345}
\rocqentry{pc_app_inv}{DTT.ParallelEta}{Make.pc_app_inv}{ParallelEta.v}{412}
\rocqentry{pc_app_inv_r}{DTT.KeyLemma}{Make.pc_app_inv_r}{KeyLemma.v}{636}
\rocqentry{pc_atom_inv}{DTT.ParallelEta}{Make.pc_atom_inv}{ParallelEta.v}{475}
\rocqentry{pc_lam_inv}{DTT.ParallelEta}{Make.pc_lam_inv}{ParallelEta.v}{400}
\rocqentry{pc_lam_inv_r}{DTT.KeyLemma}{Make.pc_lam_inv_r}{KeyLemma.v}{611}
\rocqentry{pc_pair_inv}{DTT.ParallelEta}{Make.pc_pair_inv}{ParallelEta.v}{425}
\rocqentry{pc_pair_inv_r}{DTT.KeyLemma}{Make.pc_pair_inv_r}{KeyLemma.v}{623}
\rocqentry{pc_pi1_inv}{DTT.ParallelEta}{Make.pc_pi1_inv}{ParallelEta.v}{438}
\rocqentry{pc_pi1_inv_r}{DTT.KeyLemma}{Make.pc_pi1_inv_r}{KeyLemma.v}{649}
\rocqentry{pc_pi2_inv}{DTT.ParallelEta}{Make.pc_pi2_inv}{ParallelEta.v}{450}
\rocqentry{pc_pi2_inv_r}{DTT.KeyLemma}{Make.pc_pi2_inv_r}{KeyLemma.v}{661}
\rocqentry{pc_rec_inv}{DTT.ParallelEta}{Make.pc_rec_inv}{ParallelEta.v}{462}
\rocqentry{pc_rec_inv_r}{DTT.KeyLemma}{Make.pc_rec_inv_r}{KeyLemma.v}{673}
\rocqentry{pc_succ_inv_r}{DTT.KeyLemma}{Make.pc_succ_inv_r}{KeyLemma.v}{693}
\rocqentry{pc_zero_inv_r}{DTT.KeyLemma}{Make.pc_zero_inv_r}{KeyLemma.v}{686}
\rocqentry{pcong}{DTT.ParallelEta}{Make.pcong}{ParallelEta.v}{266}
\rocqentry{pcong_conv}{DTT.ParallelEta}{Make.pcong_conv}{ParallelEta.v}{370}
\rocqentry{pcong_peta}{DTT.ParallelEta}{Make.pcong_peta}{ParallelEta.v}{362}
\rocqentry{peta}{DTT.Reduction}{Make.peta}{Reduction.v}{102}
\rocqentry{peta_conv_sound}{DTT.Reduction}{Make.peta_conv_sound}{Reduction.v}{206}
\rocqentry{peta_conv_ty}{DTT.ParallelEta}{Make.peta_conv_ty}{ParallelEta.v}{231}
\rocqentry{peta_conv_ty_sym}{DTT.ParallelEta}{Make.peta_conv_ty_sym}{ParallelEta.v}{239}
\rocqentry{peta_ctx}{DTT.Reduction}{Make.peta_ctx}{Reduction.v}{232}
\rocqentry{peta_head_cmp_l}{DTT.KeyLemma}{Make.peta_head_cmp_l}{KeyLemma.v}{264}
\rocqentry{peta_head_cmp_r}{DTT.KeyLemma}{Make.peta_head_cmp_r}{KeyLemma.v}{277}
\rocqentry{peta_inv}{DTT.ParallelEta}{Make.peta_inv}{ParallelEta.v}{379}
\rocqentry{peta_nat_cong}{DTT.ParallelEta}{Make.peta_nat_cong}{ParallelEta.v}{491}
\rocqentry{peta_nointro}{DTT.ParallelEta}{Make.peta_nointro}{ParallelEta.v}{583}
\rocqentry{peta_nonneg_pcong}{DTT.KeyLemma}{Make.peta_nonneg_pcong}{KeyLemma.v}{251}
\rocqentry{peta_refl}{DTT.Reduction}{Make.peta_refl}{Reduction.v}{198}
\rocqentry{peta_ren}{DTT.Reduction}{Make.peta_ren}{Reduction.v}{293}
\rocqentry{peta_stack_r}{DTT.ParallelEta}{Make.peta_stack_r}{ParallelEta.v}{249}
\rocqentry{peta_subst}{DTT.ParallelEta}{Make.peta_subst}{ParallelEta.v}{151}
\rocqentry{peta_succ_inv}{DTT.ParallelEta}{Make.peta_succ_inv}{ParallelEta.v}{515}
\rocqentry{peta_typing_l}{DTT.Reduction}{Make.peta_typing_l}{Reduction.v}{218}
\rocqentry{peta_typing_r}{DTT.Reduction}{Make.peta_typing_r}{Reduction.v}{225}
\rocqentry{peta_w}{DTT.KeyLemma}{Make.peta_w}{KeyLemma.v}{394}
\rocqentry{peta_w_star}{DTT.KeyLemma}{Make.peta_w_star}{KeyLemma.v}{561}
\rocqentry{peta_whne_cmp}{DTT.KeyLemma}{Make.peta_whne_cmp}{KeyLemma.v}{237}
\rocqentry{peta_whnf_expansions}{DTT.KeyLemma}{Make.peta_whnf_expansions}{KeyLemma.v}{576}
\rocqentry{peta_whnf_head_cmp}{DTT.KeyLemma}{Make.peta_whnf_head_cmp}{KeyLemma.v}{898}
\rocqentry{peta_zero_inv}{DTT.ParallelEta}{Make.peta_zero_inv}{ParallelEta.v}{503}
\rocqentry{pi1_annot}{DTT.TypeFirst}{Make.pi1_annot}{TypeFirst.v}{314}
\rocqentry{pi1_conv}{DTT.TypeFirst}{Make.pi1_conv}{TypeFirst.v}{270}
\rocqentry{pi1_conv_pair}{DTT.Completeness}{Make.pi1_conv_pair}{Completeness.v}{699}
\rocqentry{pi1_etas_w}{DTT.KeyLemma}{Make.pi1_etas_w}{KeyLemma.v}{343}
\rocqentry{pi1_pair_conv}{DTT.Injectivity}{Make.pi1_pair_conv}{Injectivity.v}{162}
\rocqentry{pi1_pair_inv}{DTT.Injectivity}{Make.pi1_pair_inv}{Injectivity.v}{191}
\rocqentry{pi1_whnf_pair}{DTT.TypeFirst}{Make.pi1_whnf_pair}{TypeFirst.v}{161}
\rocqentry{pi2_conv}{DTT.TypeFirst}{Make.pi2_conv}{TypeFirst.v}{279}
\rocqentry{pi2_conv_pair}{DTT.Completeness}{Make.pi2_conv_pair}{Completeness.v}{712}
\rocqentry{pi2_etas_w}{DTT.KeyLemma}{Make.pi2_etas_w}{KeyLemma.v}{365}
\rocqentry{pi2_pair_inv}{DTT.Injectivity}{Make.pi2_pair_inv}{Injectivity.v}{202}
\rocqentry{pi_inj}{DTT.Injectivity}{Make.pi_inj}{Injectivity.v}{75}
\rocqentry{pi_ty_inv}{DTT.BasicMetaTheory}{Make.pi_ty_inv}{BasicMetaTheory.v}{1252}
\rocqentry{pointwise_forall}{DTT.autosubst.core}{pointwise_forall}{autosubst/core.v}{134}
\rocqentry{pos_or_whne}{DTT.Algorithm}{Make.pos_or_whne}{Algorithm.v}{21}
\rocqentry{pos_or_whne_nonneg}{DTT.Completeness}{Make.pos_or_whne_nonneg}{Completeness.v}{73}
\rocqentry{pre_conv_in_ctx_conv}{DTT.BasicMetaTheory}{Make.pre_conv_in_ctx_conv}{BasicMetaTheory.v}{461}
\rocqentry{pre_conv_in_ctx_ty}{DTT.BasicMetaTheory}{Make.pre_conv_in_ctx_ty}{BasicMetaTheory.v}{447}
\rocqentry{pre_conv_ty_in_ctx_ty}{DTT.BasicMetaTheory}{Make.pre_conv_ty_in_ctx_ty}{BasicMetaTheory.v}{705}
\rocqentry{pre_subst_conv}{DTT.BasicMetaTheory}{Make.pre_subst_conv}{BasicMetaTheory.v}{689}
\rocqentry{pred_be}{DTT.BetaEta}{Make.pred_be}{BetaEta.v}{65}
\rocqentry{pred_be_conv}{DTT.BetaEta}{Make.pred_be_conv}{BetaEta.v}{86}
\rocqentry{pred_be_sound}{DTT.BetaEta}{Make.pred_be_sound}{BetaEta.v}{77}
\rocqentry{pred_beta}{DTT.Reduction}{Make.pred_beta}{Reduction.v}{25}
\rocqentry{pred_beta_atom_inv}{DTT.ParallelBeta}{Make.pred_beta_atom_inv}{ParallelBeta.v}{42}
\rocqentry{pred_beta_conv}{DTT.ParallelBeta}{Make.pred_beta_conv}{ParallelBeta.v}{126}
\rocqentry{pred_beta_lam_inv}{DTT.ParallelBeta}{Make.pred_beta_lam_inv}{ParallelBeta.v}{21}
\rocqentry{pred_beta_pair_inv}{DTT.ParallelBeta}{Make.pred_beta_pair_inv}{ParallelBeta.v}{28}
\rocqentry{pred_beta_pbs}{DTT.WeakHeadFactorisation}{Make.pred_beta_pbs}{WeakHeadFactorisation.v}{311}
\rocqentry{pred_beta_red_w_star}{DTT.WeakHeadFactorisation}{Make.pred_beta_red_w_star}{WeakHeadFactorisation.v}{595}
\rocqentry{pred_beta_refl}{DTT.Reduction}{Make.pred_beta_refl}{Reduction.v}{87}
\rocqentry{pred_beta_ren}{DTT.ParallelBeta}{Make.pred_beta_ren}{ParallelBeta.v}{54}
\rocqentry{pred_beta_star_conv}{DTT.ParallelBeta}{Make.pred_beta_star_conv}{ParallelBeta.v}{175}
\rocqentry{pred_beta_subst}{DTT.ParallelBeta}{Make.pred_beta_subst}{ParallelBeta.v}{78}
\rocqentry{pred_beta_subst_one}{DTT.ParallelBeta}{Make.pred_beta_subst_one}{ParallelBeta.v}{96}
\rocqentry{pred_beta_subst_rel}{DTT.ParallelBeta}{Make.pred_beta_subst_rel}{ParallelBeta.v}{66}
\rocqentry{pred_beta_subst_two}{DTT.ParallelBeta}{Make.pred_beta_subst_two}{ParallelBeta.v}{107}
\rocqentry{pred_beta_subst_up}{DTT.ParallelBeta}{Make.pred_beta_subst_up}{ParallelBeta.v}{69}
\rocqentry{pred_beta_succ_inv}{DTT.ParallelBeta}{Make.pred_beta_succ_inv}{ParallelBeta.v}{35}
\rocqentry{pred_beta_typing}{DTT.ParallelBeta}{Make.pred_beta_typing}{ParallelBeta.v}{167}
\rocqentry{pred_iota}{DTT.WeakHeadFactorisation}{Make.pred_iota}{WeakHeadFactorisation.v}{461}
\rocqentry{pred_iota_pred_beta}{DTT.WeakHeadFactorisation}{Make.pred_iota_pred_beta}{WeakHeadFactorisation.v}{490}
\rocqentry{pred_iota_red_w}{DTT.WeakHeadFactorisation}{Make.pred_iota_red_w}{WeakHeadFactorisation.v}{581}
\rocqentry{pred_iota_shape}{DTT.WeakHeadFactorisation}{Make.pred_iota_shape}{WeakHeadFactorisation.v}{625}
\rocqentry{pred_iota_star_whnf}{DTT.WeakHeadFactorisation}{Make.pred_iota_star_whnf}{WeakHeadFactorisation.v}{659}
\rocqentry{pred_iota_whne}{DTT.WeakHeadFactorisation}{Make.pred_iota_whne}{WeakHeadFactorisation.v}{632}
\rocqentry{pred_iota_whnf}{DTT.WeakHeadFactorisation}{Make.pred_iota_whnf}{WeakHeadFactorisation.v}{642}
\rocqentry{prod_comp}{DTT.autosubst.core}{prod_comp}{autosubst/core.v}{67}
\rocqentry{prod_ext}{DTT.autosubst.core}{prod_ext}{autosubst/core.v}{61}
\rocqentry{prod_id}{DTT.autosubst.core}{prod_id}{autosubst/core.v}{55}
\rocqentry{prod_map}{DTT.autosubst.core}{prod_map}{autosubst/core.v}{48}
\rocqentry{ps_scons_alt}{DTT.ParallelEta}{Make.ps_scons_alt}{ParallelEta.v}{61}
\rocqentry{psucc}{DTT.Typing}{Make.psucc}{Typing.v}{53}
\rocqentry{qren_id_view}{DTT.autosubst.RAsimpl}{qren_id_view}{autosubst/RAsimpl.v}{95}
\rocqentry{qsubst_ren_id_view}{DTT.autosubst.Ast_rasimpl}{Make.qsubst_ren_id_view}{autosubst/Ast_rasimpl.v}{114}
\rocqentry{quoted_nat}{DTT.autosubst.RAsimpl}{quoted_nat}{autosubst/RAsimpl.v}{16}
\rocqentry{quoted_ren}{DTT.autosubst.RAsimpl}{quoted_ren}{autosubst/RAsimpl.v}{21}
\rocqentry{quoted_subst}{DTT.autosubst.Ast_rasimpl}{Make.quoted_subst}{autosubst/Ast_rasimpl.v}{14}
\rocqentry{red_w}{DTT.WeakHeadReduction}{Make.red_w}{WeakHeadReduction.v}{50}
\rocqentry{red_w_conv}{DTT.WeakHeadReduction}{Make.red_w_conv}{WeakHeadReduction.v}{177}
\rocqentry{red_w_det}{DTT.WeakHeadReduction}{Make.red_w_det}{WeakHeadReduction.v}{99}
\rocqentry{red_w_is_intro}{DTT.KeyLemma}{Make.red_w_is_intro}{KeyLemma.v}{701}
\rocqentry{red_w_nf}{DTT.WeakHeadReduction}{Make.red_w_nf}{WeakHeadReduction.v}{94}
\rocqentry{red_w_nf_conv}{DTT.Completeness}{Make.red_w_nf_conv}{Completeness.v}{93}
\rocqentry{red_w_nf_det}{DTT.WeakHeadReduction}{Make.red_w_nf_det}{WeakHeadReduction.v}{159}
\rocqentry{red_w_nf_ren}{DTT.TermFirst}{Make.red_w_nf_ren}{TermFirst.v}{60}
\rocqentry{red_w_nf_ren_inv}{DTT.TermFirst}{Make.red_w_nf_ren_inv}{TermFirst.v}{134}
\rocqentry{red_w_pred_beta}{DTT.WeakHeadFactorisation}{Make.red_w_pred_beta}{WeakHeadFactorisation.v}{436}
\rocqentry{red_w_refl_conv}{DTT.KeyLemma}{Make.red_w_refl_conv}{KeyLemma.v}{708}
\rocqentry{red_w_refl_ctx}{DTT.KeyLemma}{Make.red_w_refl_ctx}{KeyLemma.v}{45}
\rocqentry{red_w_refl_star}{DTT.KeyLemma}{Make.red_w_refl_star}{KeyLemma.v}{38}
\rocqentry{red_w_ren}{DTT.TermFirst}{Make.red_w_ren}{TermFirst.v}{41}
\rocqentry{red_w_ren_inv}{DTT.TermFirst}{Make.red_w_ren_inv}{TermFirst.v}{71}
\rocqentry{red_w_star_conv}{DTT.WeakHeadReduction}{Make.red_w_star_conv}{WeakHeadReduction.v}{221}
\rocqentry{red_w_star_ctx}{DTT.WeakHeadReduction}{Make.red_w_star_ctx}{WeakHeadReduction.v}{78}
\rocqentry{red_w_star_pred_beta_star}{DTT.WeakHeadFactorisation}{Make.red_w_star_pred_beta_star}{WeakHeadFactorisation.v}{447}
\rocqentry{red_w_star_ren_inv}{DTT.TermFirst}{Make.red_w_star_ren_inv}{TermFirst.v}{107}
\rocqentry{red_w_star_ren_inv'}{DTT.TermFirst}{Make.red_w_star_ren_inv'}{TermFirst.v}{121}
\rocqentry{red_w_ty_conv}{DTT.TypeFirst}{Make.red_w_ty_conv}{TypeFirst.v}{139}
\rocqentry{red_w_typing}{DTT.TypeFirst}{Make.red_w_typing}{TypeFirst.v}{260}
\rocqentry{refl_subst}{DTT.BasicMetaTheory}{Make.refl_subst}{BasicMetaTheory.v}{26}
\rocqentry{renRen'_term_pointwise}{DTT.autosubst.Ast}{Make.Core.renRen'_term_pointwise}{autosubst/Ast.v}{881}
\rocqentry{renRen_term}{DTT.autosubst.Ast}{Make.Core.renRen_term}{autosubst/Ast.v}{873}
\rocqentry{renSubst_term}{DTT.autosubst.Ast}{Make.Core.renSubst_term}{autosubst/Ast.v}{889}
\rocqentry{renSubst_term_pointwise}{DTT.autosubst.Ast}{Make.Core.renSubst_term_pointwise}{autosubst/Ast.v}{897}
\rocqentry{ren_subst1}{DTT.TermFirst}{Make.ren_subst1}{TermFirst.v}{215}
\rocqentry{ren_term}{DTT.autosubst.Ast}{Make.Core.ren_term}{autosubst/Ast.v}{190}
\rocqentry{ren_term_morphism}{DTT.autosubst.Ast}{Make.Core.ren_term_morphism}{autosubst/Ast.v}{1122}
\rocqentry{ren_term_morphism2}{DTT.autosubst.Ast}{Make.Core.ren_term_morphism2}{autosubst/Ast.v}{1132}
\rocqentry{ren_up_subst_var0}{DTT.BasicMetaTheory}{Make.ren_up_subst_var0}{BasicMetaTheory.v}{724}
\rocqentry{rfn}{DTT.LongNormalForms}{Make.rfn}{LongNormalForms.v}{134}
\rocqentry{rfn_whn}{DTT.TermFirst}{Make.rfn_whn}{TermFirst.v}{763}
\rocqentry{rinstId'_term}{DTT.autosubst.Ast}{Make.Core.rinstId'_term}{autosubst/Ast.v}{1040}
\rocqentry{rinstId'_term_pointwise}{DTT.autosubst.Ast}{Make.Core.rinstId'_term_pointwise}{autosubst/Ast.v}{1045}
\rocqentry{rinstInst'_term}{DTT.autosubst.Ast}{Make.Core.rinstInst'_term}{autosubst/Ast.v}{1017}
\rocqentry{rinstInst'_term_pointwise}{DTT.autosubst.Ast}{Make.Core.rinstInst'_term_pointwise}{autosubst/Ast.v}{1023}
\rocqentry{rinstInst_up_term_term}{DTT.autosubst.Ast}{Make.Core.rinstInst_up_term_term}{autosubst/Ast.v}{940}
\rocqentry{rinst_inst_term}{DTT.autosubst.Ast}{Make.Core.rinst_inst_term}{autosubst/Ast.v}{951}
\rocqentry{scons}{DTT.autosubst.unscoped}{scons}{autosubst/unscoped.v}{27}
\rocqentry{scons_comp'}{DTT.autosubst.unscoped}{scons_comp'}{autosubst/unscoped.v}{142}
\rocqentry{scons_eta'}{DTT.autosubst.unscoped}{scons_eta'}{autosubst/unscoped.v}{134}
\rocqentry{scons_eta_id'}{DTT.autosubst.unscoped}{scons_eta_id'}{autosubst/unscoped.v}{138}
\rocqentry{scons_morphism}{DTT.autosubst.unscoped}{scons_morphism}{autosubst/unscoped.v}{147}
\rocqentry{scons_morphism2}{DTT.autosubst.unscoped}{scons_morphism2}{autosubst/unscoped.v}{156}
\rocqentry{shape}{DTT.ParallelEta}{Make.shape}{ParallelEta.v}{550}
\rocqentry{shape_canonical}{DTT.ParallelEta}{Make.shape_canonical}{ParallelEta.v}{567}
\rocqentry{shift}{DTT.autosubst.unscoped}{shift}{autosubst/unscoped.v}{21}
\rocqentry{sigma_inj}{DTT.Injectivity}{Make.sigma_inj}{Injectivity.v}{84}
\rocqentry{sigma_ty_inv}{DTT.BasicMetaTheory}{Make.sigma_ty_inv}{BasicMetaTheory.v}{1259}
\rocqentry{size}{DTT.Completeness}{Make.size}{Completeness.v}{757}
\rocqentry{sort_unique}{DTT.BasicMetaTheory}{Make.sort_unique}{BasicMetaTheory.v}{1095}
\rocqentry{sound_eta_pi}{DTT.TypeFirst}{Make.sound_eta_pi}{TypeFirst.v}{443}
\rocqentry{sound_eta_sigma}{DTT.TypeFirst}{Make.sound_eta_sigma}{TypeFirst.v}{461}
\rocqentry{sound_lam}{DTT.TypeFirst}{Make.sound_lam}{TypeFirst.v}{532}
\rocqentry{sound_ne_retype}{DTT.Completeness}{Make.sound_ne_retype}{Completeness.v}{249}
\rocqentry{sound_pair}{DTT.TypeFirst}{Make.sound_pair}{TypeFirst.v}{572}
\rocqentry{sound_pi_ty}{DTT.TypeFirst}{Make.sound_pi_ty}{TypeFirst.v}{397}
\rocqentry{sound_sigma_ty}{DTT.TypeFirst}{Make.sound_sigma_ty}{TypeFirst.v}{411}
\rocqentry{sound_star}{DTT.TypeFirst}{Make.sound_star}{TypeFirst.v}{341}
\rocqentry{sound_succ}{DTT.TypeFirst}{Make.sound_succ}{TypeFirst.v}{361}
\rocqentry{sound_unit_ty}{DTT.TypeFirst}{Make.sound_unit_ty}{TypeFirst.v}{351}
\rocqentry{sound_whne}{DTT.TypeFirst}{Make.sound_whne}{TypeFirst.v}{425}
\rocqentry{sound_whnf_eq}{DTT.TypeFirst}{Make.sound_whnf_eq}{TypeFirst.v}{330}
\rocqentry{star_type}{DTT.TypeFirst}{Make.star_type}{TypeFirst.v}{252}
\rocqentry{stc}{DTT.BetaEta}{Make.stc}{BetaEta.v}{24}
\rocqentry{stc_Pi}{DTT.BetaEta}{Make.stc_Pi}{BetaEta.v}{236}
\rocqentry{stc_Sigma}{DTT.BetaEta}{Make.stc_Sigma}{BetaEta.v}{248}
\rocqentry{stc_app}{DTT.BetaEta}{Make.stc_app}{BetaEta.v}{275}
\rocqentry{stc_conv}{DTT.BetaEta}{Make.stc_conv}{BetaEta.v}{139}
\rocqentry{stc_lam}{DTT.BetaEta}{Make.stc_lam}{BetaEta.v}{260}
\rocqentry{stc_pair}{DTT.BetaEta}{Make.stc_pair}{BetaEta.v}{293}
\rocqentry{stc_pi1}{DTT.BetaEta}{Make.stc_pi1}{BetaEta.v}{311}
\rocqentry{stc_pi2}{DTT.BetaEta}{Make.stc_pi2}{BetaEta.v}{326}
\rocqentry{stc_rec}{DTT.BetaEta}{Make.stc_rec}{BetaEta.v}{341}
\rocqentry{stc_red_ind}{DTT.BetaEta}{Make.stc_red_ind}{BetaEta.v}{163}
\rocqentry{stc_refl}{DTT.BetaEta}{Make.stc_refl}{BetaEta.v}{132}
\rocqentry{stc_rt1n}{DTT.BetaEta}{Make.stc_rt1n}{BetaEta.v}{45}
\rocqentry{stc_sound}{DTT.BetaEta}{Make.stc_sound}{BetaEta.v}{114}
\rocqentry{stc_step}{DTT.BetaEta}{Make.stc_step}{BetaEta.v}{27}
\rocqentry{stc_succ}{DTT.BetaEta}{Make.stc_succ}{BetaEta.v}{226}
\rocqentry{stc_sym}{DTT.BetaEta}{Make.stc_sym}{BetaEta.v}{34}
\rocqentry{stc_typing}{DTT.BetaEta}{Make.stc_typing}{BetaEta.v}{124}
\rocqentry{substRen_term}{DTT.autosubst.Ast}{Make.Core.substRen_term}{autosubst/Ast.v}{905}
\rocqentry{substRen_term_pointwise}{DTT.autosubst.Ast}{Make.Core.substRen_term_pointwise}{autosubst/Ast.v}{913}
\rocqentry{substSubst_term}{DTT.autosubst.Ast}{Make.Core.substSubst_term}{autosubst/Ast.v}{922}
\rocqentry{substSubst_term_pointwise}{DTT.autosubst.Ast}{Make.Core.substSubst_term_pointwise}{autosubst/Ast.v}{930}
\rocqentry{subst_conv}{DTT.BasicMetaTheory}{Make.subst_conv}{BasicMetaTheory.v}{901}
\rocqentry{subst_conv_sort}{DTT.BasicMetaTheory}{Make.subst_conv_sort}{BasicMetaTheory.v}{1117}
\rocqentry{subst_id}{DTT.BasicMetaTheory}{Make.subst_id}{BasicMetaTheory.v}{405}
\rocqentry{subst_one}{DTT.BasicMetaTheory}{Make.subst_one}{BasicMetaTheory.v}{416}
\rocqentry{subst_psucc}{DTT.BasicMetaTheory}{Make.subst_psucc}{BasicMetaTheory.v}{731}
\rocqentry{subst_term}{DTT.autosubst.Ast}{Make.Core.subst_term}{autosubst/Ast.v}{231}
\rocqentry{subst_term_morphism}{DTT.autosubst.Ast}{Make.Core.subst_term_morphism}{autosubst/Ast.v}{1104}
\rocqentry{subst_term_morphism2}{DTT.autosubst.Ast}{Make.Core.subst_term_morphism2}{autosubst/Ast.v}{1114}
\rocqentry{subst_ty}{DTT.BasicMetaTheory}{Make.subst_ty}{BasicMetaTheory.v}{395}
\rocqentry{subst_ty_sort}{DTT.BasicMetaTheory}{Make.subst_ty_sort}{BasicMetaTheory.v}{1108}
\rocqentry{subst_var0_shift}{DTT.BasicMetaTheory}{Make.subst_var0_shift}{BasicMetaTheory.v}{718}
\rocqentry{substs_id}{DTT.BasicMetaTheory}{Make.substs_id}{BasicMetaTheory.v}{576}
\rocqentry{substs_one}{DTT.BasicMetaTheory}{Make.substs_one}{BasicMetaTheory.v}{589}
\rocqentry{succ_whnf}{DTT.Completeness}{Make.succ_whnf}{Completeness.v}{134}
\rocqentry{term}{DTT.autosubst.Ast}{Make.Core.term}{autosubst/Ast.v}{9}
\rocqentry{test_qren_id}{DTT.autosubst.RAsimpl}{test_qren_id}{autosubst/RAsimpl.v}{99}
\rocqentry{test_qsubst_ren_id}{DTT.autosubst.Ast_rasimpl}{Make.test_qsubst_ren_id}{autosubst/Ast_rasimpl.v}{119}
\rocqentry{tm}{DTT.TermFirst}{Make.tm}{TermFirst.v}{255}
\rocqentry{tm_compl}{DTT.TermFirst}{Make.tm_compl}{TermFirst.v}{766}
\rocqentry{tm_complete}{DTT.TermFirst}{Make.tm_complete}{TermFirst.v}{1082}
\rocqentry{tm_complete_gen}{DTT.TermFirst}{Make.tm_complete_gen}{TermFirst.v}{862}
\rocqentry{tm_complete_ne}{DTT.TermFirst}{Make.tm_complete_ne}{TermFirst.v}{795}
\rocqentry{tm_complete_no_unit}{DTT.TermFirst}{Make.tm_complete_no_unit}{TermFirst.v}{1097}
\rocqentry{tm_ne_retype}{DTT.TermFirst}{Make.tm_ne_retype}{TermFirst.v}{780}
\rocqentry{tm_sound}{DTT.TermFirst}{Make.tm_sound}{TermFirst.v}{674}
\rocqentry{tm_sound_gen}{DTT.TermFirst}{Make.tm_sound_gen}{TermFirst.v}{523}
\rocqentry{tpbeta}{DTT.BetaEta}{Make.tpbeta}{BetaEta.v}{59}
\rocqentry{trel}{DTT.BetaEta}{Make.trel}{BetaEta.v}{20}
\rocqentry{tshape}{DTT.ParallelEta}{Make.tshape}{ParallelEta.v}{543}
\rocqentry{ty}{DTT.TypeFirst}{Make.ty}{TypeFirst.v}{34}
\rocqentry{ty_compl}{DTT.TypeFirst}{Make.ty_compl}{TypeFirst.v}{772}
\rocqentry{ty_complete}{DTT.TypeFirst}{Make.ty_complete}{TypeFirst.v}{952}
\rocqentry{ty_complete_gen}{DTT.TypeFirst}{Make.ty_complete_gen}{TypeFirst.v}{861}
\rocqentry{ty_complete_ne}{DTT.TypeFirst}{Make.ty_complete_ne}{TypeFirst.v}{791}
\rocqentry{ty_conv_ext}{DTT.BasicMetaTheory}{Make.ty_conv_ext}{BasicMetaTheory.v}{1192}
\rocqentry{ty_ne_retype}{DTT.TypeFirst}{Make.ty_ne_retype}{TypeFirst.v}{780}
\rocqentry{ty_sound}{DTT.TypeFirst}{Make.ty_sound}{TypeFirst.v}{756}
\rocqentry{ty_sound_gen}{DTT.TypeFirst}{Make.ty_sound_gen}{TypeFirst.v}{644}
\rocqentry{ty_weak}{DTT.BasicMetaTheory}{Make.ty_weak}{BasicMetaTheory.v}{1228}
\rocqentry{type_Lift}{DTT.Lift}{Make.type_Lift}{Lift.v}{44}
\rocqentry{type_inv}{DTT.BasicMetaTheory}{Make.type_inv}{BasicMetaTheory.v}{1048}
\rocqentry{type_inv_data}{DTT.BasicMetaTheory}{Make.type_inv_data}{BasicMetaTheory.v}{960}
\rocqentry{type_lift}{DTT.Lift}{Make.type_lift}{Lift.v}{51}
\rocqentry{type_lower}{DTT.Lift}{Make.type_lower}{Lift.v}{67}
\rocqentry{type_ren}{DTT.BasicMetaTheory}{Make.type_ren}{BasicMetaTheory.v}{247}
\rocqentry{type_sort_unique}{DTT.BasicMetaTheory}{Make.type_sort_unique}{BasicMetaTheory.v}{1078}
\rocqentry{type_unique}{DTT.BetaEta}{Make.type_unique}{BetaEta.v}{150}
\rocqentry{typing}{DTT.Typing}{Make.typing}{Typing.v}{55}
\rocqentry{typing_conversion_ren}{DTT.BasicMetaTheory}{Make.typing_conversion_ren}{BasicMetaTheory.v}{211}
\rocqentry{typing_conversion_subst}{DTT.BasicMetaTheory}{Make.typing_conversion_subst}{BasicMetaTheory.v}{358}
\rocqentry{unit_on_unit}{DTT.BasicMetaTheory}{Make.unit_on_unit}{BasicMetaTheory.v}{1274}
\rocqentry{unit_on_unit_type}{DTT.BasicMetaTheory}{Make.unit_on_unit_type}{BasicMetaTheory.v}{1282}
\rocqentry{unquote_nat}{DTT.autosubst.RAsimpl}{unquote_nat}{autosubst/RAsimpl.v}{28}
\rocqentry{unquote_ren}{DTT.autosubst.RAsimpl}{unquote_ren}{autosubst/RAsimpl.v}{35}
\rocqentry{unquote_subst}{DTT.autosubst.Ast_rasimpl}{Make.unquote_subst}{autosubst/Ast_rasimpl.v}{28}
\rocqentry{upExtRen_term_term}{DTT.autosubst.Ast}{Make.Core.upExtRen_term_term}{autosubst/Ast.v}{335}
\rocqentry{upExt_term_term}{DTT.autosubst.Ast}{Make.Core.upExt_term_term}{autosubst/Ast.v}{410}
\rocqentry{upId_term_term}{DTT.autosubst.Ast}{Make.Core.upId_term_term}{autosubst/Ast.v}{271}
\rocqentry{upRen_term_term}{DTT.autosubst.Ast}{Make.Core.upRen_term_term}{autosubst/Ast.v}{185}
\rocqentry{up_allfv}{DTT.autosubst.unscoped}{up_allfv}{autosubst/unscoped.v}{166}
\rocqentry{up_ren}{DTT.autosubst.unscoped}{up_ren}{autosubst/unscoped.v}{121}
\rocqentry{up_ren_inj}{DTT.Untyped}{Make.up_ren_inj}{Untyped.v}{162}
\rocqentry{up_ren_ren}{DTT.autosubst.unscoped}{up_ren_ren}{autosubst/unscoped.v}{125}
\rocqentry{up_ren_ren_term_term}{DTT.autosubst.Ast}{Make.Core.up_ren_ren_term_term}{autosubst/Ast.v}{486}
\rocqentry{up_ren_subst_term_term}{DTT.autosubst.Ast}{Make.Core.up_ren_subst_term_term}{autosubst/Ast.v}{572}
\rocqentry{up_subst_ren_term_term}{DTT.autosubst.Ast}{Make.Core.up_subst_ren_term_term}{autosubst/Ast.v}{664}
\rocqentry{up_subst_subst_term_term}{DTT.autosubst.Ast}{Make.Core.up_subst_subst_term_term}{autosubst/Ast.v}{767}
\rocqentry{up_term_term}{DTT.autosubst.Ast}{Make.Core.up_term_term}{autosubst/Ast.v}{226}
\rocqentry{ut}{DTT.Untyped}{Make.ut}{Untyped.v}{30}
\rocqentry{ut_complete}{DTT.Untyped}{Make.ut_complete}{Untyped.v}{397}
\rocqentry{ut_of_tm}{DTT.Untyped}{Make.ut_of_tm}{Untyped.v}{240}
\rocqentry{ut_ren_inv}{DTT.Untyped}{Make.ut_ren_inv}{Untyped.v}{196}
\rocqentry{ut_sound}{DTT.Untyped}{Make.ut_sound}{Untyped.v}{384}
\rocqentry{ut_sound_gen}{DTT.Untyped}{Make.ut_sound_gen}{Untyped.v}{290}
\rocqentry{ut_whne_inv}{DTT.Untyped}{Make.ut_whne_inv}{Untyped.v}{180}
\rocqentry{valid_varty}{DTT.BasicMetaTheory}{Make.valid_varty}{BasicMetaTheory.v}{475}
\rocqentry{validity_conv_ctx}{DTT.BasicMetaTheory}{Make.validity_conv_ctx}{BasicMetaTheory.v}{158}
\rocqentry{validity_conv_left}{DTT.BasicMetaTheory}{Make.validity_conv_left}{BasicMetaTheory.v}{871}
\rocqentry{validity_conv_right}{DTT.BasicMetaTheory}{Make.validity_conv_right}{BasicMetaTheory.v}{878}
\rocqentry{validity_ctx}{DTT.BasicMetaTheory}{Make.validity_ctx}{BasicMetaTheory.v}{139}
\rocqentry{validity_ctx_conv_left}{DTT.BasicMetaTheory}{Make.validity_ctx_conv_left}{BasicMetaTheory.v}{913}
\rocqentry{validity_ctx_conv_right}{DTT.BasicMetaTheory}{Make.validity_ctx_conv_right}{BasicMetaTheory.v}{933}
\rocqentry{validity_gen}{DTT.BasicMetaTheory}{Make.validity_gen}{BasicMetaTheory.v}{750}
\rocqentry{validity_subst_conv_left}{DTT.BasicMetaTheory}{Make.validity_subst_conv_left}{BasicMetaTheory.v}{893}
\rocqentry{validity_ty_ctx}{DTT.BasicMetaTheory}{Make.validity_ty_ctx}{BasicMetaTheory.v}{151}
\rocqentry{validity_ty_ty}{DTT.BasicMetaTheory}{Make.validity_ty_ty}{BasicMetaTheory.v}{885}
\rocqentry{varL'_term}{DTT.autosubst.Ast}{Make.Core.varL'_term}{autosubst/Ast.v}{1051}
\rocqentry{varL'_term_pointwise}{DTT.autosubst.Ast}{Make.Core.varL'_term_pointwise}{autosubst/Ast.v}{1057}
\rocqentry{varLRen'_term}{DTT.autosubst.Ast}{Make.Core.varLRen'_term}{autosubst/Ast.v}{1063}
\rocqentry{varLRen'_term_pointwise}{DTT.autosubst.Ast}{Make.Core.varLRen'_term_pointwise}{autosubst/Ast.v}{1069}
\rocqentry{var_unique}{DTT.BasicMetaTheory}{Make.var_unique}{BasicMetaTheory.v}{1063}
\rocqentry{var_zero}{DTT.autosubst.unscoped}{var_zero}{autosubst/unscoped.v}{23}
\rocqentry{varty}{DTT.Typing}{Make.varty}{Typing.v}{46}
\rocqentry{vartyS_eq}{DTT.BasicMetaTheory}{Make.vartyS_eq}{BasicMetaTheory.v}{171}
\rocqentry{varty_conv_ctx}{DTT.LongNormalForms}{Make.varty_conv_ctx}{LongNormalForms.v}{161}
\rocqentry{varty_conv_substs}{DTT.BasicMetaTheory}{Make.varty_conv_substs}{BasicMetaTheory.v}{599}
\rocqentry{varty_meta}{DTT.BasicMetaTheory}{Make.varty_meta}{BasicMetaTheory.v}{37}
\rocqentry{varty_ps_subst}{DTT.ParallelEta}{Make.varty_ps_subst}{ParallelEta.v}{117}
\rocqentry{varty_ren}{DTT.BasicMetaTheory}{Make.varty_ren}{BasicMetaTheory.v}{71}
\rocqentry{varty_subst}{DTT.BasicMetaTheory}{Make.varty_subst}{BasicMetaTheory.v}{337}
\rocqentry{w_eta_comm}{DTT.KeyLemma}{Make.w_eta_comm}{KeyLemma.v}{594}
\rocqentry{w_eta_post}{DTT.KeyLemma}{Make.w_eta_post}{KeyLemma.v}{911}
\rocqentry{w_fact}{DTT.WeakHeadFactorisation}{Make.w_fact}{WeakHeadFactorisation.v}{610}
\rocqentry{w_factorisation_pbs}{DTT.WeakHeadFactorisation}{Make.w_factorisation_pbs}{WeakHeadFactorisation.v}{500}
\rocqentry{w_factorisation_pred_beta}{DTT.WeakHeadFactorisation}{Make.w_factorisation_pred_beta}{WeakHeadFactorisation.v}{572}
\rocqentry{w_factorisation_whnf}{DTT.KeyLemma}{Make.w_factorisation_whnf}{KeyLemma.v}{925}
\rocqentry{w_pbeta}{DTT.KeyLemma}{Make.w_pbeta}{KeyLemma.v}{66}
\rocqentry{w_pbeta_star}{DTT.KeyLemma}{Make.w_pbeta_star}{KeyLemma.v}{141}
\rocqentry{w_pbeta_whnf}{DTT.KeyLemma}{Make.w_pbeta_whnf}{KeyLemma.v}{943}
\rocqentry{w_peta}{DTT.KeyLemma}{Make.w_peta}{KeyLemma.v}{873}
\rocqentry{w_peta_cong}{DTT.KeyLemma}{Make.w_peta_cong}{KeyLemma.v}{722}
\rocqentry{w_peta_star}{DTT.KeyLemma}{Make.w_peta_star}{KeyLemma.v}{883}
\rocqentry{well_scons_alt}{DTT.BasicMetaTheory}{Make.well_scons_alt}{BasicMetaTheory.v}{293}
\rocqentry{whn}{DTT.TermFirst}{Make.whn}{TermFirst.v}{687}
\rocqentry{whn_elim}{DTT.TermFirst}{Make.whn_elim}{TermFirst.v}{691}
\rocqentry{whn_no_unit}{DTT.TermFirst}{Make.whn_no_unit}{TermFirst.v}{745}
\rocqentry{whne}{DTT.WeakHeadReduction}{Make.whne}{WeakHeadReduction.v}{23}
\rocqentry{whne_canonical_conv}{DTT.Completeness}{Make.whne_canonical_conv}{Completeness.v}{58}
\rocqentry{whne_cmp}{DTT.HeadComparison}{Make.whne_cmp}{HeadComparison.v}{29}
\rocqentry{whne_cmp_per}{DTT.HeadComparison}{Make.whne_cmp_per}{HeadComparison.v}{137}
\rocqentry{whne_cmp_refl}{DTT.HeadComparison}{Make.whne_cmp_refl}{HeadComparison.v}{312}
\rocqentry{whne_cmp_sound}{DTT.HeadComparison}{Make.whne_cmp_sound}{HeadComparison.v}{184}
\rocqentry{whne_cmp_typing}{DTT.HeadComparison}{Make.whne_cmp_typing}{HeadComparison.v}{200}
\rocqentry{whne_cmp_whne}{DTT.HeadComparison}{Make.whne_cmp_whne}{HeadComparison.v}{128}
\rocqentry{whne_cmp_whne_r}{DTT.HeadComparison}{Make.whne_cmp_whne_r}{HeadComparison.v}{62}
\rocqentry{whne_expansions}{DTT.KeyLemma}{Make.whne_expansions}{KeyLemma.v}{511}
\rocqentry{whne_of_ne}{DTT.Completeness}{Make.whne_of_ne}{Completeness.v}{732}
\rocqentry{whne_red_w}{DTT.WeakHeadReduction}{Make.whne_red_w}{WeakHeadReduction.v}{110}
\rocqentry{whne_red_w_eq}{DTT.Untyped}{Make.whne_red_w_eq}{Untyped.v}{170}
\rocqentry{whne_ren}{DTT.TermFirst}{Make.whne_ren}{TermFirst.v}{26}
\rocqentry{whne_ren_inv}{DTT.TermFirst}{Make.whne_ren_inv}{TermFirst.v}{88}
\rocqentry{whne_whnf}{DTT.Completeness}{Make.whne_whnf}{Completeness.v}{147}
\rocqentry{whnf}{DTT.WeakHeadReduction}{Make.whnf}{WeakHeadReduction.v}{35}
\rocqentry{whnf_injectivity}{DTT.Completeness}{Make.whnf_injectivity}{Completeness.v}{43}
\rocqentry{whnf_nat}{DTT.Completeness}{Make.whnf_nat}{Completeness.v}{189}
\rocqentry{whnf_nonneg}{DTT.KeyLemma}{Make.whnf_nonneg}{KeyLemma.v}{161}
\rocqentry{whnf_pi}{DTT.Completeness}{Make.whnf_pi}{Completeness.v}{197}
\rocqentry{whnf_pi_cases}{DTT.TermFirst}{Make.whnf_pi_cases}{TermFirst.v}{474}
\rocqentry{whnf_red_w}{DTT.WeakHeadReduction}{Make.whnf_red_w}{WeakHeadReduction.v}{119}
\rocqentry{whnf_refl}{DTT.WeakHeadReduction}{Make.whnf_refl}{WeakHeadReduction.v}{133}
\rocqentry{whnf_ren}{DTT.TermFirst}{Make.whnf_ren}{TermFirst.v}{50}
\rocqentry{whnf_ren_inv}{DTT.TermFirst}{Make.whnf_ren_inv}{TermFirst.v}{96}
\rocqentry{whnf_sigma}{DTT.Completeness}{Make.whnf_sigma}{Completeness.v}{205}
\rocqentry{whnf_sigma_cases}{DTT.TermFirst}{Make.whnf_sigma_cases}{TermFirst.v}{486}
\rocqentry{whnf_sort}{DTT.Completeness}{Make.whnf_sort}{Completeness.v}{173}
\rocqentry{whnf_unique}{DTT.WeakHeadReduction}{Make.whnf_unique}{WeakHeadReduction.v}{143}
\rocqentry{whnf_unit}{DTT.Completeness}{Make.whnf_unit}{Completeness.v}{181}
\rocqentry{whnf_unit_cases}{DTT.TermFirst}{Make.whnf_unit_cases}{TermFirst.v}{498}
\rocqentry{zero_whnf}{DTT.Completeness}{Make.zero_whnf}{Completeness.v}{121}
\rocqfileentry{Algorithm.v}{DTT.Algorithm}{Algorithm.v}
\rocqfileentry{BasicMetaTheory.v}{DTT.BasicMetaTheory}{BasicMetaTheory.v}
\rocqfileentry{BetaEta.v}{DTT.BetaEta}{BetaEta.v}
\rocqfileentry{Completeness.v}{DTT.Completeness}{Completeness.v}
\rocqfileentry{Erasure.v}{DTT.Erasure}{Erasure.v}
\rocqfileentry{HeadComparison.v}{DTT.HeadComparison}{HeadComparison.v}
\rocqfileentry{Injectivity.v}{DTT.Injectivity}{Injectivity.v}
\rocqfileentry{Instances.v}{DTT.Instances}{Instances.v}
\rocqfileentry{KeyLemma.v}{DTT.KeyLemma}{KeyLemma.v}
\rocqfileentry{Levels.v}{DTT.Levels}{Levels.v}
\rocqfileentry{Lift.v}{DTT.Lift}{Lift.v}
\rocqfileentry{LongNormalForms.v}{DTT.LongNormalForms}{LongNormalForms.v}
\rocqfileentry{NegativeTypes.v}{DTT.NegativeTypes}{NegativeTypes.v}
\rocqfileentry{ParallelBeta.v}{DTT.ParallelBeta}{ParallelBeta.v}
\rocqfileentry{ParallelEta.v}{DTT.ParallelEta}{ParallelEta.v}
\rocqfileentry{Reduction.v}{DTT.Reduction}{Reduction.v}
\rocqfileentry{TermFirst.v}{DTT.TermFirst}{TermFirst.v}
\rocqfileentry{TypeFirst.v}{DTT.TypeFirst}{TypeFirst.v}
\rocqfileentry{Typing.v}{DTT.Typing}{Typing.v}
\rocqfileentry{UnitTypes.v}{DTT.UnitTypes}{UnitTypes.v}
\rocqfileentry{Untyped.v}{DTT.Untyped}{Untyped.v}
\rocqfileentry{Util.v}{DTT.Util}{Util.v}
\rocqfileentry{WeakHeadFactorisation.v}{DTT.WeakHeadFactorisation}{WeakHeadFactorisation.v}
\rocqfileentry{WeakHeadReduction.v}{DTT.WeakHeadReduction}{WeakHeadReduction.v}
\rocqfileentry{autosubst/Ast.v}{DTT.autosubst.Ast}{autosubst/Ast.v}
\rocqfileentry{autosubst/Ast_preamble.v}{DTT.autosubst.Ast_preamble}{autosubst/Ast_preamble.v}
\rocqfileentry{autosubst/Ast_rasimpl.v}{DTT.autosubst.Ast_rasimpl}{autosubst/Ast_rasimpl.v}
\rocqfileentry{autosubst/RAsimpl.v}{DTT.autosubst.RAsimpl}{autosubst/RAsimpl.v}
\rocqfileentry{autosubst/SubstNotations.v}{DTT.autosubst.SubstNotations}{autosubst/SubstNotations.v}
\rocqfileentry{autosubst/core.v}{DTT.autosubst.core}{autosubst/core.v}
\rocqfileentry{autosubst/unscoped.v}{DTT.autosubst.unscoped}{autosubst/unscoped.v}

\newif\ifcompactsubparagraphs
\compactsubparagraphsfalse %
\makeatletter
\ifcompactsubparagraphs
  \newcommand{\mysubparagraph}{\@startsection{subparagraph}{5}{\z@}%
    {1.5ex \@plus .3ex \@minus .2ex}%
    {-1em}%
    {\sffamily\normalsize\bfseries}}
\else
  \newcommand{\mysubparagraph}{\subparagraph}
\fi
\makeatother

\hypersetup{
  colorlinks   = true,
  urlcolor     = violet,
  linkcolor    = violet,
  citecolor    = violet
}

\DeclareDocumentCommand{\Lean}{}{\textsc{Lean}\xspace}

\DeclareDocumentCommand{\Agda}{}{\textsc{Agda}\xspace}

\DeclareDocumentCommand{\Rocq}{}{\textsc{Rocq}\xspace}

\DeclareDocumentCommand{\etal}{}{\textit{et al.\@}\xspace}

\newcommand{\red}{\longrightarrow}
\newcommand{\Reddb}{\mathrel{\Red_\beta^*}}

\newcommand{\Redbe}{\mathrel{\Red_{\beta\eta}}}
\newcommand{\Red}{\Longrightarrow}
\newcommand{\Rede}{\mathrel{\Red_\eta}}
\newcommand{\Redec}{\mathrel{\Red_{\eta^{\circ}}}}
\newcommand{\Redb}{\mathrel{\Red_\beta}}

\newcommand{\iRed}{\Longleftarrow}

\newcommand{\iRede}{\mathrel{{}_{\eta}\!\iRed}}

\newcommand{\convr}{\mathrel{=_{\beta\eta}}}

\definecolor{annotgray}{gray}{0.5}         %
\definecolor{annotbluegray}{HTML}{6A7FA0}  %
\colorlet{annotcolor}{annotbluegray}       %
\newcommand{\annot}[1]{{\color{annotcolor}#1}}

\newcommand{\Univ}[1]{\mathsf{U}_{#1}}
\newcommand{\Pit}[5]{\Pi^{#1,#2}(#3 : #4).\,#5}
\newcommand{\Sigt}[5]{\Sigma^{#1,#2}(#3 : #4).\,#5}
\newcommand{\lam}[6]{\lambda^{\annot{#1,#2}}_{\annot{#4,\,#3.#5}}\,#3.\,#6}
\newcommand{\app}[7]{#6 \mathbin{@^{\annot{#1,#2}}_{\annot{#4,\,#3.#5}}} #7}
\newcommand{\pairt}[7]{\langle #6, #7\rangle^{\annot{#1,#2}}_{\annot{#4,\,#3.#5}}}

\newcommand{\proj}[7]{\pi_{#1}{}^{\annot{#2,#3}}_{\annot{#5,\,#4.#6}}\,#7}
\newcommand{\Unit}{\mathbf{1}}

\newcommand{\Unitl}[1]{\mathbf{1}_{#1}}
\newcommand{\tunitl}[1]{\star_{\annot{#1}}}
\newcommand{\Nat}{\mathsf{N}}
\newcommand{\zero}{\mathsf{0}}
\newcommand{\suc}{\mathsf{S}}
\newcommand{\rec}[8]{\mathsf{rec}^{#1}_{#2.#3}(#4, #5, #6.#7.#8)}

\newcommand{\negh}[3]{\mathsf{neg}(#1, #2, #3)}
\newcommand{\etaexp}[2]{\eta_{#1}(#2)}
\newcommand{\cconv}[3]{#1 \vdash #2 \simeq #3} %

\newcommand{\vdashnf}{\vdash^{\mathsf{nf}}}
\newcommand{\vdashne}{\vdash^{\mathsf{ne}}}
\newcommand{\simne}{\mathrel{\sim^{\mathsf{ne}}}} %
\newcommand{\nf}[4]{#1 \vdash #2 \searrow_{\mathsf{nf}} #3 : #4}
\newcommand{\nfw}[4]{#1 \vdash #2 \searrow_{\mathsf{nf}}^{\mathsf{w}} #3 : #4}
\newcommand{\nfne}[4]{#1 \vdash #2 \searrow_{\mathsf{ne}} #3 : #4}
\newcommand{\nfnew}[4]{#1 \vdash #2 \searrow_{\mathsf{ne}}^{\mathsf{w}} #3 : #4}
\newcommand{\wnf}{\mathrel{\searrow_{\mathsf{w}}}} %
\newcommand{\redw}{\mathrel{\red_{\mathsf{w}}}} %
\newcommand{\reddw}{\mathrel{\red_{\mathsf{w}}^*}} %
\newcommand{\redew}{\mathrel{\red_{\mathsf{w}}^{=}}} %

\newcommand{\vdashty}{\vdash} %
\newcommand{\vdashtm}{\vdash} %
\newcommand{\chk}{\cong} %
\newcommand{\chkne}{\mathrel{\cong_{\mathsf{ne}}}} %
\colorlet{lazycolor}{green!40!black}
\newcommand{\lpia}[1]{{\color{lazycolor}\Pi_1}(#1)} %
\newcommand{\lpib}[2]{{\color{lazycolor}\Pi_2}(#1, #2)}
\newcommand{\lsiga}[1]{{\color{lazycolor}\Sigma_1}(#1)}
\newcommand{\lsigb}[2]{{\color{lazycolor}\Sigma_2}(#1, #2)}
\newcommand{\force}[1]{\lfloor #1 \rfloor} %
\definecolor{forcecolor}{HTML}{FFE7B3} %
\newcommand{\hlforce}[1]{{\setlength{\fboxsep}{2pt}\colorbox{forcecolor}{$\force{#1}$}}} %

\definecolor{plancolor}{HTML}{1F5FAD}

\title{From Reduction-Free to Algorithmic Normalisation in Dependent Type Theory}

\author{Thiago Felicissimo}{Chalmers University of Technology \& University of Gothenburg, Sweden}{thiagof@chalmers.se}{https://orcid.org/0009-0000-1074-9275}{}

\author{Meven Lennon-Bertrand}{ENS Rennes, IRISA, Rennes, France}{meven.lennon-bertrand@inria.fr}{https://orcid.org/0000-0002-7079-8826}{}

\author{Yann Leray}{Inria, Nantes, France}{yann.leray@inria.fr}{https://orcid.org/0009-0005-6461-2801}{}

\authorrunning{T. Felicissimo, M. Lennon-Bertrand, and Y. Leray}

\Copyright{Thiago Felicissimo, Meven Lennon-Bertrand, and Yann Leray}



\category{} %

\relatedversion{} %

\acknowledgements{The first author thanks Thierry Coquand for insightful discussions on this work.}

\EventEditors{John Q. Open and Joan R. Access}
\EventNoEds{2}
\EventLongTitle{42nd Conference on Very Important Topics (CVIT 2016)}
\EventShortTitle{CVIT 2016}
\EventAcronym{CVIT}
\EventYear{2016}
\EventDate{December 24--27, 2016}
\EventLocation{Little Whinging, United Kingdom}
\EventLogo{}
\SeriesVolume{42}
\ArticleNo{23}

\begin{document}

\maketitle

\begin{abstract}
  Type theory implementations decide conversion by means of normalisation algorithms that compute normal forms incrementally, alternating between $\eta$-expansions and weak-head reductions. On the other hand, recent works have proposed conceptual proofs of reduction-free normalisation, an abstract property that does not directly
  justify these algorithms. In this work we show that algorithmic normalisation can be proven from reduction-free normalisation, plus injectivity and disjointness of type formers.  Our analysis isolates the property of completeness of weak-head reduction as the main required lemma, for which we give a proof based on rewriting. We also discuss how our results can be used to justify practical conversion checkers.
  In short, our work bridges the gap between modern normalisation proofs (which focus on the reduction-free statement) and the kinds of checkers found in popular proof assistants such as Lean, Rocq and Agda.
\end{abstract}

\section{Introduction}

\mysubparagraph{Conversion in dependent type theory.}

Many modern proof assistants, such as \Lean, \Agda and \Rocq, are based on \emph{dependent type theories},  formal systems that are both foundations for mathematics as well as programming languages. By adopting a rich typing discipline that allows types to depend on terms, propositions can be represented as certain types, with proofs becoming their inhabitants---a connection  known as the \textit{Curry-Howard correspondence}.%

An essential feature of dependent type theories is \emph{conversion} (also known as \emph{definitional equality}), an equational theory which dictates which terms are to be considered indiscernible.
Simply typed languages also feature a notion of conversion, but the crucial point for dependent types is that conversion impacts typing---after all, lists of length $1+1$ should be identified with the lists of length $2$. As a consequence, the decidability of type checking (and thus of proof checking) relies on that of conversion, which in turn can be shown by establishing \emph{normalisation}. This property allows one to pick canonical representatives for each class of conversion, which can then be compared to decide conversion.

\mysubparagraph{Proving normalisation.}

Because of its important consequences for decidability, proving normalisation is among the central tasks when studying a dependent type theory, attracting a great deal of effort from the community.
Historically, normalisation has been most often established by means of \emph{logical relations} that explicitly talk about how a normal form can be reached from the starting term, and thus provide a strong link to what happens in proof assistant implementations~\cite{10.1093/oso/9780198501275.003.0010,120477.120486,DBLP:conf/lics/AbelCD07,abeldecidabilityconversiontype2018,abel2013normalization,DBLP:conf/cpp/AdjedjLMPP24,10.1145/3747511,Poiret2026}. Indeed, in such implementations one computes a normal form of a term incrementally, by switching between weak-head reductions and $\eta$-expansions, depending on the type.  The historical approach is thus able to establish a stronger property we call \emph{algorithmic normalisation}, stating not only the existence of a normal form but also how it can be practically computed.

Unfortunately, the logical relations required to show normalisation are usually extremely intricate, which often obfuscates the essence of the proof. To address this issue, recent works have proposed \emph{synthetic} approaches for proving normalisation~\cite{Sterling2022,bocquet_et_al:LIPIcs.FSCD.2023.18} in which many technical details are handled by the framework, allowing for more abstract and conceptual proofs. These approaches have been proven to scale to more complex type theories~\cite{Gratzer22,DBLP:conf/lics/SterlingA21,DBLP:journals/corr/abs-2607-11329,DBLP:journals/mscs/GratzerSACB25}, justifying their growing popularity in the type theory community.

Yet, such works have for now fallen short of justifying algorithms implemented in practice. Indeed, because they work on \emph{intrinsic} presentations in which terms are quotiented by conversion, one cannot render explicit the computation steps involved for normalising a term.
Therefore, such works can only prove the \emph{existence} of a normal form, a property called \emph{reduction-free normalisation}, but say nothing about how the normal \mbox{form can be practically computed.}\footnote{
Of course, whenever the normalisation proof is constructive, one could in principle run it to calculate the normal form. Yet, the practical feasibility of this approach seems questionable, and it is not clear how it could be used to justify normalisation algorithms used in practice.} 

In summary, type theorists currently find themselves in an unsatisfying situation, having to choose between more modern and conceptual techniques that are only able to prove reduction-free normalisation, or the historical but highly tedious approach that is able to handle the stronger notion of algorithmic normalisation needed for implementations.

\mysubparagraph{From reduction-free to algorithmic normalisation.}

The main contribution of our work is to solve this unsatisfying situation, by showing how algorithmic normalisation can be proven from reduction-free normalisation. 
We focus on a type theory featuring universes~($\Univ{l}$), natural numbers ($\Nat$), dependent functions ($\Pi$), dependent pairs ($\Sigma$) and unit types ($\Unit$)---the last three equipped with $\eta$-rules, the biggest source of difficulties in our proofs.

Notably, our technique is completely oblivious to the universe hierarchy: our definitions and proofs are parametric on an abstract structure of universe levels, that can be instantiated both with the usual predicative hierarchy and with type-in-type. Handling type-in-type can seem at first useless, given that this theory is not normalising~\cite{girard72,hurkens1995simplification}, yet another interesting aspect of our proof technique is that it is fully \emph{local}: we prove that a term $t$ is algorithmically normalising from the assumption that $t$ alone is reduction-free normalising, and so our result applies even to universe hierarchies that are not globally normalising.

The only additional hypothesis we require is \emph{injectivity and disjointness of type formers} (Hyp.~\ref{hyp:injectivity}): two function types can only be convertible if their domains and codomains also are, $\Nat$ cannot be convertible to a function type, etc.\ This is a reasonable assumption, because it can be proven as a corollary of reduction-free normalisation proofs~\cite{DBLP:journals/tcs/Coquand19,Sterling2022,lmcs:8818,gratzerphd}, or using alternative methods that sidestep normalisation~\cite{carneiro2026inversion}.

\mysubparagraph{The challenge of algorithmic normalisation.}
Normalisation algorithms work by alternating between weak-head reduction and $\eta$-expansion, depending on whether the type is \emph{negative} (meaning that it has an $\eta$-rule) or not. Two representative rules are the following, for function types and successor---presented here in a simplified form---where $t \wnf u$ means that $t$ weak-head normalises to $u$:
\begin{mathpar}
  \inferrule
  {\nf{\Gamma, x : A}{t~x}{v}{B}}
  {\nf{\Gamma}{t}{\lambda x.v}{\Pi(x:A).B}}
  \and
  \inferrule
  {t \wnf \suc\,m \\ \nf{\Gamma}{m}{v}{\Nat}}
  {\nf{\Gamma}{t}{\suc\,v}{\Nat}}
\end{mathpar}

Comparing these two lets us pinpoint the main challenge of showing that $t \searrow_{\textsf{nf}} v$ holds whenever $t$ has a normal form $v$.
In the case of a function $t$ with normal form $\lambda x.v$, the $\eta$-rule automatically gives $t \equiv \lambda x.t~x$, and so $t~x$ has a normal form $v$. Therefore, it suffices to prove that $t~x\searrow_\textsf{nf} v$, which follows by induction hypothesis because the normal form is smaller. In summary, \emph{algorithmic normalisation at negative types comes essentially for free!}
On the other hand, if $t$ is a natural number with normal form $\suc~v$, we need to show that $t$ weak-head normalises to a term of the form $\suc~u$ with $u \equiv v$, which does \emph{not} come so easily.

\mysubparagraph{The key property \& rewriting.}
What this analysis highlights is that the main challenge lies in the  handling of non-negative types, and that these require a key property: the \emph{completeness of weak-head reduction} at such types. This property ensures that, if $t$ is convertible to a weak-head normal form (whnf) $w$, then $t \wnf w'$ for some whnf $w'$ that is ``related'' to $w$:
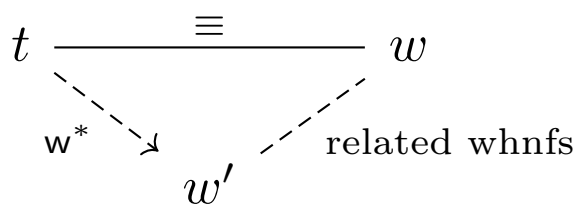
  \begin{center}
    \begin{tikzcd}[column sep=2em, row sep=1.2em, ampersand replacement=\&]
      t \arrow[rr, no head, "\equiv"] \arrow[dr, dashed, "\mathsf{w}^*"'] \& \& w \\
      \& w' \arrow[ur, dashed, no head, "\text{related whnfs}"'] \&
    \end{tikzcd}
  \end{center}
In other words, we need to construct a reduction from a mere
conversion. The former is very constrained, while the latter is much more permissive,
and so this is not \mbox{\emph{a priori} an easy task.}

The technical core of our work lies in the proof of this property, essentially
based on \emph{rewriting}, as it follows from various \emph{commutation} and \emph{postponement} properties. Although rewriting techniques have been important in the history of type theory, especially for proving injectivity and disjointness of type formers (Hyp.~\ref{hyp:injectivity}, mentioned above)~\cite{10.1093/oso/9780198501275.003.0010,barendregt1993lambda,CoquandCC,MetaCoq2025}, they have recently fallen mostly out of fashion due to their lack of flexibility when going beyond $\beta$-rules---although some restricted progress has recently been made~\cite{felicissimo2026confluence}. 
Nevertheless, it turns out that by \emph{assuming} injectivity and disjointness, rewriting techniques become extremely useful to prove other results, even in the presence of $\eta$-rules. 
In short, our work shows that these techniques are as timely as ever, as they allow us to bridge the gap between modern reduction-free results and the implementations of type theories.

\mysubparagraph{From algorithmic normalisation to practical conversion checkers.}

Although algorithmic normalisation is already close to what one finds in implementations, in practice these do not fully normalise then compare terms, but
rather interleave the normalisation and comparison processes~\cite{harper2005equivalence}. This is important to allow for various optimisations, in particular avoiding
unnecessary computation of type information~\cite{120477.120486,Abel2007}. In the last part of this work, we discuss how our techniques can be used to justify such conversion checkers, with increasing degrees of optimisations. Our analysis highlights a tension between the presence of unit types and the need for computing type information, and shows that, in the presence of such types, reduction-free results might not be quite enough to justify some common optimisations.

\mysubparagraph{Outline of the paper.}

\cref{sec:spec} defines the type theory we consider, \cref{sec:algorithm} presents the notions of reduction-free and algorithmic normalisation, and \cref{sec:completeness} proves the latter from the former, using our key lemma: completeness of weak-head reduction. Then, \cref{sec:reduction} gives the rewriting-theoretic preliminaries, used in \cref{sec:known-head} to prove this lemma. Finally, \cref{sec:lazy} explores how our results can be applied to practical conversion checkers.

Our results have been autoformalised (axiom-free) in Rocq---see the declaration at the end of the article for details on how AI was used. Pointers to the formalisation are given throughout the text using the following notation: \rocq{typing}. 
\mbox{Complete definitions can be found in  \cref{app:complete}.}

\section{The type theory}\label{sec:spec}

\begin{figure}
  \fontsize{9.3}{12}\selectfont %
  \expandafter\def\csname mpr@sep\endcsname{1.5em}
  \mprset{andskip=1.5em plus 0.5fil}
  \begin{mathpar}
    \inferrule
    {\vdash \Gamma}
    {\Gamma \vdash \Univ{l} : \Univ{l^+}}
    \and
    \inferrule
    {\vdash \Gamma}
    {\Gamma \vdash \Unitl{l} : \Univ{l}}
    \and
    \inferrule
    {\vdash \Gamma}
    {\Gamma \vdash_l \tunitl{l} : \Unitl{l}}
    \and
    \inferrule
    {\Gamma \vdash A : \Univ{i} \\ \Gamma, x :_i A \vdash B : \Univ{j}}
    {\Gamma \vdash \Pit{i}{j}{x}{A}{B} : \Univ{i \vee j}}
    \\
    \inferrule
    {\Gamma \vdash A : \Univ{i} \\ \Gamma, x :_i A \vdash B : \Univ{j} \\\\ \Gamma, x :_i A \vdash_j t : B}
    {\Gamma \vdash_{i \vee j} \lam{i}{j}{x}{A}{B}{t} : \Pit{i}{j}{x}{A}{B}}
    \and
    \inferrule
    {\Gamma \vdash A : \Univ{i} \\ \Gamma, x :_i A \vdash B : \Univ{j} \\\\ \Gamma \vdash_{i \vee j} t : \Pit{i}{j}{x}{A}{B} \\ \Gamma \vdash_i u : A}
    {\Gamma \vdash_j \app{i}{j}{x}{A}{B}{t}{u} : B[u/x]}
    \\
    \inferrule
    {\Gamma \vdash A : \Univ{i} \\ \Gamma, x :_i A \vdash B : \Univ{j}}
    {\Gamma \vdash \Sigt{i}{j}{x}{A}{B} : \Univ{i \vee j}}
    \and
    \inferrule
    {\Gamma \vdash A : \Univ{i} \\ \Gamma, x :_i A \vdash B : \Univ{j} \\\\ \Gamma \vdash_i a : A \\ \Gamma \vdash_j b : B[a/x]}
    {\Gamma \vdash_{i \vee j} \pairt{i}{j}{x}{A}{B}{a}{b} : \Sigt{i}{j}{x}{A}{B}}
    \\
    \inferrule
    {\Gamma \vdash A : \Univ{i} \\ \Gamma, x :_i A \vdash B : \Univ{j} \\\\ \Gamma \vdash_{i \vee j} t : \Sigt{i}{j}{x}{A}{B}}
    {\Gamma \vdash_i \proj{1}{i}{j}{x}{A}{B}{t} : A}
    \and
    \inferrule
    {\Gamma \vdash A : \Univ{i} \\ \Gamma, x :_i A \vdash B : \Univ{j} \\\\ \Gamma \vdash_{i \vee j} t : \Sigt{i}{j}{x}{A}{B}}
    {\Gamma \vdash_j \proj{2}{i}{j}{x}{A}{B}{t} : B[\proj{1}{i}{j}{x}{A}{B}{t}/x]}
    \\ 
    \inferrule
    {\Gamma \vdash_l t : A \\ \Gamma \vdash A \equiv B : \Univ{l}}
    {\Gamma \vdash_l t : B}
    \and
    \inferrule
    {\Gamma \vdash_l t \equiv u : A \\ \Gamma \vdash A \equiv B : \Univ{l}}
    {\Gamma \vdash_l t \equiv u : B}
    \\
    \inferrule
    {\Gamma \vdash A : \Univ{i} \\ \Gamma, x :_i A \vdash B : \Univ{j} \\\\ \Gamma, x :_i A \vdash_j t : B \\ \Gamma \vdash_i u : A}
    {\Gamma \vdash_j \app{i}{j}{x}{A}{B}{(\lam{i}{j}{x}{A}{B}{t})}{u} \equiv t[u/x] : B[u/x]}
    \and
    \inferrule
    {\Gamma \vdash A : \Univ{i} \\ \Gamma, x :_i A \vdash B : \Univ{j} \\\\ \Gamma \vdash_i a : A \\ \Gamma \vdash_j b : B[a/x]}
    {\Gamma \vdash_i \proj{1}{i}{j}{x}{A}{B}{\pairt{i}{j}{x}{A}{B}{a}{b}} \equiv a : A}
    \and
    \inferrule
    {\Gamma \vdash A : \Univ{i} \\ \Gamma, x :_i A \vdash B : \Univ{j} \\\\ \Gamma \vdash_i a : A \\ \Gamma \vdash_j b : B[a/x]}
    {\Gamma \vdash_j \proj{2}{i}{j}{x}{A}{B}{\pairt{i}{j}{x}{A}{B}{a}{b}} \equiv b : B[a/x]}
    \and
    \inferrule
    {\Gamma \vdash A : \Univ{i} \\ \Gamma, x :_i A \vdash B : \Univ{j} \\\\ \Gamma \vdash_{i \vee j} t : \Pit{i}{j}{x}{A}{B}}
    {\Gamma \vdash_{i \vee j} t \equiv \lam{i}{j}{x}{A}{B}{(\app{i}{j}{x}{A}{B}{t}{x})} : \Pit{i}{j}{x}{A}{B}}
    \and
    \inferrule
    {\Gamma \vdash A : \Univ{i} \\ \Gamma, x :_i A \vdash B : \Univ{j} \\ \Gamma \vdash_{i \vee j} t : \Sigt{i}{j}{x}{A}{B}}
    {\Gamma \vdash_{i \vee j} t \equiv \pairt{i}{j}{x}{A}{B}{\proj{1}{i}{j}{x}{A}{B}{t}}{\proj{2}{i}{j}{x}{A}{B}{t}} : \Sigt{i}{j}{x}{A}{B}}
    \and
    \inferrule
    {\Gamma \vdash_l t : \Unitl{l}}
    {\Gamma \vdash_l t \equiv \tunitl{l} : \Unitl{l}}
  \end{mathpar}
  \caption[Typing and conversion rules]{Typing and conversion rules (excerpt) \rocq{typing}}\label{fig:typing}
\end{figure}

\mysubparagraph{Universe levels.}

Because our development is essentially independent of the universe hierarchy, we parametrise all our definitions by a  \emph{level structure} \rocq{Levels}, given by a set $\mathcal{L}\ni i, j, l,\dots$ of \emph{levels}, a \emph{zero} $0 \in \mathcal{L}$, an injective function $({-})^+:\mathcal{L}\to\mathcal{L}$ we call \emph{successor}, and a function $({-}) \vee ({-}) : \mathcal{L} \times \mathcal{L} \to \mathcal{L}$. Both the usual predicative hierarchy ($\mathcal{L} := \mathbb{N}$) and the inconsistent type-in-type ($\mathcal{L}:=\{*\}$) are instances of this. \rocq{NatLevels,TypeInType}

\mysubparagraph{Typing and conversion.}

For a fixed level structure, \cref{fig:typing} gives the main rules defining the \emph{typing} ($\Gamma\vdash_l t : T$) and \emph{conversion} ($\Gamma\vdash_l t \equiv u : T$) judgements of the theory we consider---we sometimes informally omit the level annotation when it is clear from the context. These judgements are defined as predicates over the following grammar of untyped raw terms: \rocq{term}
  \begin{align*}
    &A, B, P, a, b, t, u, v ::= x \mid \Univ{l}
      \mid \Pit{i}{j}{x}{A}{B} \mid \lam{i}{j}{x}{A}{B}{t} \mid \app{i}{j}{x}{A}{B}{t}{u} \mid \Unitl{l} \mid \tunitl{l} \\
      &\qquad \mid \Sigt{i}{j}{x}{A}{B} \mid \pairt{i}{j}{x}{A}{B}{a}{b} \mid \proj{1}{i}{j}{x}{A}{B}{t} \mid \proj{2}{i}{j}{x}{A}{B}{t} \mid \Nat \mid \zero \mid \suc\,t \mid \rec{l}{z}{P}{t}{a}{x}{y}{b}
  \end{align*}

\mysubparagraph{Fully annotated syntax.}

Observe that we employ here a \emph{fully annotated} syntax, meaning that every term former comes with all level and type parameter annotations---written in {\color{annotbluegray} grayed blue} to distinguish them from the other subterms.  We do so as the annotations ensure that well-typed terms can be organised into initial models for algebraic specifications of the type theory~\cite{uemura2021abstract,DBLP:books/daglib/0067012,brunerie2019formalization}, giving a strong correspondence with semantics. 
Moreover, in the absence of annotations some basic  properties that would otherwise be easy (such as uniqueness of types) require 
strong assumptions about the theory or might even fail.

Nevertheless, from a computational perspective, annotations are completely irrelevant: we will observe in \cref{sec:algorithm} and \cref{sec:lazy} that they can be safely omitted in implementations of our algorithms, justifying the more compact representation of terms found in proof assistants. We sometimes also omit annotations in examples to improve clarity.

\mysubparagraph{Type formers.}

Besides universes $\Univ{l}$ and natural numbers $\Nat$, our theory features dependent function types $\Pit{i}{j}{x}{A}{B}$, dependent pair types $\Sigt{i}{j}{x}{A}{B}$ and unit types $\Unitl{l} $, all three with $\eta$-rules. Actually, because some results of \cref{sec:lazy} only hold in the absence of unit types, our development is done parametrically on their inclusion: unless explicitly stated otherwise, any stated result holds both for the theory with or without unit. \rocq{UnitTypes} 

\begin{remark}[Lift types]
  Although our theory does not feature cumulativity, a weak, explicit version can be simulated in the presence of unit types. Indeed, defining $i \leq j$ to mean $j = j \lor i$,
  given a type $A : \Univ{i}$ and level $j$ such that $i \leq j$, we have the type $\textsf{Lift}_j(A) := \Sigt{j}{i}{\_}{\Unitl{j}}{A}$ in $\Univ{j}$ which is \emph{definitionally isomorphic} to $A$, meaning there are functions between them whose compositions both ways are convertible to the identity \rocq{Lift.v}.
\end{remark}

\mysubparagraph{Basic metatheory.}

As usual, our type theory satisfies the following standard metatheoretic properties~\rocq{BasicMetaTheory.v}, often used without announcement. 
For their statement, we extend typing and conversion to substitutions and contexts in the expected way.
  \begin{description}
    \item[Stability under substitution] If $\vdash\Delta$ and $\Delta \vdash \sigma : \Gamma$ and  $\Gamma \vdash_l t : A$ then $\Delta \vdash_l t[\sigma] : A[\sigma]$, and similarly for conversion. %
    \item[Context conversion]   If $\vdash \Gamma \equiv \Delta$ and $\Gamma \vdash_l t : A$ then  $\Delta \vdash_l t : A$, \mbox{and similarly for conversion.}%
    \item[Validity] If $\Gamma \vdash_l t : A$, then $\vdash \Gamma$ and $\Gamma \vdash A : \Univ{l}$. If $\Gamma \vdash_l t_1 \equiv t_2 : A$, \mbox{then $\Gamma \vdash_l t_i: A$  for $i=1,2$.}%
    \item[Uniqueness of types] If $\Gamma \vdash_l t : A$ and $\Gamma \vdash_{l'} t : A'$, then $l = l'$ and $\Gamma \vdash A \equiv A' : \Univ{l}$. %
  \end{description}

\mysubparagraph{Injectivity and disjointness of type formers.}

Let us say that a term $C$ is a \emph{canonical type} when it is headed by a type former~\rocq{canonical}, and that two such canonical types $C$ and $C'$ are  \emph{componentwise convertible} at $\Gamma$, written $\cconv{\Gamma}{C}{C'}$~\rocq{canonical_conv}, when they are headed by the same type former with equal levels and convertible components.

With this definition in place, we can state the central assumption used in this work:

\begin{hypothesis}[Injectivity and disjointness of type formers]\label[hypothesis]{hyp:injectivity} \rocq{Injectivity}
  If $C$ and $C'$ are canonical types such that $\Gamma \vdash C \equiv C' : \Univ{l}$, then $\cconv{\Gamma}{C}{C'}$.
\end{hypothesis}

Unlike the basic properties discussed before, \cref{hyp:injectivity} is a  non-trivial property that might not hold, as in the case of extensional type theory (ETT)~\cite{AngiuliGratzer,winterhalter:tel-05425836}. Nevertheless, it can be shown as a corollary of logical relations for normalisation, or with the recent domain-theoretic approach of Carneiro~\etal~\cite{carneiro2026inversion}, that has the advantage of handling both non-normalising theories (such as type-in-type) and all $\eta$-rules (unlike confluence techniques). We heavily use \cref{hyp:injectivity} throughout this work, although any such uses are explicitly marked in  statements.

\mysubparagraph{Positive and negative types.}

In type theory, types that feature $\eta$-rules are often classified as \emph{negative}.
More formally, let us say that a \emph{negative canonical type} $\nu$~\rocq{is_neg_canonical} is a type of the form $\Pit{i}{j}{x}{A}{B}$ or $ \Sigt{i}{j}{x}{A}{B}$ or $\Unitl{l}$, and that a type $T$ is \emph{negative} in $\Gamma$ with canonical form $\nu$, written $\negh{\Gamma}{T}{\nu}$~\rocq{neg}, if $\Gamma \vdash T \equiv \nu : \Univ{\ell_\nu}$---where $\ell_\nu$ is the level of $\nu$, that can be calculated purely syntactically from it~\rocq{nlvl}. A type $T$ is said to be \emph{non-negative} (at $\Gamma$) if it is not negative with any $\nu$.

Conversely, $\Univ{l}$  and $\Nat$ are called  \emph{positive canonical types}, and a type convertible to one of these is called \emph{positive}. Importantly, it is \emph{not} the case that every type is either positive or negative: a type can be a variable from the context, or even a non-normalising term.

\mysubparagraph{Weak-head reduction.}

\begin{figure}
  \fontsize{9.3}{12}\selectfont %
  \begin{mathpar}
    \inferrule
    { }
    {\app{i}{j}{x}{A}{B}{(\lam{i'}{j'}{x}{A'}{B'}{t})}{u} \redw t[u/x]}
    \and
    \inferrule
    { }
    {\rec{l}{z}{P}{\suc\,n}{a}{x}{y}{b} \redw b[n/x, \rec{l}{z}{P}{n}{a}{x}{y}{b}/y]}
    \and
    \inferrule
    {k \in \{1, 2\}}
    {\proj{k}{i}{j}{x}{A}{B}{\pairt{i'}{j'}{x}{A'}{B'}{t_1}{t_2}} \redw t_k}
    \and
    \inferrule
    { }
    {\rec{l}{z}{P}{\zero}{a}{x}{y}{b} \redw a}
    \and
    \inferrule
    {t \redw t' \\ k \in \{1, 2\}}
    {\proj{k}{i}{j}{x}{A}{B}{t} \redw \proj{k}{i}{j}{x}{A}{B}{t'}}
    \and
    \inferrule
    {t \redw t'}
    {\app{i}{j}{x}{A}{B}{t}{u} \redw \app{i}{j}{x}{A}{B}{t'}{u}}
    \and
    \inferrule
    {n \redw n'}
    {\rec{l}{z}{P}{n}{a}{x}{y}{b} \redw \rec{l}{z}{P}{n'}{a}{x}{y}{b}}
  \end{mathpar}
  \caption{Weak-head reduction \rocq{red_w}}\label{fig:w}
\end{figure}

Although not part of the definition of the type theory, we use throughout this work the notion of \emph{weak-head reduction} $ t \redw u$ \rocq{red_w}, defined by the rules in \cref{fig:w}. As usual, it is generated by $\beta$-reduction rules and, for each eliminator, a rule allowing to reduce inside its principal argument.
We also define \emph{weak-head neutrals} (whnes, also known as \emph{spines}) and \emph{weak-head normal forms} (whnfs) by the following grammars, where $C$ stands for a canonical type: \rocq{whne,whnf}
\begin{align*}
  s, S &::= x \mid \app{i}{j}{z}{A}{B}{s}{t} \mid \proj{k}{i}{j}{z}{A}{B}{s} \mid \rec{l}{z}{P}{s}{a}{x}{y}{b}
  && \text{(weak-head neutrals)}\\
  w &::= C \mid \lam{i}{j}{x}{A}{B}{t} \mid \pairt{i}{j}{x}{A}{B}{a}{b} \mid \tunitl{l} \mid \zero \mid \suc\,t \mid s
  && \text{(weak-head normal forms)}
\end{align*}

In words, a whne is a stack of eliminations stuck on a variable, whereas a whnf is either a canonical type, a term headed by some constructor, or a whne.
We write $\redew$ and $\reddw$ respectively for the reflexive and reflexive-transitive closures of $\redw$, and $t \wnf u$ when $t \reddw u$ with $u$ a whnf~\rocq{red_w_nf}. We establish that $\redw$ is deterministic~\rocq{red_w_det}---and hence, so is $\wnf$~\rocq{red_w_nf_det}---and satisfies subject reduction:

\begin{restatable}[Subject reduction for weak-head reduction]{lemma}{lemwsr}\label{lem:w-sr} \rocq{red_w_conv}
  Assume \cref{hyp:injectivity}. If $\Gamma \vdash_l t : T$ and $t \redw t'$, then $\Gamma \vdash_l t \equiv t' : T$.
\end{restatable}

Finally, we introduce relations allowing to state that two whnfs/whnes are the same up to convertible arguments. Given two terms $t$ and $u$, we write: (1) $\Gamma\vdash t \simne u$~\rocq{whne_cmp} when they are either the same variable, or the same elimination form, with the principal arguments related by $\simne$ and other arguments pairwise related by conversion; (2)~$\Gamma\vdash t \sim u$~\rocq{head_cmp} when they are related either by $\simeq$ or $\simne$, or headed by the same constructor form with convertible arguments. %
These relations are both symmetric and transitive~\rocq{whne_cmp_per,head_cmp_per}, reflexive over well-typed whnes/whnfs~\rocq{whne_cmp_refl,head_cmp_refl}, and imply the compared arguments are whnes/whnfs~\rocq{whne_cmp_whne,head_cmp_whnf}.

\section{Notions of normalisation}\label{sec:algorithm}

\subsection{Reduction-free normalisation}\label{sec:nf}\label{sec:long-nf-def}

\begin{figure}
  \fontsize{9.3}{12}\selectfont %
  \setlength{\fboxsep}{2pt}
  \fbox{$\Gamma \vdashnf_l v : T$}
  \begin{mathpar}
    \inferrule
    {\vdash \Gamma}
    {\Gamma \vdashnf \Univ{l} : \Univ{l^+}}
    \and
    \inferrule
    {\Gamma \vdashnf A : \Univ{i} \\ \Gamma, x :_i A \vdashnf B : \Univ{j}}
    {\Gamma \vdashnf \Pit{i}{j}{x}{A}{B} : \Univ{i \vee j}}
    \and
    \inferrule
    {\Gamma \vdashnf A : \Univ{i} \\ \Gamma, x :_i A \vdashnf B : \Univ{j}}
    {\Gamma \vdashnf \Sigt{i}{j}{x}{A}{B} : \Univ{i \vee j}}
    \\
    \inferrule
    {\vdash \Gamma}
    {\Gamma \vdashnf \Unitl{l} : \Univ{l}}
    \and
    \inferrule
    {\vdash \Gamma}
    {\Gamma \vdashnf \Nat : \Univ{0}}
    \and
    \inferrule
    {\vdash \Gamma}
    {\Gamma \vdashnf_l \tunitl{l} : \Unitl{l}}
    \and
    \inferrule
    {\vdash \Gamma}
    {\Gamma \vdashnf_0 \zero : \Nat}
    \and
    \inferrule
    {\Gamma \vdashnf_0 v : \Nat}
    {\Gamma \vdashnf_0 \suc\,v : \Nat}
    \\
    \inferrule
    {\Gamma \vdash A : \Univ{i} \\ \Gamma, x :_i A \vdash B : \Univ{j} \\\\ \Gamma, x :_i A \vdashnf_j v : B}
    {\Gamma \vdashnf_{i \vee j} \lam{i}{j}{x}{A}{B}{v} : \Pit{i}{j}{x}{A}{B}}
    \and
    \inferrule
    {\Gamma \vdash A : \Univ{i} \\ \Gamma, x :_i A \vdash B : \Univ{j} \\\\ \Gamma \vdashnf_i v_1 : A \\ \Gamma \vdashnf_j v_2 : B[v_1/x]}
    {\Gamma \vdashnf_{i \vee j} \pairt{i}{j}{x}{A}{B}{v_1}{v_2} : \Sigt{i}{j}{x}{A}{B}}
    \\
    \inferrule
    {\Gamma \vdashne_l n : T \\ \text{$T$ is a positive canonical type or a whne}}
    {\Gamma \vdashnf_l n : T}
    \and
    \inferrule
    {\Gamma \vdashnf_l v : T \\ \Gamma \vdash T \equiv T' : \Univ{l}}
    {\Gamma \vdashnf_l v : T'}
  \end{mathpar}
  \fbox{$\Gamma \vdashne_l n : T$}
  \begin{mathpar}
    \inferrule
    {\vdash \Gamma \\ (x :_l A) \in \Gamma}
    {\Gamma \vdashne_l x : A}
    \and
    \inferrule
    {\Gamma \vdashne_l n : T \\\\ \Gamma \vdash T \equiv T' : \Univ{l}}
    {\Gamma \vdashne_l n : T'}
    \and
    \inferrule
    {\Gamma \vdash A : \Univ{i} \\ \Gamma, x :_i A \vdash B : \Univ{j} \\\\
     \Gamma \vdashne_{i \vee j} n : \Pit{i}{j}{x}{A}{B} \\ \Gamma \vdashnf_i v : A}
    {\Gamma \vdashne_j \app{i}{j}{x}{A}{B}{n}{v} : B[v/x]}
    \\
    \inferrule
    {\Gamma \vdash A : \Univ{i} \\ \Gamma, x :_i A \vdash B : \Univ{j} \\\\ \Gamma \vdashne_{i \vee j} n : \Sigt{i}{j}{x}{A}{B}}
    {\Gamma \vdashne_i \proj{1}{i}{j}{x}{A}{B}{n} : A}
    \and
    \inferrule
    {\Gamma \vdash A : \Univ{i} \\ \Gamma, x :_i A \vdash B : \Univ{j} \\\\ \Gamma \vdashne_{i \vee j} n : \Sigt{i}{j}{x}{A}{B}}
    {\Gamma \vdashne_j \proj{2}{i}{j}{x}{A}{B}{n} : B[\proj{1}{i}{j}{x}{A}{B}{n}/x]}
    \\
    \inferrule
    {\Gamma, z :_0 \Nat \vdashnf P : \Univ{l} \\ \Gamma \vdashne_0 n : \Nat \\ \Gamma \vdashnf_l v_1 : P[\zero/z] \\\\ \Gamma, x :_0 \Nat, y :_l P[x/z] \vdashnf_l v_2 : P[\suc\,x/z]}
    {\Gamma \vdashne_l \rec{l}{z}{P}{n}{v_1}{x}{y}{v_2} : P[n/z]}
  \end{mathpar}
  \caption{Normal forms and neutrals \rocq{whne,pos_or_whne,nf}}\label{fig:long-nf}
\end{figure}

\cref{fig:long-nf} inductively defines the judgements $\Gamma \vdashnf_l t : T$ and $\Gamma \vdashne_l t : T$, carving out the \emph{normal forms} and the \emph{neutrals} respectively. A neutral is either a variable or another neutral stuck on an elimination whose arguments are normal forms. A normal form is either (1) a constructor form of the corresponding type where all (non-annotation) arguments are also normal, or (2) a neutral, provided that its type is either a positive canonical one or a whne. Hence, a neutral at a negative type is never normal, which ensures that normal forms are not only $\beta$-normal but also $\eta$-long.

Following the intuition that annotations are computationally irrelevant (discussed in \cref{sec:spec}), we allow them to be arbitrary non-normal terms. Formally, this is justified by the fact that they can be safely ignored when comparing two normal forms. Indeed, writing $|t|$~\rocq{erase} for the result of erasing all annotations (that is, all arguments in {\color{annotbluegray} grayed blue}) from $t$, we have the following result---the omitted proof is easy  and is essentially the one of \cite[Lemma~4.5]{felicissimo2026confluence}.

\begin{proposition}\label{prop:erasure} \rocq{erase_nf_ne}
  Assume \cref{hyp:injectivity}. If $\Gamma \vdashnf_l v : T$, $\Gamma \vdashnf_l v' : T$ and $|v| = |v'|$, then $\Gamma \vdash_l v \equiv v' : T$, and similarly for neutrals.
  
\end{proposition}

Given a well-typed term $\Gamma\vdash t : T$, we say that $t$ is \emph{reduction-free normalisable} \rocq{rfn} if we have $\Gamma\vdash t \equiv v : T$ for some normal form $\Gamma\vdashnf v : T$. This definition can be extended to the whole theory: we say that a type theory satisfies reduction-free normalisation when all well-typed terms are reduction-free normalisable. We sometimes informally refer to this notion as \emph{global normalisation}, in contrast to \emph{local normalisation}, which is the assumption that only the terms at hand in a certain context are reduction-free normalisable. Importantly, \emph{none of the results of this work rely on global normalisation}, only on its local version. As such, they apply even to level structures that are not globally normalising, such as type-in-type.

\begin{remark}[Choice of the definition]\label{rem:nf-choices}
  Our definition of normal forms and neutrals is close to what one finds in the literature. Yet, there are many subtle variations that, although they can give non-equivalent notions when applied locally to a single term, are harmless from the point of view of the whole theory. To start, some authors prefer to impose all subterms (including annotations) to be normal~\cite{lmcs:8818}, although most of the literature seems to agree with our choice~\cite{gratzerphd,Sterling2022,DBLP:journals/lmcs/AltenkirchK17}. A less standard choice is
  using the notion of weak-head neutral in the rule including neutrals into normal forms,  and indeed most authors use the stronger notion of neutrals there~\cite{gratzerphd,Sterling2022,lmcs:8818}. However, this stricter definition would rule out some terms which are algorithmically normalising: when switching from neutrals to normal forms, the algorithm only needs types to be weak-head normalised, full normalisation is not needed.

\end{remark}

\subsection{Algorithmic normalisation}\label{sec:algo-def}

\begin{figure}[!t]
  \fontsize{9.3}{12}\selectfont %
  \setlength{\fboxsep}{2pt}
  \noindent
  \begin{minipage}[t]{0.5\linewidth}
    \fbox{$\nf{\Gamma}{t}{v}{T}$}
    \begin{mathpar}
      \inferrule
      {T \wnf C \\ \nfw{\Gamma}{t}{v}{C}}
      {\nf{\Gamma}{t}{v}{T}}
    \end{mathpar}
  \end{minipage}%
  \begin{minipage}[t]{0.5\linewidth}
    \fbox{$\nfnew{\Gamma}{m}{n}{C}$}
    \begin{mathpar}
      \inferrule
      {\nfne{\Gamma}{m}{n}{T} \\ T \wnf C}
      {\nfnew{\Gamma}{m}{n}{C}}
    \end{mathpar}
  \end{minipage}
  \par\vspace{\belowdisplayskip}
  \fbox{$\nfw{\Gamma}{t}{v}{C}$}
  \begin{mathpar}
    \inferrule
    { }
    {\nfw{\Gamma}{t}{\tunitl{l}}{\Unitl{l}}}
    \and
    \inferrule
    {\nf{\Gamma}{\proj{1}{i}{j}{x}{A}{B}{t}}{v_1}{A} \\ \nf{\Gamma}{\proj{2}{i}{j}{x}{A}{B}{t}}{v_2}{B[\proj{1}{i}{j}{x}{A}{B}{t}/x]}}
    {\nfw{\Gamma}{t}{\pairt{i}{j}{x}{A}{B}{v_1}{v_2}}{\Sigt{i}{j}{x}{A}{B}}}
    \and
    \inferrule
    {\nf{\Gamma, x :_i A}{\app{i}{j}{x}{A}{B}{t}{x}}{v}{B}}
    {\nfw{\Gamma}{t}{\lam{i}{j}{x}{A}{B}{v}}{\Pit{i}{j}{x}{A}{B}}}
    \and
    \inferrule
    {t \wnf \zero}
    {\nfw{\Gamma}{t}{\zero}{\Nat}}
    \and
    \inferrule
    {t \wnf \suc\,m \\ \nf{\Gamma}{m}{v}{\Nat}}
    {\nfw{\Gamma}{t}{\suc\,v}{\Nat}}
    \and
    \inferrule
    {t \wnf \Univ{k}}
    {\nfw{\Gamma}{t}{\Univ{k}}{\Univ{l}}}
    \and
    \inferrule
    {t \wnf \Pit{i}{j}{x}{A}{B} \\ \nf{\Gamma}{A}{v_A}{\Univ{i}} \\ \nf{\Gamma, x :_i A}{B}{v_B}{\Univ{j}}}
    {\nfw{\Gamma}{t}{\Pit{i}{j}{x}{v_A}{v_B}}{\Univ{l}}}
    \and
    \inferrule
    {t \wnf \Unitl{k}}
    {\nfw{\Gamma}{t}{\Unitl{k}}{\Univ{l}}}
    \and
    \inferrule
    {t \wnf \Sigt{i}{j}{x}{A}{B} \\ \nf{\Gamma}{A}{v_A}{\Univ{i}} \\ \nf{\Gamma, x :_i A}{B}{v_B}{\Univ{j}}}
    {\nfw{\Gamma}{t}{\Sigt{i}{j}{x}{v_A}{v_B}}{\Univ{l}}}
    \and
    \inferrule
    {t \wnf \Nat}
    {\nfw{\Gamma}{t}{\Nat}{\Univ{l}}}
    \and
    \inferrule
    {\text{$C$ is a positive canonical type or a whne} \\ t \wnf s \\ \nfne{\Gamma}{s}{n}{T}}
    {\nfw{\Gamma}{t}{n}{C}}
  \end{mathpar}
  \fbox{$\nfne{\Gamma}{m}{n}{T}$}
  \begin{mathpar}
    \inferrule
    {(x :_l A) \in \Gamma}
    {\nfne{\Gamma}{x}{x}{A}}
    \and
    \inferrule
    {\nfnew{\Gamma}{m}{n}{\Pit{i}{j}{x}{A}{B}} \\ \nf{\Gamma}{q}{v}{A}}
    {\nfne{\Gamma}{\app{i'}{j'}{x}{A'}{B'}{m}{q}}{\app{i}{j}{x}{A}{B}{n}{v}}{B[q/x]}}
    \and
    \inferrule
    {\nfnew{\Gamma}{m}{n}{\Sigt{i}{j}{x}{A}{B}}}
    {\nfne{\Gamma}{\proj{1}{i'}{j'}{x}{A'}{B'}{m}}{\proj{1}{i}{j}{x}{A}{B}{n}}{A}}
    \and
    \inferrule
    {\nfnew{\Gamma}{m}{n}{\Sigt{i}{j}{x}{A}{B}}}
    {\nfne{\Gamma}{\proj{2}{i'}{j'}{x}{A'}{B'}{m}}{\proj{2}{i}{j}{x}{A}{B}{n}}{B[\proj{1}{i}{j}{x}{A}{B}{m}/x]}}
    \and
    \inferrule
    {\nfnew{\Gamma}{m}{n}{\Nat} \\ \nf{\Gamma, z :_0 \Nat}{P}{V}{\Univ{l}} \\\\ \nf{\Gamma}{a}{v_1}{P[\zero/z]} \\ \nf{\Gamma, x :_0 \Nat, y :_l P[x/z]}{b}{v_2}{P[\suc\,x/z]}}
    {\nfne{\Gamma}{\rec{l}{z}{P}{m}{a}{x}{y}{b}}{\rec{l}{z}{V}{n}{v_1}{x}{y}{v_2}}{P[m/z]}}
  \end{mathpar}
  \caption{Algorithmic normalisation \rocq{algo}}\label{fig:algorithm}
\end{figure}

Knowing that a term is reduction-free normalisable ensures it must have a normal form, but does not tell us how to compute it. To address this, \cref{fig:algorithm} introduces the notion of \emph{algorithmic normalisation}. As above, we need to define two mutual judgements, for normal forms $\nf{\Gamma}{t}{v}{T}$ and for neutrals $\nfne{\Gamma}{t}{v}{T}$. Actually, because the type $T$ on these can be arbitrary, we additionally need two variants $\nfw{\Gamma}{t}{v}{C}$ and $\nfnew{\Gamma}{t}{v}{C}$ in which the type is a whnf.

To justify calling \cref{fig:algorithm} an ``algorithm'', note that each component of the judgements can be classified either as an input or an output. In the case of $\nf{\Gamma}{t}{v}{T}$ and $\nfw{\Gamma}{t}{v}{C}$ only $v$ is an output, whereas in $\nfne{\Gamma}{t}{v}{T}$ and $\nfnew{\Gamma}{t}{v}{C}$ both the term $v$ and types are outputs. We can then observe that all rules are \emph{mode correct}
in the sense of logic programming, meaning that they respect this input-output distinction. 
Importantly, a closer analysis also shows that the rules \emph{never} inspect annotations of an input. Together with the fact that annotations can be ignored when comparing normal forms (\cref{prop:erasure}), this justifies the common  practice of omitting them in concrete implementations of such normalisation algorithms.

Let us now explain the algorithm informally. The entry point is $\nf{\Gamma}{t}{v}{T}$, which first weak-head normalises the type $T$ to $C$ and then calls  $\nfw{\Gamma}{t}{v}{C}$. What happens then depends on $C$ and $t$: (1) if $C$ is a negative canonical form, the algorithm $\eta$-expands the term and recurses on its arguments (possibly none, in the case of $\Unitl{l}$); (2) if $C$ is a positive canonical form and $t$ weak-head normalises to one of its constructors, the algorithm recurses on its arguments (again, possibly none); (3) if $C$ is a whne or a positive canonical form and $t$ weak-head normalises to a whne $s$, the algorithm calls $\nfne{\Gamma}{s}{v}{T'}$.\footnote{Here, $T'$ can be arbitrary because (as discussed) it is an output, which does not have to~be~constrained.}  This judgement traverses the whne, recursively normalising all arguments of its elimination stack, calling $\nfnew{\Gamma}{t}{v}{C}$  in the process when the type needs to be weak-head normalised.

We can easily prove by induction on algorithmic normalisation that it is \emph{sound}:
the resulting term is a normal form convertible to the input term.

\begin{lemma}[Algorithmic normalisation is sound]\label{lem:algorithm-soundness} \rocq{algo_sound}
  Assume \cref{hyp:injectivity} and $\Gamma \vdash_l t : T$.

  \begin{enumerate}
    \item If $\nf{\Gamma}{t}{v}{T}$ or $\nfw{\Gamma}{t}{v}{T}$, then $\Gamma \vdashnf_l v : T$ and $\Gamma \vdash_l t \equiv v : T$.
    \item If $\nfne{\Gamma}{t}{v}{U}$ or $\nfnew{\Gamma}{t}{v}{U}$, then $\Gamma \vdashne_l v : U$ and $\Gamma \vdash_l t \equiv v : U$.
  \end{enumerate}
\end{lemma}

\section{From reduction-free to algorithmic normalisation}\label{sec:completeness}

We now move to our main result: reduction-free normalisable terms are also algorithmically normalising.
As discussed in the introduction, its proof relies on the following key property,
whose proof is postponed to the later rewriting-theoretic sections (\cref{sec:reduction} and \cref{sec:known-head}).

\begin{restatable}[Key lemma: completeness of weak-head reduction at non-negative types]{keylemma}{lemknownhead}\label{lem:known-head-whnf} \rocq{known_head_whnf}
  Assume \cref{hyp:injectivity}, let $T$ be a non-negative type and $w$ a weak-head
  normal form. If $\Gamma \vdash_l t \equiv w : T$, then $t \wnf w'$ for some $w'$
  such that $\Gamma \vdash w' \sim w$:
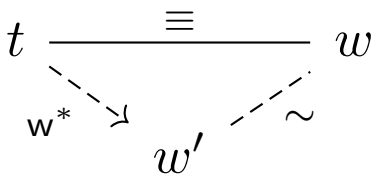
  \begin{center}
    \begin{tikzcd}[column sep=1.5em, row sep=0.7em, ampersand replacement=\&]
      t \arrow[rr, no head, "\equiv"] \arrow[dr, dashed, "\mathsf{w}^*"'] \& \& w \\
      \& w' \arrow[ur, dashed, no head, "\sim"'] \&
    \end{tikzcd}
  \end{center}
\end{restatable}

\begin{remark}[Failure of \cref{lem:known-head-whnf} at negative types]\label{rem:key-at-negative}
  The requirement that $T$ is non-negative is essential in the above result: for instance, a variable $x$ of type $\Pi (y:\Nat).\Nat$ is convertible to $\lambda y. (x \mathop{@} y)$, yet $x$ is in whnf but  not related to $\lambda y. (x \mathop{@} y)$ by $\sim$.
   A more striking counter-example can be found in the theory with type-in-type: there, one can build a term $f$ of type $\Pi(A:\Univ{}).A$ for which weak-head normalisation diverges~\cite{hurkens1995simplification}, and so $f\mathop{@}\Unitl{}$ diverges too, even though it is convertible to $\tunitl{}$ by the $\eta$-rule for unit.
\end{remark}

We  now move to the main result. Note that its statement cannot ask the normal form obtained by $\searrow_\textsf{nf}$ to be exactly the starting one, as they might disagree at annotations.

\begin{theorem}[Algorithmic normalisation]\label{thm:algorithm} \rocq{algo_complete}
  Assume \cref{hyp:injectivity}. If $\Gamma \vdash_l t \equiv v : T$ and $\Gamma \vdashnf_l v : T$, then there is some $v'$ such that $\nf{\Gamma}{t}{v'}{T}$ and $|v| = |v'|$.
\end{theorem}
\begin{proof}
  Let $(a)$ be the statement of the theorem.
  Its proof requires an analogous property for neutrals, which we first prove by assuming (a) for all terms of smaller \emph{size}~\rocq{size}:
  
  \begin{claim}
    \rocq{algo_complete_ne}
    Assume \cref{hyp:injectivity} and that $(a)$ holds for all terms smaller~than~$v$. If  $\Gamma \vdash t \simne v$ and $\Gamma \vdashne_l v : T$, then $\nfne{\Gamma}{t}{v'}{T'}$ and $|v| = |v'|$ \mbox{for some $v'$ and $T'$.}
  \end{claim}

  The claim is shown by induction on $\Gamma \vdashne_l v : T$, inverting $ \Gamma\vdash t \simne v$ at each step. All cases are handled similarly to the proof of (a), so we focus on that proof instead.

  To prove (a), we start with a well-founded induction on the size of $v$, and continue by inverting $\Gamma \vdashnf_l v : T$, which gives a case for each rule different from the conversion rule. We illustrate the cases of functions, successors and neutrals.

  \begin{itemize}
    \item Case $v = \lam{i}{j}{x}{A}{B}{v_0}$. We have $\Gamma,x:A \vdashnf v_0 : B$ with $T$ convertible to $\Pit{i}{j}{x}{A}{B}$. By \cref{lem:known-head-whnf} we get $T\wnf\Pit{i}{j}{x}{A'}{B'}$ with $A',B'$ convertible to $A,B$.\footnote{Therefore, the proof sketch given in the introduction omitted the fact that \cref{lem:known-head-whnf} is still used in the case of negative types for exposing the type former, which is an element \mbox{of the universe, a positive type.}}
    Therefore, we can obtain $\Gamma,x:A' \vdashnf v_0 : B'$ by converting $A,B$ to $A',B'$. 
    Using $\beta$ and standard facts about conversion, we can show $\Gamma,x:A'\vdash \app{i}{j}{x}{A'}{B'}{t}{x} \equiv v_0 : B'$, and so the ih gives $\nf{\Gamma,x:A'}{\app{i}{j}{x}{A'}{B'}{t}{x}}{v_0'}{B'}$ and $|v_0|=|v_0'|$ for some $v_0'$. Therefore, we conclude $\nf{\Gamma}{t}{\lam{i}{j}{x}{A'}{B'}{v_0'}}{T}$ and we have $|\lam{i}{j}{x}{A'}{B'}{v_0'}| = |v|$.
    \item Case $v = \suc~v_0$. We have $\Gamma\vdashnf v_0 : \Nat$ with $T$ convertible to $\Nat$. \cref{lem:known-head-whnf} gives both $T \wnf \Nat$ and $t \wnf \suc~u$ with $u$ convertible to $v_0$. 
    \mbox{We apply the ih  to $\Gamma\vdashnf v_0 : \Nat$ and conclude.}
    
    \item Case $v$ neutral. We have $T$ convertible to some $U$  whne or positive canonical, and for which $\Gamma\vdashne v : U$. By \cref{lem:known-head-whnf}, we get $T\wnf T'$ with $\Gamma\vdash T' \sim U$, and $t \wnf u$ with $\Gamma\vdash u \sim v$. Hence $T'$ is whne or positive canonical, and $\Gamma\vdash u \simne v$. Now, the claim gives $\nfne{\Gamma}{u}{v'}{T''}$ with $|v|=|v'|$ for some $v',T''$, and so we conclude $\nf{\Gamma}{t}{v'}{T}$.
    \qedhere
  \end{itemize}
\end{proof}

\begin{remark}[Type-in-type]\label{rem:type-in-type}
  Type theory with type-in-type has recently been shown  by Carneiro~\etal to satisfy \cref{hyp:injectivity}~\cite{carneiro2026inversion}. Therefore, \cref{thm:algorithm} proves (for the first time with $\eta$) that when normal forms exist they can indeed be computed \mbox{in the usual algorithmic fashion.}
\end{remark}

\noindent
From \cref{thm:algorithm}, we can deduce that normal forms are indeed unique up to annotations:

\begin{corollary}[Uniqueness of normal forms]\label{cor:long-unique} \rocq{long_unique,erasure_conv}
  Assume \cref{hyp:injectivity}, $\Gamma \vdashnf_l v : T$ and $\Gamma \vdashnf_l v' : T$. We have $\Gamma \vdash_l v \equiv v' : T$ if and only if $|v| = |v'|$.
\end{corollary}
\begin{proof}
  The right-to-left direction is \cref{prop:erasure}. For the left-to-right direction, we apply \cref{thm:algorithm} once to  $\Gamma \vdash v \equiv v : T$ to obtain  $\nf{\Gamma}{v}{v_0}{T}$ for some $v_0$ satisfying $|v|=|v_0|$, and then again to $\Gamma \vdash v \equiv v' : T$  to get $\nf{\Gamma}{v}{v_0'}{T}$ for some $v_0'$ satisfying $|v'|=|v_0'|$. 
  It is direct to see that $\searrow_\textsf{nf}$ is deterministic~\rocq{algo_det}, hence $v_0=v_0'$ and thus $|v|=|v'|$.
\end{proof}

\noindent
Putting together all our results, we obtain the following method for deciding conversion:

\begin{corollary}[Deciding conversion]\label{cor:decide-conversion} \rocq{decide_conversion}
  Assume \cref{hyp:injectivity}, and let $t$ and $t'$ be reduction-free normalisable terms of type $T$ in $\Gamma$. Then there exist unique $v$ and $v'$ such that $\nf{\Gamma}{t}{v}{T}$ and $\nf{\Gamma}{t'}{v'}{T}$. They are normal forms convertible to $t$ and $t'$ respectively, and $\Gamma \vdash_l t \equiv t' : T$ if and only if $|v| = |v'|$.
\end{corollary}

\section{Rewriting}\label{sec:reduction}

As mentioned in the introduction, the proof of \cref{lem:known-head-whnf} is based on rewriting theory, and so this section introduces the tools to tackle it: we define parallel forms of $\beta$-reduction (\cref{sec:parallel-beta}) and $\eta$-expansion (\cref{sec:parallel-eta}), and show they satisfy some basic expected properties.

\subsection{\texorpdfstring{Parallel $\beta$-reduction}{Parallel β-reduction}}\label{sec:parallel-beta}

\begin{figure}[b]
  \fontsize{9.3}{12}\selectfont %
  \setlength{\fboxsep}{2pt}
  \begin{mathpar}
    \inferrule
    {A \Redb A' \\ B \Redb B'}
    {\Pit{i}{j}{x}{A}{B} \Redb \Pit{i}{j}{x}{A'}{B'}}
    \and
    \inferrule
    {A \Redb A' \\ B \Redb B' \\ t \Redb t'}
    {\lam{i}{j}{x}{A}{B}{t} \Redb \lam{i}{j}{x}{A'}{B'}{t'}}
    \and
    \inferrule
    {A \Redb A' \\ B \Redb B' \\ t \Redb t' \\ u \Redb u'}
    {\app{i}{j}{x}{A}{B}{t}{u} \Redb \app{i}{j}{x}{A'}{B'}{t'}{u'}}
    \and
    \inferrule
    { }
    {x \Redb x}
    \and
    \inferrule
    {t \Redb t' \\ u \Redb u'}
    {\app{i}{j}{x}{A}{B}{(\lam{i'}{j'}{x}{A'}{B'}{t})}{u} \Redb t'[u'/x]}
    \and
    \inferrule
    {t_k \Redb t_k'}
    {\proj{k}{i}{j}{x}{A}{B}{\pairt{i'}{j'}{x}{A'}{B'}{t_1}{t_2}} \Redb t_k'}
    \quad (k \in \{1, 2\})
    \\
    \inferrule
    {a \Redb a'}
    {\rec{l}{z}{P}{\zero}{a}{x}{y}{b} \Redb a'}
    \and
    \inferrule
    {P \Redb P' \\ t \Redb t' \\ a \Redb a' \\ b \Redb b'}
    {\rec{l}{z}{P}{\suc\,t}{a}{x}{y}{b} \Redb b'[t'/x, \rec{l}{z}{P'}{t'}{a'}{x}{y}{b'}/y]}
  \end{mathpar}
  \caption{Parallel $\beta$-reduction (only some compatibility rules are shown) \rocq{pred_beta}}\label{fig:pbeta}
\end{figure}

We start with the notion of \emph{parallel $\beta$-reduction} $t \Redb u$, whose definition---given in \cref{fig:pbeta}---is completely standard~\cite{takahashi1995parallel,DBLP:books/daglib/0067558,10.1093/oso/9780198501275.003.0010}.
Each term former features a \emph{compatibility rule}, allowing to conclude a reduction step by reducing in parallel in each of its arguments, and each $\beta$-rule has its parallel version, in which the terms composing the redex are allowed to take a parallel step
at the same time as the redex is reduced. The \emph{raison d'être} for this is the following substitution property, in which the conclusion needs only one parallel step.

\begin{lemma}[Stability under substitution of $\Redb$]\label{lem:pbeta-basic} \rocq{pred_beta_subst} 
  If $t \Redb t'$ and $\sigma(x) \Redb \sigma'(x)$ for every variable $x$, then $t[\sigma] \Redb t'[\sigma']$.
\end{lemma}

The proof of this property is standard and omitted, as well as the one for subject reduction:%

\begin{lemma}[Subject reduction]\label{lem:pbeta-sr} \rocq{pred_beta_conv}
  Assume \cref{hyp:injectivity}. If $\Gamma \vdash_l t : T$ and $t \Redb t'$, then $\Gamma \vdash_l t \equiv t' : T$.
\end{lemma}

\begin{remark}[\cref{hyp:injectivity} and subject reduction]\label{rem:confluence-hyp}
  \cref{hyp:injectivity} in \cref{lem:pbeta-sr} could be avoided by instead employing a \emph{typed} variant of parallel $\beta$-reduction, in which annotations are required to be convertible in order to fire a redex~\cite{felicissimo2026confluence,siles2012pure}. Nevertheless, the proofs of \cref{sec:known-head} use \cref{hyp:injectivity} in ways that are essential, so we prefer to stick to the simpler untyped variant of $\Redb$.
\end{remark}

\subsection{\texorpdfstring{Parallel $\eta$-expansion}{Parallel η-expansion}}\label{sec:heads}\label{sec:eta-rel}\label{sec:parallel-eta}

\begin{figure}[b]
  \fontsize{9.3}{12}\selectfont %
  \setlength{\fboxsep}{2pt}
  \begin{mathpar}
    \inferrule
    {\Gamma \vdash_l t \Rede t' : T \\ \negh{\Gamma}{T}{\nu}}
    {\Gamma \vdash_l t \Rede \etaexp{\nu}{t'} : T}
    \and
    \inferrule
    {\Gamma \vdash_l t \Rede t' : T \\ \Gamma \vdash T \equiv T' : \Univ{l}}
    {\Gamma \vdash_l t \Rede t' : T'}
    \\
    \inferrule
    {\vdash \Gamma \\ (x :_l A) \in \Gamma}
    {\Gamma \vdash_l x \Rede x : A}
    \and
    \inferrule
    {\Gamma \vdash A \Rede A' : \Univ{i} \\ \Gamma, x :_i A \vdash B \Rede B' : \Univ{j}}
    {\Gamma \vdash \Pit{i}{j}{x}{A}{B} \Rede \Pit{i}{j}{x}{A'}{B'} : \Univ{i \vee j}}
    \\
    \inferrule
    {\Gamma \vdash A \equiv A' : \Univ{i} \\ \Gamma, x :_i A \vdash B \equiv B' : \Univ{j} \\ \Gamma, x :_i A \vdash_j t \Rede t' : B}
    {\Gamma \vdash_{i \vee j} \lam{i}{j}{x}{A}{B}{t} \Rede \lam{i}{j}{x}{A'}{B'}{t'} : \Pit{i}{j}{x}{A}{B}}
    \and
    \inferrule
    {\Gamma \vdash A \equiv A' : \Univ{i} \\ \Gamma, x :_i A \vdash B \equiv B' : \Univ{j} \\\\ \Gamma \vdash_{i \vee j} t \Rede t' : \Pit{i}{j}{x}{A}{B} \\ \Gamma \vdash_i u \Rede u' : A}
    {\Gamma \vdash_j \app{i}{j}{x}{A}{B}{t}{u} \Rede \app{i}{j}{x}{A'}{B'}{t'}{u'} : B[u/x]}
  \end{mathpar}
  \caption{Parallel $\eta$-expansion (only some compatibility rules are shown) \rocq{peta}}\label{fig:peta}
\end{figure}

Whereas $\beta$-reduction makes sense without types, the same is not true of $\eta$-expansion. Indeed, in order to decide if a variable $x$ should expand to a term of the form $\lambda y. (x  \mathop{@} y)$ or $\langle \pi_1 ~x, \pi_2 ~x \rangle$ it is crucial not only that we have access to the type of $x$, but also that we know it is negative. Therefore, we define \emph{parallel $\eta$-expansion} as a typed relation $\Gamma\vdash t\Rede u:T$, by the rules of \cref{fig:peta}. Its definition makes use of the following auxiliary operation $\etaexp{\nu}{t}$ \rocq{eta_exp}, denoting the $\eta$-expansion of $t$ along a negative canonical type $\nu$: 
  \begin{align*}
    \etaexp{\Pit{i}{j}{x}{A}{B}}{t} &:= \lam{i}{j}{x}{A}{B}{(\app{i}{j}{x}{A}{B}{t}{x})} \quad \text{where $x$ is fresh} \\
    \etaexp{\Sigt{i}{j}{x}{A}{B}}{t} &:= \pairt{i}{j}{x}{A}{B}{\proj{1}{i}{j}{x}{A}{B}{t}}{\proj{2}{i}{j}{x}{A}{B}{t}} \\
    \etaexp{\Unitl{l}}{t} &:= \tunitl{l}
  \end{align*}

The $\eta$ operator is used in the main rule of \cref{fig:peta}, allowing to expand a term $t$ to $\etaexp{\nu}{t}$ whenever  its type $T$ is negative with canonical type former $\nu$.
Apart from this rule, we have a conversion rule (as in the definitions of typing and conversion, in \cref{fig:typing}) and a compatibility rule for each term former.
Importantly, the compatibility rules let one replace annotations by convertible ones, without requiring them to be related by $\Rede$.
This technique---borrowed from Felicissimo and Winterhalter~\cite{felicissimo2026confluence}---allows for some commutation/postponement properties to hold strictly (\cref{lem:peta-w,lem:w-peta}),  whereas they would otherwise only hold modulo annotations. Like in the definition of normal forms in \cref{sec:nf}, this weaker condition is justified by the idea that annotations should be irrelevant from the point of view of computation.

Parallel $\eta$-expansion satisfies the following basic properties, whose proofs are easy and omitted. For the statement of (3), we extend $\Rede$ to substitutions \mbox{in the expected way \rocq{PSubst}.}

\begin{lemma}[Basic properties of $\Rede$]\label{lem:peta-basic} \rocq{peta_refl,peta_conv_sound,peta_subst}~
  \begin{enumerate}
    \item If $\Gamma \vdash_l t : T$, then $\Gamma \vdash_l t \Rede t : T$.
    \item If $\Gamma \vdash_l t \Rede t' : T$, then $\Gamma \vdash_l t \equiv t' : T$.
    \item If $\Gamma \vdash_l t \Rede t' : T$ and $\Delta \vdash \sigma \Rede \sigma' : \Gamma$, then $\Delta \vdash_l t[\sigma] \Rede t'[\sigma'] : T[\sigma]$.
  \end{enumerate}
\end{lemma}

In order to state an inversion property for parallel expansion, we write $\overline{\nu}$ \rocq{neg_forms} for a list of negative canonical type formers, and define $\eta_{\overline{\nu}}(t)$ \rocq{etas} as the iterated application of $\eta$ to $t$ along $\overline{\nu}$, and $\negh{\Gamma}{T}{\overline{\nu}}$ \rocq{neg_forms} as the predicate stating that $\negh{\Gamma}{T}{\nu}$  holds for every $\nu$ in $\overline{\nu}$. We also need a way to state that a step $t \Rede t'$ only expands strict subterms of $t$---note that simply stating that the last rule is not the expansion rule $t \Rede \eta_\nu(t)$ does not suffice, because it might be followed by applications of conversion. For this, we say that $\Gamma\vdash t \Rede t' :T$ is an \emph{inner} step, written $\Gamma\vdash t \Redec t' :T$ \rocq{pcong}, if its derivation ends with a compatibility rule followed by a (possibly empty) sequence of applications of conversion.
Inversion for $\Rede$  can then be stated in the following way:

\begin{lemma}[Inversion for $\Rede$]\label{lem:peta-inversion} \rocq{peta_inv}
  If $\Gamma \vdash_l t \Rede u : T$, then $u = \etaexp{\overline{\nu}}{v}$ for some list of negative canonical types $\overline{\nu}$ with $\negh{\Gamma}{T}{\overline{\nu}}$ and some term $v$ such that $\Gamma \vdash_l t \Redec v : T$.
\end{lemma}

The proof is an easy induction, so we omit it. Inversion implies in particular that, for $T$ non-negative, $ t \Rede u : T$  implies $t \Redec u : T$,\mbox{ a fact we will often use without announcement.}

\subsection{\texorpdfstring{$\beta\eta$-reduction and conversion}{βη-reduction and conversion}}\label{sec:betaeta}

The main reason we have introduced $\Redb$ and $\Rede$ is that they let us study the conversion relation of \cref{fig:typing} in a more fine-grained way. For this to be justified, we need to establish that the equivalence relation they generate indeed coincides with conversion. 

Let us write $\Gamma \vdash_l t \Redb u : T$ \rocq{tpbeta} when we have both $t \Redb u$ and $\Gamma \vdash_l t \equiv u : T$, and  $\Gamma \vdash_l t \Redbe u : T$ \rocq{pred_be} when we have either $\Gamma \vdash_l t \Redb u : T$ or $\Gamma \vdash_l t \Rede u : T$. We then write $\Gamma \vdash_l {-} \convr {-} : T$ \rocq{stc} for the symmetric-transitive closure of the relation $\Gamma \vdash_l {-} \Redbe {-} : T$, which we call \emph{$\beta\eta$-equality}---and that can be easily shown reflexive over well-typed terms, justifying its name and notation.

The following result ensures that conversion can indeed be always replaced by $\beta\eta$-equality:

\begin{lemma}[Conversion equals $\beta\eta$-equality]\label{lem:conv-red} \rocq{conv_convr}
  $\Gamma \vdash_l t \equiv u : T$ if and only if $\Gamma \vdash_l t \convr u : T$.
\end{lemma}
\begin{proof}
  The right-to-left direction follows from a direct induction on $ \convr$, using \cref{lem:peta-basic}. The left-to-right one is intuitively clear, but in practice is quite tedious, because one has to prove that $\convr $ satisfies all congruence rules. For this, we employ the strategy of Felicissimo and Winterhalter~\cite[Sec~3]{felicissimo2026confluence} of introducing a technical auxiliary lemma that allows replacing $\convr$ by $\Redbe$ in the premises when proving the congruence rules.~\rocq{stc_red_ind}
\end{proof}

\section{Completeness of weak-head reduction at non-negative types}\label{sec:known-head}

With the rewriting machinery in place, we deploy it to prove the key lemma in this article: the completeness of weak-head reduction at non-negative types (\cref{lem:known-head-whnf}). To properly motivate the subsections that follow, we work top-down and start with its proof, highlighting how it follows directly from four natural properties that we prove in the rest of the section.

\begin{proof}[Proof of \cref{lem:known-head-whnf}]
We have $\Gamma \vdash t \equiv w : T$, which by \cref{lem:conv-red} gives $\Gamma \vdash t \convr w : T$. Writing $\Longleftrightarrow_{\beta\eta}$ for a  $\Redbe$ step going forward or backward, we obtain that $t$ and $w$ are related by a finite sequence of $\Longleftrightarrow_{\beta\eta}$  steps. The proof goes by induction on the length $n$ of this sequence, the base case being trivial.
The main argument lies in the induction step:%
 
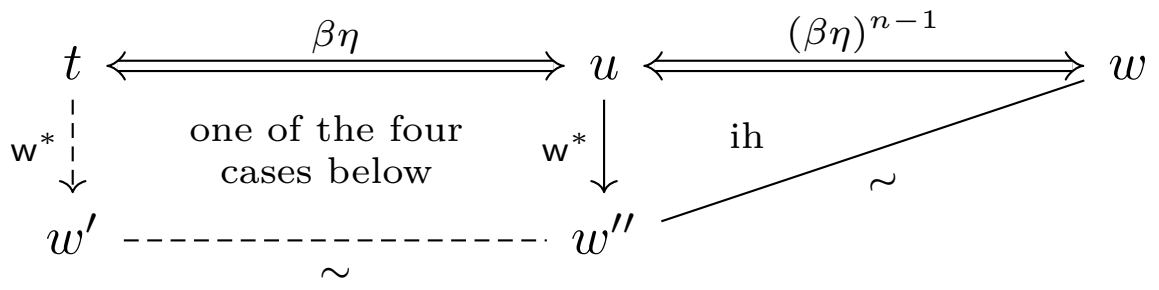
\begin{center}
    \begin{tikzcd}[column sep=8em, row sep=1.8em]
      t \arrow[r, Leftrightarrow, "\beta\eta"] \arrow[d, dashed, "\mathsf{w}^*"'] \arrow[dr, phantom, "\text{\scriptsize\shortstack{one of the four\\cases below}}"] & u \arrow[r, Leftrightarrow, "(\beta\eta)^{n-1}"] \arrow[d, "\mathsf{w}^*"'] \arrow[r, phantom, "\text{\scriptsize ih}"{yshift=-13pt, xshift=-22pt}] & w \\
      w' \arrow[r, dashed, no head, "\sim"'{inner sep=5pt}] & w'' \arrow[ur, no head, "\sim"'{inner sep=5pt}, sloped] &
    \end{tikzcd}
  \end{center}

  Here, the induction hypothesis gives the right part of the diagram, with $w''$ a whnf, and therefore to conclude it suffices to fill the left part. Unfolding the definition of $\Longleftrightarrow_{\beta\eta}$, we obtain four possibilities: (1) $t \Redb u$; (2) $u \Redb t$; (3) $u \Rede t$; or (4) $t \Rede u$. Therefore, the proof follows from the four following diagrams, each of them being annotated by the lemma proving it and the corresponding subsection.
  
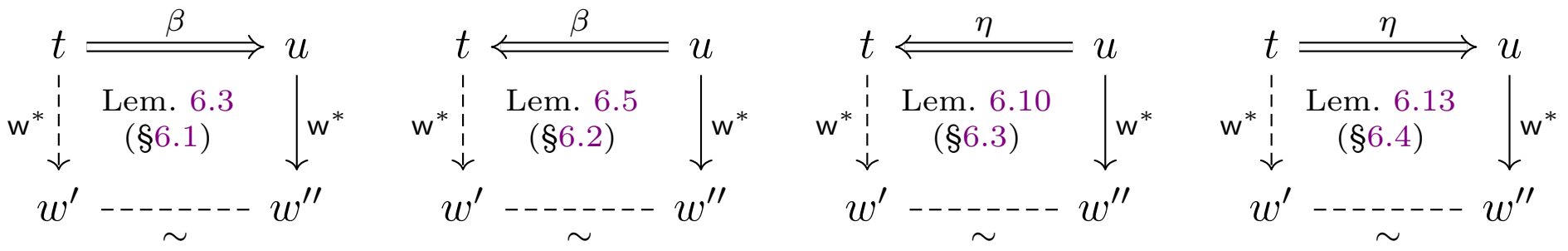
\[
    \begin{tikzcd}[column sep=3.4em, row sep=2.2em]
      t \arrow[r, Rightarrow, "\beta"] \arrow[d, dashed, "\mathsf{w}^*"'] \arrow[dr, phantom, "\text{\scriptsize\shortstack{Lem.~\labelcref{lem:w-fact-whnf}\\(\cref{sec:w})}}"] & u \arrow[d, "\mathsf{w}^*"] \\
      w'  \arrow[r, dashed, no head, "\sim"'{inner sep=5pt}]& w''
    \end{tikzcd}
    \quad
    \begin{tikzcd}[column sep=3.4em, row sep=2.2em]
      t \arrow[d, dashed, "\mathsf{w}^*"'] \arrow[dr, phantom, "\text{\scriptsize\shortstack{Lem.~\labelcref{lem:w-pbeta-whnf}\\(\cref{sec:w-beta})}}"] & u \arrow[l, Rightarrow, "\beta"'] \arrow[d, "\mathsf{w}^*"] \\
      w' & w''  \arrow[l, dashed, no head, "\sim"{inner sep=5pt}]
    \end{tikzcd}
    \quad
    \begin{tikzcd}[column sep=3.4em, row sep=2.2em]
      t \arrow[d, dashed, "\mathsf{w}^*"'] \arrow[dr, phantom, "\text{\scriptsize\shortstack{Lem.~\labelcref{lem:w-eta-comm}\\(\cref{sec:w-eta})}}"] & u \arrow[l, Rightarrow, "\eta"'] \arrow[d, "\mathsf{w}^*"] \\
      w' & w'' \arrow[l, dashed, no head, "\sim"{inner sep=5pt}]
    \end{tikzcd}
    \quad
    \begin{tikzcd}[column sep=3.4em, row sep=2.2em]
      t \arrow[r, Rightarrow, "\eta"] \arrow[d, dashed, "\mathsf{w}^*"'] \arrow[dr, phantom, "\text{\scriptsize\shortstack{Lem.~\labelcref{lem:w-eta-post}\\(\cref{sec:w-post})}}"] & u \arrow[d, "\mathsf{w}^*"] \\
      w' \arrow[r, dashed, no head, "\sim"'{inner sep=5pt}] & w''
    \end{tikzcd}
    \qedhere
  \]
\end{proof}

In short, \cref{lem:known-head-whnf} follows from the fact that weak-head normalisation can be transported across any (forward or backward) parallel reduction step, provided it takes place at a non-negative type. The goal of the following subsections is to establish this fact: we start in \cref{sec:w} and~\cref{sec:w-beta} by showing the transports across $\beta$, whose proofs use techniques well-known in the rewriting literature, and then move in \cref{sec:w-eta} and~\cref{sec:w-post} to the transports across $\eta$, which employ truly novel arguments. In particular, unlike some prior work on rewriting with~$\eta$~\cite{jay1995virtues,akama1993mints,dicosmo1994simulating,10.1145/3776672,DBLP:conf/lics/Geuvers92}, our arguments do not rely on any form of normalisation.

\subsection{\texorpdfstring{Transport across backward $\beta$}{Transport across backward β}}\label{sec:w}\label{sec:w-fact-whnf}

We start with transport across backward $\beta$, as it follows almost directly from a folklore result of the theory of the $\lambda$-calculus: \emph{weak-head factorisation}, asserting that any sequence of $\beta$ steps can be factored into one that starts with weak-head steps and then continues with \emph{internal} non-weak-head steps.\footnote{It is a variant of the more common \emph{head factorisation}, used in proofs of \emph{standardisation}~\cite[\S 11.4]{DBLP:books/daglib/0067558}.} 
To state it formally,  define an \emph{internal parallel step}  $t \Red_\iota u$~\rocq{pred_iota} as a parallel step $t \Redb u$ in \mbox{which no contracted redex is in a weak-head position.}

\begin{proposition}[Factorisation] \label{prop:w-factorisation} \rocq{w_fact}
  If $t \Reddb u$, then $t \reddw v \mathrel{\Red_\iota^*} u$ for some $v$.
\end{proposition}

Note the complete absence of typing assumption in the statement: this property concerns only untyped reduction. 
Our proof closely follows Accattoli~\etal's~\cite{accattoli2019factorization} proof of head factorisation, which straightforwardly adapts to weak-head reduction and to additional $\beta$ rules for pairs and \(\Nat\). We thus refer to the formalisation, Accattoli~\etal~\cite{accattoli2019factorization} and the rest of the literature on factorisation for details~\cite{takahashi1995parallel,DBLP:books/daglib/0067558,lancelot_et_al:LIPIcs.ITP.2025.13}.

To conclude transport across backward $\beta$, we now only need the following easy lemma:

\begin{lemma}[Head comparison of $\beta$-reducts]\label{lem:head-cmp-pbeta} \rocq{pbeta_head_cmp}
  Assume \cref{hyp:injectivity}. If $w$ is a whnf, $\Gamma \vdash_l w : T$ and $w \Redb w'$, then $\Gamma \vdash w \sim w'$.
\end{lemma}
\begin{proof}
  If $w$ is not a whne, the proof is direct using subject reduction. For whnes, we can easily prove by induction the corresponding statement, replacing $\sim$ by $\simne$.
\end{proof}

\begin{lemma}[Transport across backward $\beta$-steps]\label{lem:w-fact-whnf} \rocq{w_factorisation_whnf}
  Assume \cref{hyp:injectivity}. If $\Gamma \vdash_l t : T$, $t \Redb t'$ and $t' \wnf w'$, then $t \reddw w$ for some $w$ with $\Gamma \vdash w \sim w'$.
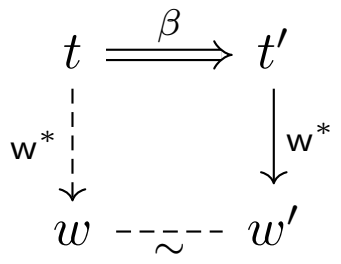
  \begin{center}
    \begin{tikzcd}[transport]
      t \arrow[r, Rightarrow, "\beta"] \arrow[d, dashed, "\mathsf{w}^*"'] & t' \arrow[d, "\mathsf{w}^*"] \\
      w \arrow[r, dashed, no head, "\sim"'] & w'
    \end{tikzcd}
  \end{center}
\end{lemma}
\begin{proof}
  From $t \Redb t' \reddw w'$ we get $t \Reddb w'$, and so $t \reddw w \mathrel{\Red_\iota^*} w'$ by \cref{prop:w-factorisation}, with $w$ of type $T$ by \cref{lem:w-sr}. Because $w'$ is a whnf and only internal steps take place from $w$ to $w'$, all terms in $w \mathrel{\Red_\iota^*} w'$ are also whnfs, including~$w$. By \cref{lem:pbeta-sr} all these are also well-typed at $T$, so we conclude by iterating \cref{lem:head-cmp-pbeta}.
\end{proof}

\subsection{\texorpdfstring{Transport across forward $\beta$}{Transport across forward β}}\label{sec:w-beta}

We now move to transport across forward $\beta$, a direct consequence of the following commutation property between weak-head reduction and parallel $\beta$. The proof is very similar to the one of the \emph{diamond property} for parallel $\beta$~\cite{takahashi1995parallel,barendregt1993lambda,bezem2003term}---the main lemma for showing confluence of $\beta$---except that here the situation is simpler, as the left step is a weak-head one instead of a full parallel step. As the argument is standard, we omit the proof.

\begin{lemma}[Commutation of $\redw$ and $\Redb$]\label{lem:w-pbeta} \rocq{w_pbeta,w_pbeta_star}
  If $t \redw t'$ and $t \Redb t''$, then $t' \Redb t'''$ and $t'' \redew t'''$ for some $t'''$.
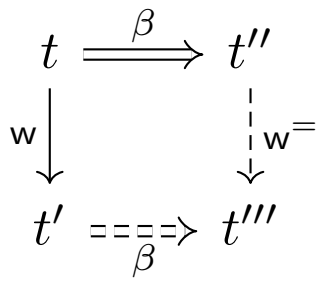
  \begin{center}
    \begin{tikzcd}[transport]
      t \arrow[r, Rightarrow, "\beta"] \arrow[d, "\mathsf{w}"'] & t'' \arrow[d, dashed, "\mathsf{w}^{=}"] \\
      t' \arrow[r, Rightarrow, dashed, "\beta"'] & t'''
    \end{tikzcd}
  \end{center}
\end{lemma}

\begin{lemma}[Transport across forward $\beta$-steps]\label{lem:w-pbeta-whnf} \rocq{w_pbeta_whnf}
  Assume \cref{hyp:injectivity}. If $\Gamma \vdash_l t : T$, $t\Redb t'$ and $t\wnf w$, then $t' \reddw w'$ for some $w'$ with $\Gamma \vdash w \sim w'$.
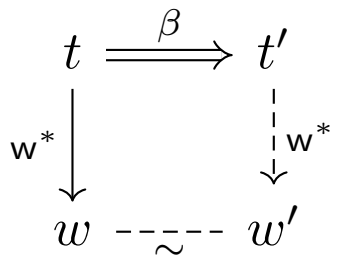
  \begin{center}
    \begin{tikzcd}[transport]
      t \arrow[r, Rightarrow, "\beta"] \arrow[d, "\mathsf{w}^*"'] & t' \arrow[d, dashed, "\mathsf{w}^*"] \\
      w \arrow[r, dashed, no head, "\sim"'] & w'
    \end{tikzcd}
  \end{center}
\end{lemma}
\begin{proof}
  Follows directly by iterating \cref{lem:w-pbeta} along the reduction  $t \reddw w$ and then concluding with \cref{lem:head-cmp-pbeta}, using \cref{lem:w-sr} to know that $w$ is well-typed.
\end{proof}

\subsection{\texorpdfstring{Transport across forward $\eta$}{Transport across forward η}}\label{sec:w-eta}

We now move to the transports across $\eta$, which are significantly more intricate than the ones for $\beta$, starting with the forward case. The outline of the proof is similar to the one of \cref{lem:w-pbeta-whnf}: we first  show a form of  commutation between weak-head reduction and parallel $\eta$ (\cref{lem:peta-w}) that will be iterated along the reduction to whnf, and then an additional lemma to go from the bottom parallel reduction step to a head comparison (\cref{lem:spine-expansions}).

To prove the aforementioned commutation property, we first show that expansions of the principal argument of a negative elimination can be undone by weak-head reduction:%

\begin{lemma}[Eliminations of expansions]\label{lem:w-etas} \rocq{app_etas_w,pi1_etas_w,pi2_etas_w}
  \mbox{Assume \cref{hyp:injectivity}.}
  If $\Gamma \vdash_l \app{i}{j}{x}{A}{B}{\etaexp{\overline{\nu}}{t}}{u} : T$, then $\app{i}{j}{x}{A}{B}{\etaexp{\overline{\nu}}{t}}{u} \reddw \app{i}{j}{x}{A'}{B'}{t}{u}$ for some $A'$ and $B'$ with $\Gamma \vdash A \equiv A' : \Univ{i}$ and $\Gamma, x :_i A \vdash B \equiv B' : \Univ{j}$. An analogous statement holds for projections.
\end{lemma}
\begin{proof}
  We discuss the proof for applications, the one for projections is similar.
  We proceed by induction on the list $\overline{\nu}$, the empty case being direct. For the induction step we have $\overline{\nu} = \nu_0 \overline{\nu}'$, and by typing constraints and \cref{hyp:injectivity}, the only possibility is $\nu_0 = \Pit{i}{j}{x}{A_1}{B_1}$ with $A,B$ convertible to $A_1,B_1$. Hence, we have $\etaexp{\overline{\nu}}{t}= \lam{i}{j}{x}{A_1}{B_1}{(\app{i}{j}{x}{A_1}{B_1}{\etaexp{\overline{\nu}'}{t}}{x})}$, so the application weak-head reduces to $\app{i}{j}{x}{A_1}{B_1}{\etaexp{\overline{\nu}'}{t}}{u} $, which is well-typed by \cref{lem:w-sr}. We now apply the induction hypothesis and then conclude using transitivity.
\end{proof}

Recall from \cref{sec:parallel-eta} that $\Redec$ denotes a step where no expansion takes place at the root.%

\begin{lemma}[Commutation of $\redw$ with inner steps of $\Rede$]\label{lem:peta-w} \rocq{peta_w}
  Assume \cref{hyp:injectivity}, and let $\Gamma \vdash_l t \Redec t'' : T$. If $t \redw t'$, then $t'' \reddw t'''$ and $\Gamma \vdash_l t' \Rede t''' : T$ for some $t'''$.%
  \begin{center}
    \begin{tikzcd}[transport]
      t \arrow[r, Rightarrow, "\eta^{\circ}"] \arrow[d, "\mathsf{w}"'] & t'' \arrow[d, dashed, "\mathsf{w}^*"] \\
      t' \arrow[r, Rightarrow, dashed, "\eta"'] & t'''
    \end{tikzcd}
  \end{center}
\end{lemma}
\begin{proof}
  First note that by \cref{lem:w-sr,lem:peta-basic} all the terms $t,t',t''$ are well-typed at $T$. Moreover, it suffices to show the bottom reduction $\Gamma\vdash t' \Rede t''':U$ for \emph{any} $U$ instead of $T$. Indeed, by type uniqueness $U$ must be convertible to $T$, so the mismatch can be corrected by the conversion rule. Moreover, the context  stays mostly the same throughout the argument, so we shall only mention types and contexts when they are important.

  We prove the result by induction on $t$ and, because $t$ weak-head reduces, it can only be an elimination. We illustrate the application case $t = \app{i}{j}{x}{A}{B}{f}{v}$, in which we have $t''= \app{i}{j}{x}{A''}{B''}{f''}{v''}$ with $f \Rede f''$ and $v \Rede v''$, where the second reduction is at type $A$. By inversion of parallel $\eta$ (\cref{lem:peta-inversion}), we get $f'' = \etaexp{\overline{\nu}}{u}$ with $f \Redec u$. By \cref{lem:w-etas} we then obtain $t'' \reddw \app{i}{j}{x}{A_1}{B_1}{u}{v''}$, with $A_1$ and $B_1$ convertible to $A$ and $B$. To proceed, we do a case distinction on whether $f$ is an abstraction or not.
  \begin{enumerate}
    \item If $f = \lam{i'}{j'}{x}{A'}{B'}{e}$, then $t' = e[v/x]$. Moreover, from $f \Redec u$ we get $u = \lam{i'}{j'}{x}{A'_1}{B'_1}{e'}$ with $ e \Rede e'$ at context $\Gamma,x:A'$. We can now conclude by taking $t''' = e'[v''/x]$, and we have $t'' \reddw \app{i}{j}{x}{A_1}{B_1}{u}{v''} \redw e'[v''/x]$ and $t' = e[v/x] \Rede e'[v''/x]$. Indeed, the last reduction follows from \cref{lem:peta-basic}, by converting the type $A$ of $v \Rede v''$ to $ A'$, in order to match the type of $x$ in $e \Rede e'$.
    \item Otherwise, we must have $t' = \app{i}{j}{x}{A}{B}{f'}{v}$ with $f \redw f'$. By the induction hypothesis we get $u \reddw u' \iRede f'$ for some $u'$. We conclude by taking $t''' = \app{i}{j}{x}{A_1}{B_1}{u'}{v''}$.
    \qedhere
  \end{enumerate}

\end{proof}

\begin{remark}[Disjointness is needed]\label{rem:peta-w-hyp}
  \cref{hyp:injectivity} plays a crucial role in the proof of the previous lemma: given a weak-head reduction at the root $t = \app{i}{j}{x}{A}{B}{(\lam{i'}{j'}{x}{A'}{B'}{v})}{u} \redw v[u/x] = t'$, if the type $\Pit{i'}{j'}{x}{A'}{B'}$ of the function were convertible to $\Unitl{l}$, then we could have $t \Redec \app{i}{j}{x}{A}{B}{\tunitl{l}}{u} = t''$, in which case it would be impossible to close the diagram.
\end{remark}

Finally, we need a last lemma allowing us to go from a parallel step to a head comparison, when the starting term is weak-head normal.

\begin{lemma}[Expansions of whnfs]\label{lem:spine-expansions} \rocq{peta_whnf_expansions}
  Assume \cref{hyp:injectivity}. If $T$ is non-negative, $w$ a whnf, and
  $\Gamma \vdash_l w \Rede u : T$, then $u \reddw w'$ for some $w'$ with $\Gamma \vdash w \sim w'$.
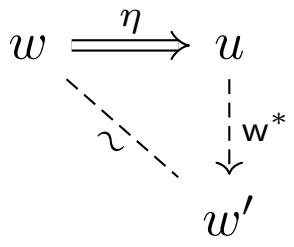
  \begin{center}
    \begin{tikzcd}[transport]
      w \arrow[r, Rightarrow, "\eta"] \arrow[dr, dashed, no head, "\sim"', sloped] & u \arrow[d, dashed, "\mathsf{w}^*"] \\
      & w'
    \end{tikzcd}
  \end{center}
\end{lemma}
\begin{proof}
  Because $T$ is non-negative, no expansion takes place at the root, so the $\eta$ step is actually an $\eta^\circ$, and  moreover $w$ can only be a canonical type, $\zero$, a successor or a whne. If it is not a whne,  it is  easy to see that $u$ is weak-head normal and $\Gamma\vdash w \sim u$ by inverting the parallel reduction step, and so we take $w':=u$. To prove the whne case, we have to show the following stronger statement, generalising over all types (including negative ones): if $\Gamma\vdash_k s \Redec v : U$ with $s$ a whne, then $v \reddw s'$ for some $s'$ satisfying $\Gamma\vdash s \simne s'$~\rocq{whne_expansions}.
  
  This follows by induction on the whne $s$; we illustrate the case $ s = \app{i}{j}{x}{A}{B}{f}{t}$. Then, we have $v = \app{i}{j}{x}{A'}{B'}{f'}{t'}$ with  $\Gamma \vdash f \Rede f' : \Pit{i}{j}{x}{A}{B}$ and $\Gamma \vdash t \Rede t' : A$, with $A,B$ convertible to $A',B'$. \Cref{lem:peta-inversion} then gives $f' = \etaexp{\overline{\nu}}{e}$ with $\Gamma \vdash f \Redec e : \Pit{i}{j}{x}{A}{B}$, and so the ih gives $e \reddw e'$ and $\Gamma \vdash f \simne e'$ for some $e'$. By \cref{lem:w-etas}, we then get $v = \app{i}{j}{x}{A'}{B'}{f'}{t'} \reddw \app{i}{j}{x}{A_1}{B_1}{e}{t'} \reddw \app{i}{j}{x}{A_1}{B_1}{e'}{t'}$ with $A',B'$ convertible to $A_1,B_1$. Taking $s':=\app{i}{j}{x}{A_1}{B_1}{e'}{t'}$,  we now conclude $\Gamma \vdash \app{i}{j}{x}{A}{B}{f}{t} \simne \app{i}{j}{x}{A_1}{B_1}{e'}{t'}$.%
\end{proof}

We now have all the tools to prove transport across forward $\eta$:

\begin{lemma}[Transport across forward $\eta$-steps]\label{lem:w-eta-comm} \rocq{w_eta_comm}
  Assume \cref{hyp:injectivity}. If \mbox{$\Gamma \vdash_l t \Rede t' : T$} with $T$ non-negative and $t \wnf w$, then $t' \reddw w'$ for some $w'$ with $\Gamma \vdash w \sim w'$.
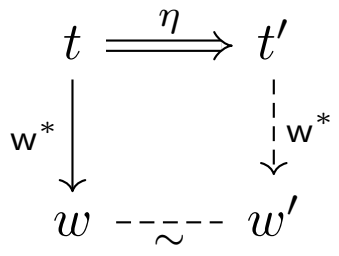
  \begin{center}
    \begin{tikzcd}[transport]
      t \arrow[r, Rightarrow, "\eta"] \arrow[d, "\mathsf{w}^*"'] & t' \arrow[d, dashed, "\mathsf{w}^*"] \\
      w \arrow[r, dashed, no head, "\sim"'] & w'
    \end{tikzcd}
  \end{center}
\end{lemma}
\begin{proof}
  We start by iterating \cref{lem:peta-w} along the reduction $t \reddw w$, using at each step that the type $T$ is non-negative to transform the $\eta$ given by \cref{lem:peta-w} into $\eta^{\circ}$. We are left with a bottom $\eta$ step starting at $w$, to which we apply \cref{lem:spine-expansions}, concluding the proof.
\end{proof}

\subsection{\texorpdfstring{Transport across backward $\eta$}{Transport across backward η}}\label{sec:w-post}

The proof for backward $\eta$ follows a similar outline to the one of forward $\eta$: we start by proving a lemma that will be iterated along the reduction to whnf (\cref{lem:w-peta})---except that now it is a postponement property instead of a commutation one---and then prove a result to handle the remaining $\eta$ step in the bottom of the diagram (\cref{lem:head-cmp-peta}).  

\begin{lemma}[Postponement of $\Rede$ after $\redw$]\label{lem:w-peta} \rocq{w_peta}
  Assume \cref{hyp:injectivity}, and let $\Gamma \vdash_l t \Rede t'' : T$. If $t'' \redw t'''$, then $t \redew t'$ and $\Gamma \vdash_l t' \Rede t''' : T$ for some $t'$.
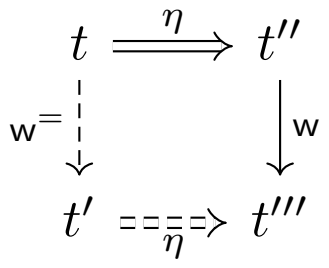
  \begin{center}
    \begin{tikzcd}[transport]
      t \arrow[r, Rightarrow, "\eta"] \arrow[d, dashed, "\mathsf{w}^{=}"'] & t'' \arrow[d, "\mathsf{w}"] \\
      t' \arrow[r, Rightarrow, dashed, "\eta"'] & t'''
    \end{tikzcd}
  \end{center}
\end{lemma}
\begin{proof}
  The same observations made in the first paragraph of the proof of \cref{lem:peta-w} also apply here. Therefore, once again we only write types and contexts when they are important.

  The proof is by induction on $t''$ and, because $t''$ weak-head reduces, it can only be an elimination. We illustrate the case for application $t'' = \app{i}{j}{x}{A''}{B''}{f''}{v''}$, in which case by inverting the $\eta$ step we get $t= \app{i}{j}{x}{A}{B}{f}{v}$ with $f \Rede f''$ and $v \Rede v''$, where the second reduction is at type $A$, and we have $A,B$ convertible to $A'',B''$. To proceed, we do a case distinction on whether the weak-head step takes place at the root or not.

  If $t'' \redw t'''$ is a non-root step, we have $t''' = \app{i}{j}{x}{A''}{B''}{f'''}{v''}$ with $f'' \redw f'''$, and so the ih gives $f \redew f' \Rede f'''$ for some $f'$. We conclude by taking $t' =  \app{i}{j}{x}{A}{B}{f'}{v}$, and observing that $t =  \app{i}{j}{x}{A}{B}{f}{v}\redew \app{i}{j}{x}{A}{B}{f'}{v}  \Rede \app{i}{j}{x}{A''}{B''}{f'''}{v''}$.

  If $t'' \redw t'''$ is a root step, then $ f''$ is of the form $ \lam{i_1}{j_1}{x}{A_1''}{B_1''}{u''}$ and $t''' = u''[v''/x]$. Moreover, by \cref{hyp:injectivity} and typing constraints, we have $A_1'',B_1''$ convertible to $A'',B''$, and $i,j$ equal to $i_1,j_1$. We proceed with a case analysis on whether $f \Rede f''$ is an inner step or not:
  \begin{itemize}
    \item If $f \Redec f''$, then we have $f = \lam{i}{j}{x}{A_1}{B_1}{u}$ with $u \Rede u''$ at context $\Gamma,x:A_1$, and with $A_1,B_1$ convertible to $A_1'',B_1''$. By taking $t' = u[v/x]$ we then get $t \redw u[v/x] \Rede u''[v''/x] = t'''$. The last step follows from \cref{lem:peta-basic}, by converting the type $A$ of $v \Rede v''$ to $A_1$, in order to match the type of $x$ in $u\Rede u''$.
    \item If $ f \Rede f''$ is not an inner step, then we have $f'' = \eta_{\nu}(e'')$ for some $e''$ with $f \Rede e''$. Because $f'' =  \lam{i}{j}{x}{A_1''}{B_1''}{u''}$, we thus get $\nu = \Pit{i}{j}{x}{A_1''}{B_1''}$ and $u'' = \app{i}{j}{x}{A_1''}{B_1''}{e''}{x}$. From $t''' = u''[v''/x]$ we then also obtain $t''' = \app{i}{j}{x}{A_1''}{B_1''}{e''}{v''}$,  so we can conclude by taking $t' := t$ and observing $\app{i}{j}{x}{A}{B}{f}{v} \Rede \app{i}{j}{x}{A_1''}{B_1''}{e''}{v''}$. \qedhere
  \end{itemize}
\end{proof}

\begin{lemma}[Expansions to whnfs]\label{lem:head-cmp-peta} \rocq{peta_whnf_head_cmp}
  Assume \cref{hyp:injectivity}, let $T$ be a non-negative type and $w'$ a whnf. If $\Gamma \vdash_l w \Rede w' : T$, then $\Gamma \vdash w \sim w'$.
\end{lemma}
\begin{proof}
  Because $T$ is non-negative, $w'$ can only be a canonical type, $\zero$, a successor or a whne. If $w'$ is not a whne,  then $w$ must be a whnf of the same shape as $w'$, satisfying $\Gamma\vdash w \sim w'$. To prove the whne case, we generalise over all types (including negative ones) and prove that, for $s'$ a whne, $\Gamma\vdash s \Rede s' : U$ implies that $s$ is a whne with $\Gamma\vdash s\simne s'$~\rocq{peta_whne_cmp}. We proceed by induction on the whne $s'$, and illustrate the case $ s' = \app{i}{j}{x}{A'}{B'}{f'}{t'}$. By inversion on the parallel step, we get $ s = \app{i}{j}{x}{A}{B}{f}{t}$ with  $\Gamma\vdash f \Rede f' : \Pit{i}{j}{x}{A}{B}$ and $\Gamma \vdash t \Rede t' : A$, with $A,B$ convertible to $A',B'$. By the ih, we obtain that $f$ is a whne satisfying $\Gamma\vdash f \simne f'$, and so we can directly conclude $\Gamma\vdash \app{i}{j}{x}{A}{B}{f}{t} \simne \app{i}{j}{x}{A'}{B'}{f'}{t'}$.
\end{proof}

We now prove transport across backward $\eta$, following the same strategy as in  \cref{lem:w-eta-comm}:

\begin{lemma}[Transport across backward $\eta$-steps]\label{lem:w-eta-post} \rocq{w_peta_star,w_eta_post}
  Assume \cref{hyp:injectivity}. If $\Gamma \vdash_l t \Rede t' : T$ with $T$ non-negative and $t' \wnf w'$, then $t \reddw w$ for some $w$ with $\Gamma \vdash w \sim w'$.
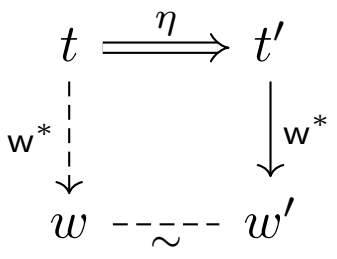
  \begin{center}
    \begin{tikzcd}[transport]
      t \arrow[r, Rightarrow, "\eta"] \arrow[d, dashed, "\mathsf{w}^*"'] & t' \arrow[d, "\mathsf{w}^*"] \\
      w \arrow[r, dashed, no head, "\sim"'] & w'
    \end{tikzcd}
  \end{center}
\end{lemma}
\begin{proof}
  We first iterate \cref{lem:w-peta} along the reduction $t' \reddw w'$, and then conclude by applying \cref{lem:head-cmp-peta} to the remaining $\eta$ step from $w$ to $w'$, at the bottom of the diagram.
\end{proof}

\section{Towards practical conversion checkers}\label{sec:lazy}

Although the notion of algorithmic normalisation is already close to what one finds in practical implementations, none of them proceeds directly by fully computing normal forms before comparing them.
In this section, we discuss how our techniques can be used to justify such conversion checkers, 
with increasing degrees of optimisations.

To avoid repeating ourselves, let us start with some general observations about all checkers. First, like algorithmic normalisation, they thread annotations throughout recursive calls without ever looking inside them, and as such could be implemented with usual non-annotated syntaxes. Second, they all satisfy \emph{soundness}~\rocq{ty_sound,tm_sound,ut_sound} (assuming \cref{hyp:injectivity}): if the checker accepts two well-typed terms,
then they are indeed convertible. Proving soundness from \cref{hyp:injectivity} is standard~\cite{harper2005equivalence,Abel2007,MetaCoq2025,lennonbertrand2025certify,felicissimo2026confluence}, so we will not discuss it further here.
Finally, for the sake of brevity, we do not give a full treatment going down to concrete implementations and data structures, but instead focus on how the central property of completeness can be derived using our techniques.

\subsection{The type-first conversion checker}\label{sec:typed-checkers}

Suppose we want to check conversion of terms $t$ and $u$ of type $\Nat$ using algorithmic normalisation (\cref{fig:algorithm}). If by weak-head reducing them we obtain respectively $x \mathop{@} t'$ and $\suc~u'$, we can already conclude that $t$ and $u$ cannot possibly be convertible. Yet, algorithmic normalisation would continue to wastefully compute the normal forms of $t'$ and $u'$.
Our first conversion checker addresses this issue by interleaving the normal form computations of $t$ and $u$, so that the computation is only allowed to continue when no incompatibility has yet been found~\cite{harper2005equivalence}.
This reorganisation also opens up possibilities for more optimisations in the
successful cases, such as caching or fast-paths for syntactic comparisons,
which we do not tackle here.

The rules of the checker (\cref{fig:type-first-excerpt}) are essentially obtained by ``gluing'' together two copies of each rule in \cref{fig:algorithm}, sharing the type at which terms are compared and inlining the helper rules for weak-head normalisation of types. 
Observe that it is \emph{type-first}, in the sense that every step starts by weak-head normalising the type, then using it to decide what to do next. Notably, when the type reduces to unit, the checker succeeds without ever looking at the terms.
Its completeness can be proven by mostly mimicking the proof of
\cref{thm:algorithm}.

\begin{theorem}[Completeness of type-first checker]\label{thm:ty_complete} \rocq{ty_complete} 
  Assume \cref{hyp:injectivity}. If $t$ is reduction-free normalisable
  and $\Gamma\vdash t \equiv t' : T$, the type-first checker satisfies $\Gamma \vdashty t \chk t' : T$.
\end{theorem}

\begin{figure}
  \fontsize{9.3}{12}\selectfont %
  \setlength{\fboxsep}{2pt}
  \begin{mathpar}
    \inferrule
    {T \wnf \Pit{i}{j}{x}{A}{B} \\\\ \Gamma, x :_i A \vdash \app{i}{j}{x}{A}{B}{t}{x} \chk \app{i}{j}{x}{A}{B}{t'}{x} : B}
    {\Gamma \vdashty t \chk t' : T}
    \and
    \inferrule
    {T \wnf \Nat \\ t \wnf \suc\,m \\ t' \wnf \suc\,m' \\\\ \Gamma \vdashty m \chk m' : \Nat}
    {\Gamma \vdashty t \chk t' : T}
    \and
    \inferrule
    {T \wnf C \\ \text{$C$ is a positive canonical type or a whne} \\\\ t \wnf S \\ t' \wnf S' \\ \Gamma \vdashty S \chkne S' : U}
    {\Gamma \vdashty t \chk t' : T}
    \and
    \inferrule
    {T \wnf \Unitl{l}}
    {\Gamma \vdashty t \chk t' : T}
    \and
    \inferrule
    {\Gamma \vdashty S \chkne S' : U \\ U \wnf \Pit{i}{j}{x}{A}{B} \\ \Gamma \vdashty q \chk q' : A}
    {\Gamma \vdash \app{i'}{j'}{x}{A'}{B'}{S}{q} \chkne \app{i''}{j''}{x}{A''}{B''}{S'}{q'} : B[q/x]}
  \end{mathpar}
  \caption{The type-first checker~\rocq{ty} (excerpt). Judgements: $\Gamma \vdashty t \chk t' : T$ and $\Gamma \vdashty S \chkne S' : U$}
  \label{fig:type-first-excerpt}
\end{figure}

\subsection{The term-first conversion checker}\label{sec:term-first}

Suppose we would like to compare  $t$ and $u$ at type $T$, and that they weak-head reduce respectively to $\suc~t'$ and $\suc~u'$. Observe that the type-first checker starts by reducing $T$ to $\Nat$ even though, by reducing $t$ and $u$ first, this computation would be unnecessary. Indeed, in this case we could deduce that $T$ must be convertible to $\Nat$, and hence $T \wnf \Nat$ by \cref{lem:known-head-whnf}.

Our second checker avoids these kinds of wasteful computations by means of a \emph{term-first} approach: we start by weak-head normalising the two terms and using them to decide what to do, only normalising the type when truly needed.
To be able to properly delay computations, we need to introduce a notion of \emph{lazy type}~\rocq{ltype}, described by the following grammar---with a corresponding notion of \emph{lazy context}, written $\Xi$~\rocq{lctx}:
\[
  L ::= T \mid \lpia{L} \mid \lpib{L}{u} \mid \lsiga{L} \mid \lsigb{L}{u}
\]

\begin{figure}
  \fontsize{9.3}{12}\selectfont %
  \setlength{\fboxsep}{2pt}
  \begin{mathpar}
    \inferrule
    {t \wnf \lam{i}{j}{x}{A}{B}{m} \\ t' \wnf \lam{i'}{j'}{x}{A'}{B'}{m'} \\\\ \Xi, x : \lpia{L} \vdashtm m \chk m' : \lpib{L}{x}}
    {\Xi \vdashtm t \chk t' : L}
    \and
    \inferrule
    {t \wnf \lam{i}{j}{x}{A}{B}{m} \\ t' \wnf S' \\\\ \Xi, x : \lpia{L} \vdashtm m \chk \app{i}{j}{x}{A}{B}{S'}{x} : \lpib{L}{x}}
    {\Xi \vdashtm t \chk t' : L}
    \and
    \inferrule
    {t \wnf \tunitl{k} \\\\ t' \wnf \tunitl{k'}}
    {\Xi \vdashtm t \chk t' : L}
    \and
    \inferrule
    {t \wnf \suc\,m \\ t' \wnf \suc\,m' \\\\ \Xi \vdashtm m \chk m' : \Nat}
    {\Xi \vdashtm t \chk t' : L}
    \and
    \inferrule
    {t \wnf S \\ t' \wnf S' \\ \hlforce{L} \wnf \Pit{i}{j}{x}{A}{B} \\\\ \Xi, x : A \vdash \app{i}{j}{x}{A}{B}{S}{x} \chk \app{i}{j}{x}{A}{B}{S'}{x} : B}
    {\Xi \vdashtm t \chk t' : L}
    \and
    \inferrule
    {t \wnf S \\ t' \wnf S' \\ \hlforce{L} \wnf C \\\\ \text{$C$ is a positive canonical type or a whne} \\\\ \Xi \vdashtm S \chkne S' : L'}
    {\Xi \vdashtm t \chk t' : L}
    \and
    \inferrule
    {\Xi \vdashtm S \chkne S' : L \\ \Xi \vdashtm q \chk q' : \lpia{L}}
    {\Xi \vdash \app{i}{j}{x}{A}{B}{S}{q} \chkne \app{i'}{j'}{x}{A'}{B'}{S'}{q'} : \lpib{L}{q}}
  \end{mathpar}
  \caption{The term-first checker~\rocq{tm} (excerpt). Judgements: $\Xi \vdashtm t \chk t' : L$ and $\Xi \vdashtm S \chkne S' : L$}\label{fig:term-first-excerpt}
\end{figure}

Lazy types come equipped with a partial \emph{forcing} operation $\force{L}$~\rocq{force}. If $L$ is a regular type $T$ then $\force{L} := T$ and, if $\force{L}$ is defined and weak-head normalises to $\Pit{i}{j}{x}{A}{B}$, then $\force{\lpia{L}}:= A$ and $\force{ \lpib{L}{u} }:= B[u/x]$---and similarly for dependent pairs.

The rules of the algorithm (\cref{fig:term-first-excerpt}) are designed to preserve the invariant that a lazy type is only built when its computation is guaranteed to succeed. For instance, in the rule comparing two terms that both reduce to abstractions, the typing and inductive invariants ensure that  $\force{L}$ is defined and convertible to a function type, and hence \cref{lem:known-head-whnf} implies that it weak-head normalises to such a type.
Types only need to be forced (highlighted in the rules) when the two compared terms reduce to whnes, as we need to decide if we proceed by $\eta$-expanding or entering the whne comparison judgement.
Importantly, if one of the terms reduces to a constructor for a negative type (an abstraction, a pair or $\tunitl{}$) but the other reduces to a whne, we proceed by $\eta$-expanding the latter and comparing the (possibly zero) arguments, without forcing the type---following Coquand~\cite{120477.120486} and Abel and Coquand~\cite{Abel2007}.

Unlike in the type-first case, note that the term-first checker always weak-head normalises terms, and as such its completeness requires this to terminate for all terms it compares. Unfortunately, \emph{weak-head normalisation is not implied by reduction-free normalisation!} Indeed, as we have seen in \cref{rem:key-at-negative}, in type-in-type we can construct a diverging term of type unit, which is nevertheless convertible to $\tunitl{}$. As such, the term-first checker is not complete for such terms in type-in-type, even though they are reduction-free normalising.
Nevertheless, when \mbox{removing unit types, weak-head normalisation  becomes a corollary of \cref{thm:algorithm}:}

\begin{corollary}[Weak-head normalisation without unit types]\label{thm:whn} \rocq{whn_no_unit}
  Assume \cref{hyp:injectivity}. In the theory without unit types, if $t$ is reduction-free normalisable then $t \wnf u$ for some $u$.
\end{corollary}

We can now move to completeness. The proof is similar to the one of \cref{thm:ty_complete}, although the inductive invariants become more complex due to the need to connect types and contexts (using $\force{{-}}$) to the lazy versions that the algorithm operates on. In the following final statement, note that we implicitly coerce a regular context to a lazy one:

\begin{theorem}[Completeness of term-first checker]\label{thm:lz-complete} \rocq{tm_complete}
  Assume \cref{hyp:injectivity}, and that every reduction-free normalisable term is weak-head normalising. If $\Gamma \vdash_l t \equiv t' : T$ and $t$ is reduction-free normalisable, then the term-first checker satisfies $\Gamma\vdashtm t\chk t':T$.
\end{theorem}

Combining this with \cref{thm:whn},\footnote{Recall that, as explained in \cref{sec:spec}, results like \cref{thm:lz-complete} hold both in the variant with and without unit.} it follows that, without unit types, completeness relies only on \cref{hyp:injectivity} and on reduction-free normalisation of the terms at hand~\rocq{tm_complete_no_unit}.
Yet, for specific theories that are globally normalising, it is also possible to prove weak-head normalisation (and thus deduce completeness) by using reduction-based logical relations~\cite{abeldecidabilityconversiontype2018}, even in the presence of unit types~\cite{nawrocki2020decidability}.
Therefore, one could naturally wonder if weak-head normalisation can be derived systematically from the global normalisation of the theory:

\begin{question}\label{q:whn}
  For the theory with unit and an arbitrary level structure, assume \cref{hyp:injectivity} and global normalisation (all well-typed terms are reduction-free normalisable). Is every well-typed term weak-head normalising? Equivalently, is the term-first checker complete?
\end{question}

Both a positive and negative answer would be equally surprising. Indeed, a positive answer would mean that the weak-head normalisation of a term depends on the global normalisation of the whole theory, in stark contrast to the unit-less case, in which the implication is fully local (\cref{thm:whn}). On the other hand, a negative answer would mean that, in the presence of unit types, reduction-free results do not suffice to justify term-first conversion checkers.

\subsection{The untyped conversion checker}\label{sec:untyped-checkers}

The main reason types need to be manipulated at all in the previous algorithms is to handle the case of unit types---after all, we cannot know that $x : \Unitl{}$ and $y:\Unitl{}$ are convertible by only looking at the terms. On the other hand, if we drop unit, it becomes possible to omit types entirely~\cite{120477.120486,Abel2007,lennonbertrand2025certify}: this is the principle of the untyped checker, given in \cref{fig:untyped-excerpt}.

\begin{figure}
  \fontsize{9.3}{12}\selectfont %
  \setlength{\fboxsep}{2pt}
  \begin{mathpar}
    \inferrule
    {t \wnf \lam{i}{j}{x}{A}{B}{m} \\ t' \wnf \lam{i'}{j'}{x}{A'}{B'}{m'} \\ m \chk m'}
    {t \chk t'}
    \and
    \inferrule
    {t \wnf S \\ t' \wnf S' \\ S \chkne S'}
    {t \chk t'}
    \and
    \inferrule
    {t \wnf \lam{i}{j}{x}{A}{B}{m} \\ t' \wnf S' \\ m \chk \app{i}{j}{x}{A}{B}{S'}{x}}
    {t \chk t'}
    \and
    \inferrule
    {S \chkne S' \\ q \chk q'}
    {\app{i}{j}{x}{A}{B}{S}{q} \chkne \app{i'}{j'}{x}{A'}{B'}{S'}{q'}}
  \end{mathpar}
  \caption{The untyped checker~\rocq{ut} (excerpt). Judgements: $t \chk t'$ and $S \chkne S'$}\label{fig:untyped-excerpt}
\end{figure}

Compared with the term-first checker (without unit), the only change happens when comparing whnes at negative types. Indeed, our previous term-first checker will proceed by $\eta$-expanding the terms, only to then decompose them later, whereas the untyped checker moves directly to neutral comparison. Therefore, from a derivation of the term-first checker we can construct one for the untyped checker~\rocq{ut_of_tm}---this is essentially \cite[Proposition 22]{lennonbertrand2025certify}---and so completeness of the untyped checker follows as a corollary of \cref{thm:lz-complete}.

\begin{theorem}[Completeness of untyped checker]\label{cor:ut-complete} \rocq{ut_complete}
  In the theory without unit types, assume \cref{hyp:injectivity}. If $\Gamma \vdash_l t \equiv t' : T$ and $t$ is reduction-free normalisable, then $t \chk t'$.
\end{theorem}

\section{Conclusion}\label{sec:conclusion}

We have bridged an important gap in the literature, by showing how modern reduction-free normalisation results can be used to show \mbox{the kind of normalisation needed in proof assistants.}

In our analysis of the checkers in \cref{sec:lazy} we chose to focus on the property of completeness, as the proofs follow the same outline as the one for \cref{thm:algorithm}. Still, one could also give a more fine-grained analysis to avoid normalisation assumptions, in the style of Lennon-Bertrand~\cite{lennonbertrand2025certify}. They focus on the weaker property of \emph{negative soundness} which, although equivalent to completeness in presence of normalisation, can be shown without this stronger hypothesis, and is enough
to establish the partial correctness of a checker.
Indeed, they isolate \emph{injectivity of non-negative whnfs} as sufficient to prove negative soundness of the typed checkers (\cref{sec:typed-checkers} and \cref{sec:term-first}).
Interestingly, it turns out that we can show, as a direct corollary of \cref{lem:known-head-whnf}, that this property actually  follows from \cref{hyp:injectivity} alone:
\begin{corollary}[Injectivity of non-negative whnfs]\label{cor:whnf-injectivity} \rocq{whnf_injectivity}
  Assume \cref{hyp:injectivity}. If $\Gamma \vdash_l w \equiv w' : T$ with $T$ non-negative  and where $w$ and $w'$ are whnfs, then $\Gamma \vdash w \sim w'$.
\end{corollary}

Therefore, negative soundness of the term- and type-first checkers can be proven from \cref{hyp:injectivity} alone, without normalisation. On the other hand, Lennon-Bertrand remarks that negative soundness of the untyped checker requires injectivity of whnfs \emph{at all types}. Unfortunately, our techniques do not seem to lead to a normalisation-free proof
of it, so it remains open whether the untyped checker's partial correctness
is independent of normalisation.

For future work, we would like to extend our technique to richer theories, in particular by incorporating features that play an important role in modern proof assistants, such as cumulativity~\cite{DBLP:journals/corr/abs-2607-11329} and definitional proof irrelevance~\cite{cockx2014pattern,felicissimo:hal-05474391,pujet:hal-05085635}. The interactions between proof irrelevance and equality notably require defining weak-head reduction mutually with algorithmic normalisation~\cite{lmcs:6606,felicissimo:hal-05688985}, and so we expect the adaptation of our technique to be non-trivial in this case. 
Ultimately, we believe our technique can play an important role in the ongoing efforts to verify proof assistant kernels~\cite{MetaCoq2025,carneiro2024lean4leanverifiedtypecheckerlean}.

\paragraph*{AI Usage Declaration}

Our proofs were developed using an LLM, starting from a proof sketch by the first author that was completed into a full proof, autoformalised, extended to dependent types and heavily simplified through multiple human-driven iterations---many important simplifications having been suggested by the LLM, most notably in the proof of \cref{lem:known-head-whnf}. A file in the artefact summarises the history of the conversation~\rocq{HISTORY.md}. Aside from AI usage in typesetting, preparing figures/diagrams, correcting grammar issues and reviewing the manuscript, the text of this article is human-written.

\bibliography{ref}

\appendix

\section{Complete definitions}\label{app:complete}

\begin{figure}
  \fontsize{9.3}{12}\selectfont %
  \expandafter\def\csname mpr@sep\endcsname{1.5em}
  \mprset{andskip=1.5em plus 0.5fil minus 0.5em}
  \begin{mathpar}
    \inferrule
    {{ }}
    {\vdash \cdot}
    \and
    \inferrule
    {\vdash \Gamma \\ \Gamma \vdash A : \Univ{l}}
    {\vdash \Gamma, x :_l A}
    \and
    \inferrule
    {\vdash \Gamma \\ (x :_l A) \in \Gamma}
    {\Gamma \vdash_l x : A}
    \and
    \inferrule
    {\Gamma \vdash_l t : A \\ \Gamma \vdash A \equiv B : \Univ{l}}
    {\Gamma \vdash_l t : B}
    \\
    \inferrule
    {\vdash \Gamma}
    {\Gamma \vdash \Univ{l} : \Univ{l^+}}
    \and
    \inferrule
    {\vdash \Gamma}
    {\Gamma \vdash \Unitl{l} : \Univ{l}}
    \and
    \inferrule
    {\vdash \Gamma}
    {\Gamma \vdash_l \tunitl{l} : \Unitl{l}}
    \and
    \inferrule
    {\Gamma \vdash A : \Univ{i} \\ \Gamma, x :_i A \vdash B : \Univ{j}}
    {\Gamma \vdash \Pit{i}{j}{x}{A}{B} : \Univ{i \vee j}}
    \\
    \inferrule
    {\Gamma \vdash A : \Univ{i} \\ \Gamma, x :_i A \vdash B : \Univ{j} \\\\ \Gamma, x :_i A \vdash_j t : B}
    {\Gamma \vdash_{i \vee j} \lam{i}{j}{x}{A}{B}{t} : \Pit{i}{j}{x}{A}{B}}
    \and
    \inferrule
    {\Gamma \vdash A : \Univ{i} \\ \Gamma, x :_i A \vdash B : \Univ{j} \\\\ \Gamma \vdash_{i \vee j} t : \Pit{i}{j}{x}{A}{B} \\ \Gamma \vdash_i u : A}
    {\Gamma \vdash_j \app{i}{j}{x}{A}{B}{t}{u} : B[u/x]}
    \\
    \inferrule
    {\Gamma \vdash A : \Univ{i} \\ \Gamma, x :_i A \vdash B : \Univ{j}}
    {\Gamma \vdash \Sigt{i}{j}{x}{A}{B} : \Univ{i \vee j}}
    \and
    \inferrule
    {\Gamma \vdash A : \Univ{i} \\ \Gamma, x :_i A \vdash B : \Univ{j} \\\\ \Gamma \vdash_i a : A \\ \Gamma \vdash_j b : B[a/x]}
    {\Gamma \vdash_{i \vee j} \pairt{i}{j}{x}{A}{B}{a}{b} : \Sigt{i}{j}{x}{A}{B}}
    \\
    \inferrule
    {\Gamma \vdash A : \Univ{i} \\ \Gamma, x :_i A \vdash B : \Univ{j} \\\\ \Gamma \vdash_{i \vee j} t : \Sigt{i}{j}{x}{A}{B}}
    {\Gamma \vdash_i \proj{1}{i}{j}{x}{A}{B}{t} : A}
    \and
    \inferrule
    {\Gamma \vdash A : \Univ{i} \\ \Gamma, x :_i A \vdash B : \Univ{j} \\\\ \Gamma \vdash_{i \vee j} t : \Sigt{i}{j}{x}{A}{B}}
    {\Gamma \vdash_j \proj{2}{i}{j}{x}{A}{B}{t} : B[\proj{1}{i}{j}{x}{A}{B}{t}/x]}
    \\
    \inferrule
    {\vdash \Gamma}
    {\Gamma \vdash \Nat : \Univ{0}}
    \and
    \inferrule
    {\vdash \Gamma}
    {\Gamma \vdash_0 \zero : \Nat}
    \and
    \inferrule
    {\Gamma \vdash_0 t : \Nat}
    {\Gamma \vdash_0 \suc\,t : \Nat}
    \and
    \inferrule
    {\Gamma, z :_0 \Nat \vdash P : \Univ{l} \\ \Gamma \vdash_0 t : \Nat \\\\ \Gamma \vdash_l a : P[\zero/z] \\ \Gamma, x :_0 \Nat, y :_l P[x/z] \vdash_l b : P[\suc\,x/z]}
    {\Gamma \vdash_l \rec{l}{z}{P}{t}{a}{x}{y}{b} : P[t/z]}
    \\
    \inferrule
    {\Gamma \vdash_l t : A}
    {\Gamma \vdash_l t \equiv t : A}
    \and
    \inferrule
    {\Gamma \vdash_l t \equiv u : A}
    {\Gamma \vdash_l u \equiv t : A}
    \and
    \inferrule
    {\Gamma \vdash_l t \equiv u : A \\ \Gamma \vdash_l u \equiv v : A}
    {\Gamma \vdash_l t \equiv v : A}
    \and
    \inferrule
    {\Gamma \vdash_l t \equiv u : A \\ \Gamma \vdash A \equiv B : \Univ{l}}
    {\Gamma \vdash_l t \equiv u : B}
    \and
    \inferrule
    {\Gamma \vdash A : \Univ{i} \\ \Gamma, x :_i A \vdash B : \Univ{j} \\\\ \Gamma, x :_i A \vdash_j t : B \\ \Gamma \vdash_i u : A}
    {\Gamma \vdash_j \app{i}{j}{x}{A}{B}{(\lam{i}{j}{x}{A}{B}{t})}{u} \equiv t[u/x] : B[u/x]}
    \and
    \inferrule
    {\Gamma \vdash A : \Univ{i} \\ \Gamma, x :_i A \vdash B : \Univ{j} \\\\ \Gamma \vdash_i a : A \\ \Gamma \vdash_j b : B[a/x]}
    {\Gamma \vdash_i \proj{1}{i}{j}{x}{A}{B}{\pairt{i}{j}{x}{A}{B}{a}{b}} \equiv a : A}
    \and
    \inferrule
    {\Gamma \vdash A : \Univ{i} \\ \Gamma, x :_i A \vdash B : \Univ{j} \\\\ \Gamma \vdash_i a : A \\ \Gamma \vdash_j b : B[a/x]}
    {\Gamma \vdash_j \proj{2}{i}{j}{x}{A}{B}{\pairt{i}{j}{x}{A}{B}{a}{b}} \equiv b : B[a/x]}
    \and
    \inferrule
    {\Gamma, z :_0 \Nat \vdash P : \Univ{l} \\ \Gamma \vdash_l a : P[\zero/z] \\ \Gamma, x :_0 \Nat, y :_l P[x/z] \vdash_l b : P[\suc\,x/z]}
    {\Gamma \vdash_l \rec{l}{z}{P}{\zero}{a}{x}{y}{b} \equiv a : P[\zero/z]}
    \and
    \inferrule
    {\Gamma, z :_0 \Nat \vdash P : \Univ{l} \\ \Gamma \vdash_0 t : \Nat \\ \Gamma \vdash_l a : P[\zero/z] \\ \Gamma, x :_0 \Nat, y :_l P[x/z] \vdash_l b : P[\suc\,x/z]}
    {\Gamma \vdash_l \rec{l}{z}{P}{\suc\,t}{a}{x}{y}{b} \equiv b[t/x, \rec{l}{z}{P}{t}{a}{x}{y}{b}/y] : P[\suc\,t/z]}
    \and
    \inferrule
    {\Gamma \vdash A : \Univ{i} \\ \Gamma, x :_i A \vdash B : \Univ{j} \\ \Gamma \vdash_{i \vee j} t : \Pit{i}{j}{x}{A}{B}}
    {\Gamma \vdash_{i \vee j} t \equiv \lam{i}{j}{x}{A}{B}{(\app{i}{j}{x}{A}{B}{t}{x})} : \Pit{i}{j}{x}{A}{B}}
    \and
    \inferrule
    {\Gamma \vdash A : \Univ{i} \\ \Gamma, x :_i A \vdash B : \Univ{j} \\ \Gamma \vdash_{i \vee j} t : \Sigt{i}{j}{x}{A}{B}}
    {\Gamma \vdash_{i \vee j} t \equiv \pairt{i}{j}{x}{A}{B}{\proj{1}{i}{j}{x}{A}{B}{t}}{\proj{2}{i}{j}{x}{A}{B}{t}} : \Sigt{i}{j}{x}{A}{B}}
    \and
    \inferrule
    {\Gamma \vdash_l t : \Unitl{l}}
    {\Gamma \vdash_l t \equiv \tunitl{l} : \Unitl{l}}
  \end{mathpar}
  \caption[Typing and conversion rules]{Typing and conversion rules (congruence rules omitted) \rocq{typing}}\label{fig:typing-all}
\end{figure}

This appendix gives complete rules for some definitions of the paper:
\begin{itemize}
  \item \cref{fig:typing-all}: typing and conversion, except for congruence rules;
  \item \cref{fig:cmp-all}: componentwise conversion, whne comparison and head comparison;
  \item \cref{fig:pbeta-all}: parallel $\beta$-reduction;
  \item \cref{fig:piota-all}: internal parallel reduction;
  \item \cref{fig:neg-all}: negative canonical types and expansions;
  \item \cref{fig:peta-all}: parallel $\eta$-expansion;
  \item \cref{fig:type-first}: the type-first checker;
  \item \cref{fig:term-first,fig:term-first-ne}: the term-first checker;
  \item \cref{fig:untyped}: the untyped checker.
\end{itemize}

\begin{figure}
  \fontsize{9.3}{12}\selectfont %
  \setlength{\fboxsep}{2pt}
  \fbox{$\cconv{\Gamma}{C}{C'}$}
  \begin{mathpar}
    \inferrule
    {\Gamma \vdash A \equiv A' : \Univ{i} \\ \Gamma, x :_i A \vdash B \equiv B' : \Univ{j}}
    {\cconv{\Gamma}{\Pit{i}{j}{x}{A}{B}}{\Pit{i}{j}{x}{A'}{B'}}}
    \and
    \inferrule
    {\Gamma \vdash A \equiv A' : \Univ{i} \\ \Gamma, x :_i A \vdash B \equiv B' : \Univ{j}}
    {\cconv{\Gamma}{\Sigt{i}{j}{x}{A}{B}}{\Sigt{i}{j}{x}{A'}{B'}}}
    \and
    \inferrule
    { }
    {\cconv{\Gamma}{\Univ{l}}{\Univ{l}}}
    \and
    \inferrule
    { }
    {\cconv{\Gamma}{\Unitl{l}}{\Unitl{l}}}
    \and
    \inferrule
    { }
    {\cconv{\Gamma}{\Nat}{\Nat}}
  \end{mathpar}
  \fbox{$\Gamma \vdash t \simne t'$}
  \begin{mathpar}
    \inferrule
    { }
    {\Gamma \vdash x \simne x}
    \and
    \inferrule
    {\Gamma \vdash A \equiv A' : \Univ{i} \\ \Gamma, x :_i A \vdash B \equiv B' : \Univ{j} \\\\ \Gamma \vdash t \simne t' \\ \Gamma \vdash_i u \equiv u' : A}
    {\Gamma \vdash \app{i}{j}{x}{A}{B}{t}{u} \simne \app{i}{j}{x}{A'}{B'}{t'}{u'}}
    \and
    \inferrule
    {\Gamma \vdash A \equiv A' : \Univ{i} \\ \Gamma, x :_i A \vdash B \equiv B' : \Univ{j} \\\\ \Gamma \vdash t \simne t' \\ k \in \{1, 2\}}
    {\Gamma \vdash \proj{k}{i}{j}{x}{A}{B}{t} \simne \proj{k}{i}{j}{x}{A'}{B'}{t'}}
    \and
    \inferrule
    {\Gamma, z :_0 \Nat \vdash P \equiv P' : \Univ{l} \\ \Gamma \vdash t \simne t' \\ \Gamma \vdash_l a \equiv a' : P[\zero/z] \\\\ \Gamma, x :_0 \Nat, y :_l P[x/z] \vdash_l b \equiv b' : P[\suc\,x/z]}
    {\Gamma \vdash \rec{l}{z}{P}{t}{a}{x}{y}{b} \simne \rec{l}{z}{P'}{t'}{a'}{x}{y}{b'}}
  \end{mathpar}
  \fbox{$\Gamma \vdash t \sim t'$}
  \begin{mathpar}
    \inferrule
    {\Gamma \vdash A \equiv A' : \Univ{i} \\ \Gamma, x :_i A \vdash B \equiv B' : \Univ{j} \\\\ \Gamma, x :_i A \vdash_j t \equiv t' : B}
    {\Gamma \vdash \lam{i}{j}{x}{A}{B}{t} \sim \lam{i}{j}{x}{A'}{B'}{t'}}
    \and
    \inferrule
    {\Gamma \vdash A \equiv A' : \Univ{i} \\ \Gamma, x :_i A \vdash B \equiv B' : \Univ{j} \\\\ \Gamma \vdash_i a \equiv a' : A \\ \Gamma \vdash_j b \equiv b' : B[a/x]}
    {\Gamma \vdash \pairt{i}{j}{x}{A}{B}{a}{b} \sim \pairt{i}{j}{x}{A'}{B'}{a'}{b'}}
    \and
    \inferrule
    { }
    {\Gamma \vdash \tunitl{l} \sim \tunitl{l}}
    \and
    \inferrule
    { }
    {\Gamma \vdash \zero \sim \zero}
    \and
    \inferrule
    {\Gamma \vdash_0 t \equiv t' : \Nat}
    {\Gamma \vdash \suc\,t \sim \suc\,t'}
    \and
    \inferrule
    {\cconv{\Gamma}{C}{C'}}
    {\Gamma \vdash C \sim C'}
    \and
    \inferrule
    {\Gamma \vdash t \simne t'}
    {\Gamma \vdash t \sim t'}
  \end{mathpar}
  \caption{Complete rules for componentwise conversion, whne comparison and head comparison \rocq{canonical_conv,whne_cmp,head_cmp}}\label{fig:cmp-all}
\end{figure}

\begin{figure}
  \fontsize{9.3}{12}\selectfont %
  \begin{mathpar}
    \inferrule
    { }
    {x \Redb x}
    \and
    \inferrule
    { }
    {\Univ{l} \Redb \Univ{l}}
    \and
    \inferrule
    {A \Redb A' \\ B \Redb B'}
    {\Pit{i}{j}{x}{A}{B} \Redb \Pit{i}{j}{x}{A'}{B'}}
    \and
    \inferrule
    {A \Redb A' \\ B \Redb B' \\ t \Redb t'}
    {\lam{i}{j}{x}{A}{B}{t} \Redb \lam{i}{j}{x}{A'}{B'}{t'}}
    \and
    \inferrule
    {A \Redb A' \\ B \Redb B' \\ t \Redb t' \\ u \Redb u'}
    {\app{i}{j}{x}{A}{B}{t}{u} \Redb \app{i}{j}{x}{A'}{B'}{t'}{u'}}
    \and
    \inferrule
    {A \Redb A' \\ B \Redb B'}
    {\Sigt{i}{j}{x}{A}{B} \Redb \Sigt{i}{j}{x}{A'}{B'}}
    \and
    \inferrule
    {A \Redb A' \\ B \Redb B' \\ a \Redb a' \\ b \Redb b'}
    {\pairt{i}{j}{x}{A}{B}{a}{b} \Redb \pairt{i}{j}{x}{A'}{B'}{a'}{b'}}
    \and
    \inferrule
    {A \Redb A' \\ B \Redb B' \\ t \Redb t' \\ k \in \{1, 2\}}
    {\proj{k}{i}{j}{x}{A}{B}{t} \Redb \proj{k}{i}{j}{x}{A'}{B'}{t'}}
    \and
    \inferrule
    { }
    {\Unitl{l} \Redb \Unitl{l}}
    \and
    \inferrule
    { }
    {\tunitl{l} \Redb \tunitl{l}}
    \and
    \inferrule
    { }
    {\Nat \Redb \Nat}
    \and
    \inferrule
    { }
    {\zero \Redb \zero}
    \and
    \inferrule
    {t \Redb t'}
    {\suc\,t \Redb \suc\,t'}
    \and
    \inferrule
    {P \Redb P' \\ t \Redb t' \\ a \Redb a' \\ b \Redb b'}
    {\rec{l}{z}{P}{t}{a}{x}{y}{b} \Redb \rec{l}{z}{P'}{t'}{a'}{x}{y}{b'}}
    \and
    \inferrule
    {t \Redb t' \\ u \Redb u'}
    {\app{i}{j}{x}{A}{B}{(\lam{i'}{j'}{x}{A'}{B'}{t})}{u} \Redb t'[u'/x]}
    \and
    \inferrule
    {t_k \Redb t_k' \\ k \in \{1, 2\}}
    {\proj{k}{i}{j}{x}{A}{B}{\pairt{i'}{j'}{x}{A'}{B'}{t_1}{t_2}} \Redb t_k'}
    \and
    \inferrule
    {a \Redb a'}
    {\rec{l}{z}{P}{\zero}{a}{x}{y}{b} \Redb a'}
    \and
    \inferrule
    {P \Redb P' \\ t \Redb t' \\ a \Redb a' \\ b \Redb b'}
    {\rec{l}{z}{P}{\suc\,t}{a}{x}{y}{b} \Redb b'[t'/x, \rec{l}{z}{P'}{t'}{a'}{x}{y}{b'}/y]}
  \end{mathpar}
  \caption{Complete rules for parallel $\beta$-reduction \rocq{pred_beta}}\label{fig:pbeta-all}
\end{figure}

\begin{figure}
  \fontsize{9.3}{12}\selectfont %
  \begin{mathpar}
    \inferrule
    { }
    {x \Red_\iota x}
    \and
    \inferrule
    { }
    {\Univ{l} \Red_\iota \Univ{l}}
    \and
    \inferrule
    {A \Redb A' \\ B \Redb B'}
    {\Pit{i}{j}{x}{A}{B} \Red_\iota \Pit{i}{j}{x}{A'}{B'}}
    \and
    \inferrule
    {A \Redb A' \\ B \Redb B' \\ t \Redb t'}
    {\lam{i}{j}{x}{A}{B}{t} \Red_\iota \lam{i}{j}{x}{A'}{B'}{t'}}
    \and
    \inferrule
    {A \Redb A' \\ B \Redb B' \\ t \Red_\iota t' \\ u \Redb u'}
    {\app{i}{j}{x}{A}{B}{t}{u} \Red_\iota \app{i}{j}{x}{A'}{B'}{t'}{u'}}
    \and
    \inferrule
    {A \Redb A' \\ B \Redb B'}
    {\Sigt{i}{j}{x}{A}{B} \Red_\iota \Sigt{i}{j}{x}{A'}{B'}}
    \and
    \inferrule
    {A \Redb A' \\ B \Redb B' \\ a \Redb a' \\ b \Redb b'}
    {\pairt{i}{j}{x}{A}{B}{a}{b} \Red_\iota \pairt{i}{j}{x}{A'}{B'}{a'}{b'}}
    \and
    \inferrule
    {A \Redb A' \\ B \Redb B' \\ t \Red_\iota t' \\ k \in \{1, 2\}}
    {\proj{k}{i}{j}{x}{A}{B}{t} \Red_\iota \proj{k}{i}{j}{x}{A'}{B'}{t'}}
    \and
    \inferrule
    { }
    {\Unitl{l} \Red_\iota \Unitl{l}}
    \and
    \inferrule
    { }
    {\tunitl{l} \Red_\iota \tunitl{l}}
    \and
    \inferrule
    { }
    {\Nat \Red_\iota \Nat}
    \and
    \inferrule
    { }
    {\zero \Red_\iota \zero}
    \and
    \inferrule
    {t \Redb t'}
    {\suc\,t \Red_\iota \suc\,t'}
    \and
    \inferrule
    {P \Redb P' \\ t \Red_\iota t' \\ a \Redb a' \\ b \Redb b'}
    {\rec{l}{z}{P}{t}{a}{x}{y}{b} \Red_\iota \rec{l}{z}{P'}{t'}{a'}{x}{y}{b'}}
  \end{mathpar}
  \caption{Complete rules for internal parallel reduction \rocq{pred_iota}}\label{fig:piota-all}
\end{figure}

\begin{figure}
  \fontsize{9.3}{12}\selectfont %
  \begin{alignat*}{2}
    \nu &::= \Pit{i}{j}{x}{A}{B} \hspace{4em}
      & \etaexp{\Pit{i}{j}{x}{A}{B}}{t} &:= \lam{i}{j}{x}{A}{B}{(\app{i}{j}{x}{A}{B}{t}{x})} \\
    &\phantom{::=} \mid \Sigt{i}{j}{x}{A}{B} \hspace{4em}
      & \etaexp{\Sigt{i}{j}{x}{A}{B}}{t} &:= \pairt{i}{j}{x}{A}{B}{\proj{1}{i}{j}{x}{A}{B}{t}}{\proj{2}{i}{j}{x}{A}{B}{t}} \\
    &\phantom{::=} \mid \Unitl{l} \hspace{4em}
      & \etaexp{\Unitl{l}}{t} &:= \tunitl{l} \\
    \overline{\nu} &::= \varepsilon \mid \nu\,\overline{\nu} \hspace{4em}
      & \etaexp{\varepsilon}{t} &:= t \\
    \ell_{\Pit{i}{j}{x}{A}{B}} &:= i \vee j \hspace{4em}
      & \etaexp{\nu\,\overline{\nu}}{t} &:= \etaexp{\nu}{\etaexp{\overline{\nu}}{t}} \\
    \ell_{\Sigt{i}{j}{x}{A}{B}} &:= i \vee j \hspace{4em} \\
    \ell_{\Unitl{l}} &:= l \hspace{4em}
  \end{alignat*}
  \begin{align*}
    \negh{\Gamma}{T}{\nu} \;:\Longleftrightarrow\; \Gamma \vdash T \equiv \nu : \Univ{\ell_\nu}
    \qquad\qquad
    \negh{\Gamma}{T}{\overline{\nu}} \;:\Longleftrightarrow\; \negh{\Gamma}{T}{\nu} \text{ for every $\nu$ in $\overline{\nu}$}
  \end{align*}
  \caption{Negative canonical types and their lists, levels, expansions, and negative types \rocq{is_neg_canonical,neg_forms,nlvl,eta_exp,etas,neg}}\label{fig:neg-all}
\end{figure}

\begin{figure}
  \fontsize{9.3}{12}\selectfont %
  \begin{mathpar}
    \inferrule
    {\Gamma \vdash_l t \Rede t' : T \\ \negh{\Gamma}{T}{\nu}}
    {\Gamma \vdash_l t \Rede \etaexp{\nu}{t'} : T}
    \and
    \inferrule
    {\Gamma \vdash_l t \Rede t' : T \\ \Gamma \vdash T \equiv T' : \Univ{l}}
    {\Gamma \vdash_l t \Rede t' : T'}
    \and
    \inferrule
    {\vdash \Gamma \\ (x :_l A) \in \Gamma}
    {\Gamma \vdash_l x \Rede x : A}
    \and
    \inferrule
    {\vdash \Gamma}
    {\Gamma \vdash \Univ{l} \Rede \Univ{l} : \Univ{l^+}}
    \and
    \inferrule
    {\Gamma \vdash A \Rede A' : \Univ{i} \\ \Gamma, x :_i A \vdash B \Rede B' : \Univ{j}}
    {\Gamma \vdash \Pit{i}{j}{x}{A}{B} \Rede \Pit{i}{j}{x}{A'}{B'} : \Univ{i \vee j}}
    \and
    \inferrule
    {\Gamma \vdash A \equiv A' : \Univ{i} \\ \Gamma, x :_i A \vdash B \equiv B' : \Univ{j} \\\\ \Gamma, x :_i A \vdash_j t \Rede t' : B}
    {\Gamma \vdash_{i \vee j} \lam{i}{j}{x}{A}{B}{t} \Rede \lam{i}{j}{x}{A'}{B'}{t'} : \Pit{i}{j}{x}{A}{B}}
    \and
    \inferrule
    {\Gamma \vdash A \equiv A' : \Univ{i} \\ \Gamma, x :_i A \vdash B \equiv B' : \Univ{j} \\\\ \Gamma \vdash_{i \vee j} t \Rede t' : \Pit{i}{j}{x}{A}{B} \\ \Gamma \vdash_i u \Rede u' : A}
    {\Gamma \vdash_j \app{i}{j}{x}{A}{B}{t}{u} \Rede \app{i}{j}{x}{A'}{B'}{t'}{u'} : B[u/x]}
    \and
    \inferrule
    {\Gamma \vdash A \Rede A' : \Univ{i} \\ \Gamma, x :_i A \vdash B \Rede B' : \Univ{j}}
    {\Gamma \vdash \Sigt{i}{j}{x}{A}{B} \Rede \Sigt{i}{j}{x}{A'}{B'} : \Univ{i \vee j}}
    \and
    \inferrule
    {\Gamma \vdash A \equiv A' : \Univ{i} \\ \Gamma, x :_i A \vdash B \equiv B' : \Univ{j} \\\\ \Gamma \vdash_i a \Rede a' : A \\ \Gamma \vdash_j b \Rede b' : B[a/x]}
    {\Gamma \vdash_{i \vee j} \pairt{i}{j}{x}{A}{B}{a}{b} \Rede \pairt{i}{j}{x}{A'}{B'}{a'}{b'} : \Sigt{i}{j}{x}{A}{B}}
    \and
    \inferrule
    {\Gamma \vdash A \equiv A' : \Univ{i} \\ \Gamma, x :_i A \vdash B \equiv B' : \Univ{j} \\\\ \Gamma \vdash_{i \vee j} t \Rede t' : \Sigt{i}{j}{x}{A}{B}}
    {\Gamma \vdash_i \proj{1}{i}{j}{x}{A}{B}{t} \Rede \proj{1}{i}{j}{x}{A'}{B'}{t'} : A}
    \and
    \inferrule
    {\Gamma \vdash A \equiv A' : \Univ{i} \\ \Gamma, x :_i A \vdash B \equiv B' : \Univ{j} \\\\ \Gamma \vdash_{i \vee j} t \Rede t' : \Sigt{i}{j}{x}{A}{B}}
    {\Gamma \vdash_j \proj{2}{i}{j}{x}{A}{B}{t} \Rede \proj{2}{i}{j}{x}{A'}{B'}{t'} : B[\proj{1}{i}{j}{x}{A}{B}{t}/x]}
    \and
    \inferrule
    {\vdash \Gamma}
    {\Gamma \vdash \Unitl{l} \Rede \Unitl{l} : \Univ{l}}
    \and
    \inferrule
    {\vdash \Gamma}
    {\Gamma \vdash_l \tunitl{l} \Rede \tunitl{l} : \Unitl{l}}
    \and
    \inferrule
    {\vdash \Gamma}
    {\Gamma \vdash \Nat \Rede \Nat : \Univ{0}}
    \and
    \inferrule
    {\vdash \Gamma}
    {\Gamma \vdash_0 \zero \Rede \zero : \Nat}
    \and
    \inferrule
    {\Gamma \vdash_0 t \Rede t' : \Nat}
    {\Gamma \vdash_0 \suc\,t \Rede \suc\,t' : \Nat}
    \and
    \inferrule
    {\Gamma, z :_0 \Nat \vdash P \Rede P' : \Univ{l} \\ \Gamma \vdash_0 t \Rede t' : \Nat \\ \Gamma \vdash_l a \Rede a' : P[\zero/z] \\\\ \Gamma, x :_0 \Nat, y :_l P[x/z] \vdash_l b \Rede b' : P[\suc\,x/z]}
    {\Gamma \vdash_l \rec{l}{z}{P}{t}{a}{x}{y}{b} \Rede \rec{l}{z}{P'}{t'}{a'}{x}{y}{b'} : P[t/z]}
  \end{mathpar}
  \caption{Complete rules for parallel $\eta$-expansion \rocq{peta}}\label{fig:peta-all}
\end{figure}

\begin{figure}
  \fontsize{9.3}{12}\selectfont %
  \setlength{\fboxsep}{2pt}
  \fbox{$\Gamma \vdashty t \chk t' : T$}
  \begin{mathpar}
    \inferrule
    {T \wnf \Pit{i}{j}{x}{A}{B} \\\\ \Gamma, x :_i A \vdash \app{i}{j}{x}{A}{B}{t}{x} \chk \app{i}{j}{x}{A}{B}{t'}{x} : B}
    {\Gamma \vdashty t \chk t' : T}
    \and
    \inferrule
    {T \wnf \Sigt{i}{j}{x}{A}{B} \\\\ \Gamma \vdash \proj{1}{i}{j}{x}{A}{B}{t} \chk \proj{1}{i}{j}{x}{A}{B}{t'} : A \\\\ \Gamma \vdash \proj{2}{i}{j}{x}{A}{B}{t} \chk \proj{2}{i}{j}{x}{A}{B}{t'} : B[\proj{1}{i}{j}{x}{A}{B}{t}/x]}
    {\Gamma \vdashty t \chk t' : T}
    \and
    \inferrule
    {T \wnf \Unitl{l}}
    {\Gamma \vdashty t \chk t' : T}
    \and
    \inferrule
    {T \wnf \Nat \\ t \wnf \zero \\ t' \wnf \zero}
    {\Gamma \vdashty t \chk t' : T}
    \and
    \inferrule
    {T \wnf \Nat \\ t \wnf \suc\,m \\ t' \wnf \suc\,m' \\\\ \Gamma \vdashty m \chk m' : \Nat}
    {\Gamma \vdashty t \chk t' : T}
    \and
    \inferrule
    {T \wnf \Univ{l} \\ t \wnf \Univ{k} \\ t' \wnf \Univ{k}}
    {\Gamma \vdashty t \chk t' : T}
    \and
    \inferrule
    {T \wnf \Univ{l} \\ t \wnf \Unitl{k} \\ t' \wnf \Unitl{k}}
    {\Gamma \vdashty t \chk t' : T}
    \and
    \inferrule
    {T \wnf \Univ{l} \\ t \wnf \Nat \\ t' \wnf \Nat}
    {\Gamma \vdashty t \chk t' : T}
    \and
    \inferrule
    {T \wnf \Univ{l} \\ t \wnf \Pit{i}{j}{x}{A}{B} \\ t' \wnf \Pit{i}{j}{x}{A'}{B'} \\\\ \Gamma \vdashty A \chk A' : \Univ{i} \\ \Gamma, x :_i A \vdashty B \chk B' : \Univ{j}}
    {\Gamma \vdashty t \chk t' : T}
    \and
    \inferrule
    {T \wnf \Univ{l} \\ t \wnf \Sigt{i}{j}{x}{A}{B} \\ t' \wnf \Sigt{i}{j}{x}{A'}{B'} \\\\ \Gamma \vdashty A \chk A' : \Univ{i} \\ \Gamma, x :_i A \vdashty B \chk B' : \Univ{j}}
    {\Gamma \vdashty t \chk t' : T}
    \and
    \inferrule
    {T \wnf C \\ \text{$C$ is a positive canonical type or a whne} \\\\ t \wnf S \\ t' \wnf S' \\ \Gamma \vdashty S \chkne S' : U}
    {\Gamma \vdashty t \chk t' : T}
  \end{mathpar}
  \fbox{$\Gamma \vdashty S \chkne S' : U$}
  \begin{mathpar}
    \inferrule
    {(x :_l A) \in \Gamma}
    {\Gamma \vdashty x \chkne x : A}
    \and
    \inferrule
    {\Gamma \vdashty S \chkne S' : U \\ U \wnf \Pit{i}{j}{x}{A}{B} \\ \Gamma \vdashty q \chk q' : A}
    {\Gamma \vdash \app{i'}{j'}{x}{A'}{B'}{S}{q} \chkne \app{i''}{j''}{x}{A''}{B''}{S'}{q'} : B[q/x]}
    \and
    \inferrule
    {\Gamma \vdashty S \chkne S' : U \\ U \wnf \Sigt{i}{j}{x}{A}{B}}
    {\Gamma \vdash \proj{1}{i'}{j'}{x}{A'}{B'}{S} \chkne \proj{1}{i''}{j''}{x}{A''}{B''}{S'} : A}
    \and
    \inferrule
    {\Gamma \vdashty S \chkne S' : U \\ U \wnf \Sigt{i}{j}{x}{A}{B}}
    {\Gamma \vdash \proj{2}{i'}{j'}{x}{A'}{B'}{S} \chkne \proj{2}{i''}{j''}{x}{A''}{B''}{S'} : B[\proj{1}{i}{j}{x}{A}{B}{S}/x]}
    \and
    \inferrule
    {\Gamma \vdashty S \chkne S' : U \\ U \wnf \Nat \\ \Gamma, z :_0 \Nat \vdashty P \chk P' : \Univ{l} \\\\ \Gamma \vdashty a \chk a' : P[\zero/z] \\ \Gamma, x :_0 \Nat, y :_l P[x/z] \vdashty b \chk b' : P[\suc\,x/z]}
    {\Gamma \vdash \rec{l}{z}{P}{S}{a}{x}{y}{b} \chkne \rec{l}{z}{P'}{S'}{a'}{x}{y}{b'} : P[S/z]}
  \end{mathpar}
  \caption{Complete rules for the type-first checker \rocq{ty}}
  \label{fig:type-first}
\end{figure}

\begin{figure}
  \fontsize{9.3}{12}\selectfont %
  \setlength{\fboxsep}{2pt}
  \fbox{$\Xi \vdashtm t \chk t' : L$}
  \begin{mathpar}
    \inferrule
    {t \wnf \lam{i}{j}{x}{A}{B}{m} \\ t' \wnf \lam{i'}{j'}{x}{A'}{B'}{m'} \\\\ \Xi, x : \lpia{L} \vdashtm m \chk m' : \lpib{L}{x}}
    {\Xi \vdashtm t \chk t' : L}
    \and
    \inferrule
    {t \wnf \lam{i}{j}{x}{A}{B}{m} \\ t' \wnf S' \\\\ \Xi, x : \lpia{L} \vdashtm m \chk \app{i}{j}{x}{A}{B}{S'}{x} : \lpib{L}{x}}
    {\Xi \vdashtm t \chk t' : L}
    \and
    \inferrule
    {t \wnf S \\ t' \wnf \lam{i'}{j'}{x}{A'}{B'}{m'} \\\\ \Xi, x : \lpia{L} \vdash \app{i'}{j'}{x}{A'}{B'}{S}{x} \chk m' : \lpib{L}{x}}
    {\Xi \vdashtm t \chk t' : L}
    \and
    \inferrule
    {t \wnf \pairt{i}{j}{x}{A}{B}{m_1}{m_2} \\ t' \wnf \pairt{i'}{j'}{x}{A'}{B'}{m_1'}{m_2'} \\\\ \Xi \vdashtm m_1 \chk m_1' : \lsiga{L} \\ \Xi \vdashtm m_2 \chk m_2' : \lsigb{L}{\proj{1}{i}{j}{x}{A}{B}{t}}}
    {\Xi \vdashtm t \chk t' : L}
    \and
    \inferrule
    {t \wnf \pairt{i}{j}{x}{A}{B}{m_1}{m_2} \\ t' \wnf S' \\\\ \Xi \vdashtm m_1 \chk \proj{1}{i}{j}{x}{A}{B}{S'} : \lsiga{L} \\\\ \Xi \vdashtm m_2 \chk \proj{2}{i}{j}{x}{A}{B}{S'} : \lsigb{L}{\proj{1}{i}{j}{x}{A}{B}{t}}}
    {\Xi \vdashtm t \chk t' : L}
    \and
    \inferrule
    {t \wnf S \\ t' \wnf \pairt{i'}{j'}{x}{A'}{B'}{m_1'}{m_2'} \\\\ \Xi \vdash \proj{1}{i'}{j'}{x}{A'}{B'}{S} \chk m_1' : \lsiga{L} \\\\ \Xi \vdash \proj{2}{i'}{j'}{x}{A'}{B'}{S} \chk m_2' : \lsigb{L}{\proj{1}{i'}{j'}{x}{A'}{B'}{t}}}
    {\Xi \vdashtm t \chk t' : L}
    \and
    \inferrule
    {t \wnf \tunitl{k} \\ t' \wnf \tunitl{k'}}
    {\Xi \vdashtm t \chk t' : L}
    \and
    \inferrule
    {t \wnf \tunitl{k} \\ t' \wnf S'}
    {\Xi \vdashtm t \chk t' : L}
    \and
    \inferrule
    {t \wnf S \\ t' \wnf \tunitl{k'}}
    {\Xi \vdashtm t \chk t' : L}
    \and
    \inferrule
    {t \wnf \zero \\ t' \wnf \zero}
    {\Xi \vdashtm t \chk t' : L}
    \and
    \inferrule
    {t \wnf \suc\,m \\ t' \wnf \suc\,m' \\ \Xi \vdashtm m \chk m' : \Nat}
    {\Xi \vdashtm t \chk t' : L}
    \and
    \inferrule
    {t \wnf \Univ{k} \\ t' \wnf \Univ{k}}
    {\Xi \vdashtm t \chk t' : L}
    \and
    \inferrule
    {t \wnf \Unitl{k} \\ t' \wnf \Unitl{k}}
    {\Xi \vdashtm t \chk t' : L}
    \and
    \inferrule
    {t \wnf \Nat \\ t' \wnf \Nat}
    {\Xi \vdashtm t \chk t' : L}
    \and
    \inferrule
    {t \wnf \Pit{i}{j}{x}{A}{B} \\ t' \wnf \Pit{i}{j}{x}{A'}{B'} \\\\ \Xi \vdashtm A \chk A' : \Univ{i} \\ \Xi, x : A \vdashtm B \chk B' : \Univ{j}}
    {\Xi \vdashtm t \chk t' : L}
    \and
    \inferrule
    {t \wnf \Sigt{i}{j}{x}{A}{B} \\ t' \wnf \Sigt{i}{j}{x}{A'}{B'} \\\\ \Xi \vdashtm A \chk A' : \Univ{i} \\ \Xi, x : A \vdashtm B \chk B' : \Univ{j}}
    {\Xi \vdashtm t \chk t' : L}
    \\
    \inferrule
    {t \wnf S \\ t' \wnf S' \\ \hlforce{L} \wnf \Pit{i}{j}{x}{A}{B} \\\\ \Xi, x : A \vdash \app{i}{j}{x}{A}{B}{S}{x} \chk \app{i}{j}{x}{A}{B}{S'}{x} : B}
    {\Xi \vdashtm t \chk t' : L}
    \and
    \inferrule
    {t \wnf S \\ t' \wnf S' \\ \hlforce{L} \wnf \Sigt{i}{j}{x}{A}{B} \\\\ \Xi \vdash \proj{1}{i}{j}{x}{A}{B}{S} \chk \proj{1}{i}{j}{x}{A}{B}{S'} : A \\\\ \Xi \vdash \proj{2}{i}{j}{x}{A}{B}{S} \chk \proj{2}{i}{j}{x}{A}{B}{S'} : B[\proj{1}{i}{j}{x}{A}{B}{S}/x]}
    {\Xi \vdashtm t \chk t' : L}
    \and
    \inferrule
    {t \wnf S \\ t' \wnf S' \\ \hlforce{L} \wnf \Unitl{l}}
    {\Xi \vdashtm t \chk t' : L}
    \and
    \inferrule
    {t \wnf S \\ t' \wnf S' \\ \hlforce{L} \wnf C \\\\ \text{$C$ is a positive canonical type or a whne} \\ \Xi \vdashtm S \chkne S' : L'}
    {\Xi \vdashtm t \chk t' : L}
  \end{mathpar}
  \caption{Complete rules for the term-first checker (part 1) \rocq{tm}}
\label{fig:term-first}
\end{figure}

\begin{figure}
  \fontsize{9.3}{12}\selectfont %
  \setlength{\fboxsep}{2pt}
  \fbox{$\Xi \vdashtm S \chkne S' : L$}
  \begin{mathpar}
    \inferrule
    {(x : L) \in \Xi}
    {\Xi \vdashtm x \chkne x : L}
    \and
    \inferrule
    {\Xi \vdashtm S \chkne S' : L \\ \Xi \vdashtm q \chk q' : \lpia{L}}
    {\Xi \vdash \app{i}{j}{x}{A}{B}{S}{q} \chkne \app{i'}{j'}{x}{A'}{B'}{S'}{q'} : \lpib{L}{q}}
    \and
    \inferrule
    {\Xi \vdashtm S \chkne S' : L}
    {\Xi \vdash \proj{1}{i}{j}{x}{A}{B}{S} \chkne \proj{1}{i'}{j'}{x}{A'}{B'}{S'} : \lsiga{L}}
    \and
    \inferrule
    {\Xi \vdashtm S \chkne S' : L}
    {\Xi \vdash \proj{2}{i}{j}{x}{A}{B}{S} \chkne \proj{2}{i'}{j'}{x}{A'}{B'}{S'} : \lsigb{L}{\proj{1}{i}{j}{x}{A}{B}{S}}}
    \and
    \inferrule
    {\Xi \vdashtm S \chkne S' : L \\ \Xi, z : \Nat \vdashtm P \chk P' : \Univ{l} \\\\ \Xi \vdashtm a \chk a' : P[\zero/z] \\ \Xi, x : \Nat, y : P[x/z] \vdashtm b \chk b' : P[\suc\,x/z]}
    {\Xi \vdash \rec{l}{z}{P}{S}{a}{x}{y}{b} \chkne \rec{l}{z}{P'}{S'}{a'}{x}{y}{b'} : P[S/z]}
  \end{mathpar}
  \caption{Complete rules for the term-first checker (part 2) \rocq{tm}}
\label{fig:term-first-ne}
\end{figure}

\begin{figure}
  \fontsize{9.3}{12}\selectfont %
  \setlength{\fboxsep}{2pt}
  \fbox{$t \chk t'$}
  \begin{mathpar}
    \inferrule
    {t \wnf \lam{i}{j}{x}{A}{B}{m} \\ t' \wnf \lam{i'}{j'}{x}{A'}{B'}{m'} \\ m \chk m'}
    {t \chk t'}
    \and
    \inferrule
    {t \wnf \lam{i}{j}{x}{A}{B}{m} \\ t' \wnf S' \\ m \chk \app{i}{j}{x}{A}{B}{S'}{x}}
    {t \chk t'}
    \and
    \inferrule
    {t \wnf S \\ t' \wnf \lam{i'}{j'}{x}{A'}{B'}{m'} \\ \app{i'}{j'}{x}{A'}{B'}{S}{x} \chk m'}
    {t \chk t'}
    \and
    \inferrule
    {t \wnf \pairt{i}{j}{x}{A}{B}{m_1}{m_2} \\ t' \wnf \pairt{i'}{j'}{x}{A'}{B'}{m_1'}{m_2'} \\ m_1 \chk m_1' \\ m_2 \chk m_2'}
    {t \chk t'}
    \and
    \inferrule
    {t \wnf \pairt{i}{j}{x}{A}{B}{m_1}{m_2} \\ t' \wnf S' \\\\ m_1 \chk \proj{1}{i}{j}{x}{A}{B}{S'} \\ m_2 \chk \proj{2}{i}{j}{x}{A}{B}{S'}}
    {t \chk t'}
    \and
    \inferrule
    {t \wnf S \\ t' \wnf \pairt{i'}{j'}{x}{A'}{B'}{m_1'}{m_2'} \\\\ \proj{1}{i'}{j'}{x}{A'}{B'}{S} \chk m_1' \\ \proj{2}{i'}{j'}{x}{A'}{B'}{S} \chk m_2'}
    {t \chk t'}
    \and
    \inferrule
    {t \wnf \tunitl{k} \\ t' \wnf \tunitl{k'}}
    {t \chk t'}
    \and
    \inferrule
    {t \wnf \tunitl{k} \\ t' \wnf S'}
    {t \chk t'}
    \and
    \inferrule
    {t \wnf S \\ t' \wnf \tunitl{k'}}
    {t \chk t'}
    \and
    \inferrule
    {t \wnf \zero \\ t' \wnf \zero}
    {t \chk t'}
    \and
    \inferrule
    {t \wnf \suc\,m \\ t' \wnf \suc\,m' \\ m \chk m'}
    {t \chk t'}
    \and
    \inferrule
    {t \wnf \Univ{k} \\ t' \wnf \Univ{k}}
    {t \chk t'}
    \and
    \inferrule
    {t \wnf \Unitl{k} \\ t' \wnf \Unitl{k}}
    {t \chk t'}
    \and
    \inferrule
    {t \wnf \Nat \\ t' \wnf \Nat}
    {t \chk t'}
    \and
    \inferrule
    {t \wnf \Pit{i}{j}{x}{A}{B} \\ t' \wnf \Pit{i}{j}{x}{A'}{B'} \\ A \chk A' \\ B \chk B'}
    {t \chk t'}
    \and
    \inferrule
    {t \wnf \Sigt{i}{j}{x}{A}{B} \\ t' \wnf \Sigt{i}{j}{x}{A'}{B'} \\ A \chk A' \\ B \chk B'}
    {t \chk t'}
    \and
    \inferrule
    {t \wnf S \\ t' \wnf S' \\ S \chkne S'}
    {t \chk t'}
  \end{mathpar}
  \fbox{$S \chkne S'$}
  \begin{mathpar}
    \inferrule
    { }
    {x \chkne x}
    \and
    \inferrule
    {S \chkne S' \\ q \chk q'}
    {\app{i}{j}{x}{A}{B}{S}{q} \chkne \app{i'}{j'}{x}{A'}{B'}{S'}{q'}}
    \and
    \inferrule
    {S \chkne S'}
    {\proj{1}{i}{j}{x}{A}{B}{S} \chkne \proj{1}{i'}{j'}{x}{A'}{B'}{S'}}
    \and
    \inferrule
    {S \chkne S'}
    {\proj{2}{i}{j}{x}{A}{B}{S} \chkne \proj{2}{i'}{j'}{x}{A'}{B'}{S'}}
    \and
    \inferrule
    {S \chkne S' \\ P \chk P' \\ a \chk a' \\ b \chk b'}
    {\rec{l}{z}{P}{S}{a}{x}{y}{b} \chkne \rec{l}{z}{P'}{S'}{a'}{x}{y}{b'}}
  \end{mathpar}
  \caption{Complete rules for the untyped checker \rocq{ut}}
  \label{fig:untyped}
\end{figure}

\end{document}